\documentclass[aps,pra,superscriptaddress,floatfix,twocolumn]{revtex4-2}
\usepackage{array}[=2016-10-06]

\usepackage{mathtools}       % Also loads amsmath
\usepackage{amssymb}
\usepackage{amsthm}
\usepackage{thmtools}
\usepackage{thm-restate}
\usepackage{bm}
\usepackage{physics}
\usepackage{dsfont}
\usepackage{cancel}
\allowdisplaybreaks

\usepackage{graphicx}
\usepackage[caption=false]{subfig}
\usepackage{multirow}
\usepackage{tabularx}
\usepackage{float}
\usepackage{placeins}

\usepackage{algorithm}
\usepackage{algorithmic}
\usepackage{tikz}
\usetikzlibrary{calc,backgrounds}
\usepackage{qcircuit}

\usepackage{xcolor}
\usepackage[normalem]{ulem}
\usepackage{soul}
\usepackage{inconsolata}

\usepackage{hyperref}
\hypersetup{
    pdfstartview={FitH},
    pdfpagemode=UseNone,
    pdfnewwindow=true,
    colorlinks=true,
    linkcolor=blue,
    citecolor=blue,
    filecolor=blue,
    urlcolor=blue
}
\usepackage{hypcap}
\usepackage[capitalise]{cleveref}
\hypersetup{pdfpagemode=UseNone}

\allowdisplaybreaks

\newtheorem{theorem}{Theorem}
\newtheorem{corollary}{Corollary}[theorem]

\renewcommand{\sec}[1]{\hyperref[sec:#1]{Section~\ref*{sec:#1}}}
\newcommand{\app}[1]{\hyperref[app:#1]{Appendix~\ref*{app:#1}}}
\newcommand{\obs}[1]{\hyperref[obs:#1]{Observation~\ref*{obs:#1}}}

\newcommand{\append}[1]{\hyperref[append:#1]{Appendix~\ref*{append:#1}}}

\newcommand{\UTS}{\affiliation{%
Centre for Quantum Software and Information,
University of Technology Sydney, Sydney, NSW 2007, AU}}

\begin{document}
\title{Quantum linear solvers for the Poisson equation: from query counts to Toffoli costs of a physical observable}

\author{Pedro C. S. Costa}\email[Corresponding author: ]{pcs.costa@protonmail.com}\UTS

\begin{abstract}
Quantum linear-system algorithms are usually compared by the queries needed to prepare a solution state, which says little about the cost of computing a physical quantity. We benchmark three solvers with optimal query scaling (the discrete adiabatic quantum walk of Costa et al., Dalzell's kernel-reflection shortcut, and the Low--Su block-preconditioned QSVT solver) on finite-difference Poisson problems, and cost them end to end in logical Toffoli gates. At matched solution-state accuracy, the walk uses the fewest matrix queries on the one- and two-dimensional grids where all three were benchmarked. For $m$ points per axis, our Laplacian block encoding costs $\mathcal O(\log m)$ Toffolis per call. We bound the query cost of estimating a signed spatial average, including amplitude estimation and recovery of the solution norm. We also introduce a local box preconditioner and prove $\kappa_2(P_R)\leq C[(m+1)/(R+1)]^2$ for radius $R$. At $R=3$ it reduces the queries per signed whole-cube average by a factor of $17.8$ on the $8^3$ grid. The more expensive matrix oracle cancels this saving for left preconditioning; only a symmetry-compressed right-preconditioned form lowers the Toffoli count, by about a factor of two on the $16^2$ grid. When both quantum and classical costs are projected under grid refinement, the crossovers with conjugate-gradient methods occur only at runtimes of days or longer per average, even under optimistic hardware assumptions.
\end{abstract}

\maketitle

\section{Introduction}
\label{sec:intro}

A quantum linear system algorithm (QLSA) prepares a state proportional
to the solution of $A\mathbf{x}=\mathbf{b}$~\cite{morales2026quantum}.
The first such algorithm, proposed by Harrow, Hassidim, and
Lloyd~\cite{harrow2009quantum}, scales as
$\mathcal{O}(\kappa^2/\epsilon)$ in the condition number $\kappa$
and target state error $\epsilon$. The same work gave a
complexity-theoretic argument for a lower bound linear in $\kappa$,
leaving open whether the quadratic dependence could be improved.
Variable-time amplitude amplification subsequently achieved
near-linear scaling in $\kappa$~\cite{ambainis2012variable}.
An approach based on a linear combination of unitaries then reduced
the dependence on $1/\epsilon$ from polynomial to
polylogarithmic~\cite{childs2017quantum}.

An early adiabatic solver used random evolution times along an adiabatic path, with a total evolution time of
$\mathcal{O}(\kappa\log(\kappa)/\epsilon)$~\cite{subacsi2019quantum}.
An improved adiabatic schedule reduced the evolution time to $\mathcal{O}(\kappa\,\mathrm{polylog}(\kappa/\epsilon))$
~\cite{an2019quantum}. Combining adiabatic state preparation with polynomial eigenstate filtering gave a query complexity of $\mathcal{O}(\kappa\log(\kappa/\epsilon))$ for fixed matrix sparsity~\cite{lin2020optimal}. A discrete adiabatic quantum walk (QW) followed by a final filter achieved the optimal query complexity
of $\mathcal{O}(\kappa\log(1/\epsilon))$~\cite{costa22}.

Once optimal scaling had been established, the question became how many queries these algorithms require at the condition numbers and accuracies encountered in applications. The discrete adiabatic
theorem gave a large upper bound on the constant factor for the QW~\cite{costa22}. An early analysis of the randomised adiabatic
solver gave a smaller explicit cost bound, suggesting that it could outperform the QW over a range of condition
numbers~\cite{jennings2023efficient}. A numerical comparison on random matrices of varying dimensions and condition numbers found that the QW required roughly an order of magnitude fewer queries. Its observed prefactor was approximately $1{,}200$ times smaller than its earlier upper bound~\cite{costa25}.

More recently, the shortcut method achieved optimal query scaling with a small explicit constant factor using a kernel reflection
implemented by quantum singular value transformation
(QSVT)~\cite{dalzell2024shortcut}. A subsequent study compared the shortcut and QW methods on random non-Hermitian matrices~\cite{costa2026constant}. With the solution norm unknown, the QW had a lower average query cost on the $32\times32$ and $64\times64$ test sets than the shortcut variant that searched
over trial norms. For the $32\times32$ matrices with $\kappa=320$, the shortcut-to-QW cost ratio was approximately $2.3$ at target error $\epsilon=10^{-1}$ and $1.4$ at $\epsilon=10^{-6}$.

A further approach combines block preconditioning with QSVT to prepare the normalised solution state. Once the preconditioner is set, this preparation requires $\mathcal{O}(\kappa\log(1/\epsilon))$ queries to the
matrix block encoding for a target state error
$\epsilon$~\cite{lowsu}. The QSVT inverse polynomial controls the final accuracy directly, without a separate filtering step. The leading constant in this state-preparation bound is unspecified,
motivating a comparison with the QW at the same condition number and target state error.

\paragraph{Benchmarking differential equations.}
These numerical comparisons leave open whether quantum linear system solvers can offer a practical speedup over classical methods. The benchmarks used random matrices and counted the oracle queries
needed to prepare the normalised solution
state~\cite{costa25,costa2026constant}. For a physical application, the cost also depends on the circuit that encodes the matrix and on the quantity extracted from the solution. Reading out all $N$ entries would itself require $\Omega(N)$ output operations.

Linear systems arise in least-squares fitting, regression, and the
numerical solution of differential
equations~\cite{boyd2018linear,leveque2007finite}. Differential equations are of particular interest because the number of unknowns
can grow much faster than the condition number. For example, the finite-difference Dirichlet Laplacian on the unit cube with $m$ interior grid points per axis has $N=m^d$ unknowns in $d$ dimensions, while its condition number scales as $\Theta(m^2)$ in every fixed dimension~\cite{cao2013poisson}.

The appropriate classical comparison depends on the equation. A stationary boundary-value problem can lead directly to a sparse linear system. For a time-dependent problem, an explicit
time-marching method advances the solution one step at a time, whereas an implicit method for a linear evolution equation generally requires a linear solve at each step~\cite{leveque2007finite}.

\paragraph{Preconditioning and observable readout.}
For a symmetric positive definite matrix with condition number $\kappa$, the conjugate-gradient method requires at most
$\mathcal{O}(\sqrt{\kappa}\log(1/\epsilon))$ iterations to reduce the energy-norm error to a fraction $\epsilon$ of its initial value~\cite{saad2003iterative}. Preconditioning can reduce the number of CG iterations, but it takes
time to build the preconditioner and to apply it at each iteration. Quantum preconditioners have also been studied for electromagnetic scattering, elliptic equations, and fluid dynamics~\cite{clader13,deiml26,lapworth25}. In fluid-dynamics benchmarks, the normalisation cost of separately encoding a preconditioner $M$ and a matrix $A$ could offset the improvement in conditioning. Directly encoding the product $MA$ reduced the effective condition number on the tested instances~\cite{lapworth25}.

What remains less clear is how much preconditioning reduces the quantum cost of estimating a physical observable. For the left-preconditioned system $(MA)\mathbf{x}=M\mathbf{b}$, the physical solution is preserved. The quantum solver must encode $MA$ and prepare the transformed source $M\mathbf{b}$. For a signed regional average, it must also estimate the overlap with the averaging weights and, when unknown, recover the physical scale of
the solution. An end-to-end comparison must account for these operations at the same absolute accuracy.

\paragraph{Comparison of three quantum solvers.}
In this work, we benchmark the discrete adiabatic quantum walk, the shortcut solver, and the block-preconditioned QSVT solver on
the same discretised Poisson problems in one and two dimensions. At a common solution-state accuracy, the QW generally has the lowest expected query cost per accepted state on the grids tested.
We also estimate the logical Toffoli cost of the solver circuits. For $m=2^q$ interior points per axis, one call to the unpreconditioned Laplacian block encoding uses $4q-3$ arithmetic Toffolis in one dimension, $6q-3$ in two dimensions, and $8q-3$ in three dimensions. Its cost per call therefore grows logarithmically with $m$ in all three cases. We extend the benchmark to three dimensions, where we compare the filtered walk and Low--Su on the cost of estimating the average over the whole cube, including amplitude estimation.

\paragraph{Local box preconditioning.}
We introduce a preconditioner constructed from local Poisson
solves. For each grid point $j$, we solve the discrete problem
with a unit source at $j$ on a box of radius $R$. Extending this
solution by zero gives column $j$ of $M_R$. Applying
$M_R^{\mathsf T}$ to both sides of the system gives
$P_R=M_R^{\mathsf T}A$ and preserves the physical solution and
its regional averages. For fixed dimension $d$, we prove that
\[
    \kappa_2(A)=\Theta\!\left((m+1)^2\right),
    \qquad
    \kappa_2(P_R)\leq
    C\left(\frac{m+1}{R+1}\right)^2 .
\]
Thus the condition number improves by a factor of at least
$c(R+1)^2$, where $c$ and $C$ are independent of $m$ and $R$.
In particular, choosing $R+1=\lceil\sqrt m\rceil$ gives
$\kappa_2(P_R)=O(m)$. The circuit cost also depends on the
work required to encode the preconditioned matrix at that radius.

In two dimensions, a radius-three box reduces the condition
number from $32.16$ to $1.67$ on the $8^2$ grid
($64\times64$ matrix) and from $116.46$ to $4.80$ on the
$16^2$ grid ($256\times256$ matrix). For the localised source
and a solution-state error tolerance of $10^{-4}$, the expected
number of quantum-walk matrix queries per accepted state,
including the final filter, falls by factors of $21.0$ and
$26.6$, respectively.

For the whole-domain average, we include coherent amplitude
estimation and assume a known conversion norm. On the $8^3$
grid ($512\times512$ matrix), radius-three left preconditioning
reduces the cost at fixed-grid absolute error $10^{-5}$ from
$290{,}674$ to $16{,}376$ matrix queries, a factor of $17.75$.
Classically, box preconditioning reduces the number of
conjugate-gradient iterations needed to certify the same average from $15$ to $3$. To assess how the quantum query savings translate into gate savings, we also cost a right-preconditioned implementation, including its matrix oracle and transformed averaging weight (\cref{app:box-cost}). On the $32^2$ grid ($1024\times1024$ matrix), the radius-three right-preconditioned walk uses a factor of $2.59$ fewer arithmetic Toffolis per average than the plain walk
under the original-circuit timing model (\cref{sec:qw-average-crossover}).

\paragraph{Projected crossover with classical solvers.}
We project the time required to estimate the whole-domain average to absolute error $10^{-5}$, assuming a known conversion norm. In
two dimensions, we calibrate both the quantum circuit costs and the classical solve times on the $32^2$ grid. In three dimensions,
we use arithmetic Toffoli counts on the $16^3$ grid for the filtered quantum walk and Low--Su, and measured classical solve
times on the $8^3$ grid.

At fixed accuracy, we model the quantum time as proportional to $m^2\log m$. Each classical iteration costs $\mathcal O(m^d)$.
We assume that the iteration count grows as $m$ for direct CG and SSOR-PCG and as $m^2$ for CG on the normal equations (CGLS),
giving projected classical times proportional to $m^{d+1}$ and
$m^{d+2}$, respectively. The walk projections use the original adiabatic and filter gate counts. For both quantum solvers, we assume six CCZ
factories and a tenfold increase over the reference quantum throughput ($s_{\rm Q}=10$), giving an effective time of $2.5\,\mu\mathrm{s}$ per arithmetic Toffoli. The classical projection uses the measured throughput ($s_{\rm C}=1$).

In two dimensions, the radius-three walk gives the earliest projected crossing with CGLS, at $m\simeq47{,}137$ and about $378$ years per
average. In three dimensions we compare the plain filtered walk and
Low--Su. Their projected crossings occur at $m\simeq750$ and $643$
against CGLS, and at $m\simeq20{,}191$ and $16{,}034$ against direct CG,
respectively (\cref{fig:qw-crossover}). At $m=1000$, the same model gives
$26.9$ days for the walk, $17.3$ days for Low--Su, $61.1$ days for CGLS,
and $2.27$ hours for direct CG. The separable source and averaging weights also permit direct classical evaluation by a truncated sine sum.

\paragraph{Organisation of the paper.}
\Cref{sec:problem} introduces the discrete Poisson problem and
its quantum linear-system formulation. \Cref{sec:solvers}
describes the discrete adiabatic quantum walk, the
kernel-reflection shortcut, and the Low--Su block-preconditioned
QSVT solver. \Cref{sec:benchmark_method} compares their query
and logical Toffoli costs for solution-state preparation.
\Cref{sec:box-preconditioning} presents the local box
construction, its condition-number bound, and its block encoding.
\Cref{sec:average-readout} derives the error and query complexity
for a signed spatial average. \Cref{sec:poisson-average-benchmark}
benchmarks this observable in two and three dimensions and
compares projected quantum and classical runtimes.
\Cref{sec:discussion} discusses the implications and limitations.
The appendices collect the notation, the solver derivations and circuits, the proofs, the classical validation of the preconditioner and its relation to existing methods, its Toffoli costs, and the classical baselines and timing models behind the crossover projection.

%%%%%%%%%%%%%%%%%%%%%%%%%%%%%%%%%%%%%%%%%%%%%%%%%%%%%%%%%%%%%%%%
\section{Classical and quantum formulations of the stationary Poisson problem}
\label{sec:problem}

We first introduce the boundary-value problem studied in this work: the Poisson equation, which is an ordinary differential equation in one dimension and a partial differential equation in two and three dimensions. We then describe its discretization and formulate the resulting linear
system as a quantum linear systems problem.

\subsection{Finite-difference discretization and classical linear system}

We consider the stationary Poisson equation on the unit domain $\Omega=(0,1)^d$ for $d\in\{1,2,3\}$, with homogeneous Dirichlet boundary conditions,
\begin{equation}
 -\nabla^2 u(\mathbf r)=g(\mathbf r),
\qquad \mathbf r\in\Omega,
\qquad u|_{\partial\Omega}=0.
\end{equation}
We discretize the Laplacian using second-order centered finite differences on a uniform grid with $m$ interior points per coordinate axis and grid spacing $h=1/(m+1)$. In two dimensions, for example, $\tilde{u}_{i,j}$ approximates $u(x_i,y_j)$ at the grid point $(x_i,y_j)=(ih,jh)$, where $i,j\in\{1,\ldots,m\}$. In $d$ dimensions, we collect the $N=m^d$ interior unknowns into a vector $\mathbf u\in\mathbb R^N$ and the corresponding samples of $g$ into $\mathbf g\in\mathbb R^N$.

Let $S_{\ell,+}$ be the shift by one grid point along coordinate axis $\ell$, with zero output when the shift leaves the interior grid, and let $S_{\ell,-}=S_{\ell,+}^\dagger$ be the reverse shift. The centered stencil then gives the $N\times N$ linear system
\begin{align}
\mathcal{L}_d\mathbf u &= \mathbf g \nonumber\\
\mathcal{L}_d &= \frac{1}{h^2}\left(
2dI-\sum_{\ell=1}^{d}\bigl(S_{\ell,+}+S_{\ell,-}\bigr)
\right),
\end{align}
where $\mathcal{L}_d$ is the Laplacian operator.
The eigenvectors of $\mathcal{L}_d$ are products of the one-dimensional discrete sine modes. For a mode index $\mathbf k=(k_1,\ldots,k_d)\in\{1,\ldots,m\}^d$, the normalized eigenvector $\mathbf v_{\mathbf k}$ has components
\begin{equation}
(\mathbf v_{\mathbf k})_{\mathbf i}
=
\left(\frac{2}{m+1}\right)^{d/2}
\prod_{\ell=1}^d
\sin\!\left(\frac{\pi k_\ell i_\ell}{m+1}\right),
\end{equation}
where $i=(i_1,\ldots,i_d)\in\{1,\ldots,m\}^d$. Each sine factor vanishes at the boundary indices $i_\ell=0$ and $i_\ell=m+1$, as required by the homogeneous Dirichlet conditions. Applying the centered stencil along each coordinate axis gives
\begin{equation}
\label{eq:eig_val}
\mathcal{L}_d\mathbf v_{\mathbf k}
= \lambda_{\mathbf k}\mathbf v_{\mathbf k},\,
\lambda_{\mathbf k}
= \frac{4}{h^2}
\sum_{\ell=1}^d
\sin^2\!\left(\frac{\pi k_\ell}{2(m+1)}\right).    
\end{equation}
The smallest eigenvalue occurs at $\mathbf k=(1,\ldots,1)$, and the largest occurs at $\mathbf k=(m,\ldots,m)$. Since $\mathcal{L}_d$ is symmetric positive definite, its spectral condition number is
\begin{equation}
\label{eq:cond_lap}
\kappa_2(\mathcal{L}_d)
= \frac{\lambda_{\max}(\mathcal{L}_d)}{\lambda_{\min}(\mathcal{L}_d)}
= \cot^2\!\left(\frac{\pi}{2(m+1)}\right)
= \Theta(m^2).    
\end{equation}

\subsection{Quantum linear-system formulation}

Consider the discrete Poisson system $\mathcal{L}_d \mathbf{u} = \mathbf{g}$, with $\mathbf{g}\neq 0$. The quantum linear-system problem is to prepare a state whose amplitudes are proportional to the entries of the solution vector $\mathbf{u}$. We encode the classical right-hand-side vector $\mathbf{g} = (g_0,\dots, g_{N-1})^{\mathsf T}$ as the normalized quantum state
\begin{equation}
\ket{g} = \frac{1}{\|\mathbf{g}\|_2}\sum_{j=0}^{N-1}g_j \ket{j},    
\end{equation}
where $\ket{j}$ labels the $j$th interior grid point.

All quantum solvers compared in this work use a \textit{block encoding} to access the Poisson matrix. A unitary $U_{B_d}$ block-encodes $B_d$ if
\begin{equation}
\bigl(\langle 0^a\rvert\otimes I\bigr)
U_{B_d} \bigl(\lvert 0^a\rangle\otimes I\bigr)
=B_d,
\end{equation}
where $a$ is the number of ancilla qubits. Thus $B_d$ is the matrix block corresponding to the ancillas being in the zero state at both input and output.

A block of a unitary has operator norm at most one. We therefore set
\begin{equation}
\alpha_d = \frac{4d}{h^2}, \quad B_d = \frac{\mathcal{L}_d}{\alpha_d}.    
\end{equation}
The spectrum derived above gives $\|\mathcal L_d\|_2 \leq \alpha_d$. The centered finite-difference stencil then yields 
\begin{equation}
\label{eq:B_d}
B_d
= \frac12 I
-\frac{1}{4d}\sum_{\ell=1}^{d}
\bigl(S_{\ell,+}+S_{\ell,-}\bigr).
\end{equation}
The shift decomposition is the starting point for the block-encoding circuit. In two dimensions, the four shifts along the $x$ and $y$ axes each have coefficient $-1/8$.

The target quantum state is
\begin{equation}
\label{eq:target_sol}
\ket{u} = \frac{B_d^{-1}\ket{g}}{\|B_d^{-1}\ket{g}\|_2} = \frac{1}{\|\mathbf{u}\|_2}\sum_{j_1,\dots,j_d}u_{j_1\dots,j_d}\ket{j_1}\cdots \ket{j_d}.    
\end{equation}
Here we relabel the interior grid points from $0$ to $m-1$ along each axis and use $q=\lceil\log_2 m\rceil$ qubits per coordinate register. The classical system implies
\begin{align}
B_d\lvert u\rangle
&=\frac{1}{\alpha_d\|\mathbf u\|_2}
  \sum_i\left(\sum_j (\mathcal{L}_d)_{ij}u_j\right)\lvert i\rangle\nonumber\\
&=\frac{1}{\alpha_d\|\mathbf u\|_2}\sum_i g_i\lvert i\rangle \nonumber\\
&=\frac{\|\mathbf g\|_2}{\alpha_d\|\mathbf u\|_2}\lvert g\rangle .
\end{align}
Rescaling $\mathcal{L}_d$ leaves the normalized solution state unchanged. To recover the physical regional average from an overlap with that state, we must restore the solution scale $\|\mathbf u\|_2$.
The inverse of the smallest encoded eigenvalue is
\begin{equation}
\frac{1}{\lambda_{\min}(B_d)}
= \frac{\alpha_d}{\lambda_{\min}(\mathcal{L}_d)}
= \Theta(m^2).    
\end{equation}
This quantity sets the spectral scale for inversion and filtering. The condition number is invariant under the scalar rescaling, so $\kappa_2(B_d)=\kappa_2(\mathcal{L}_d)$.

%%%%%%%%%%%%%%%%%%%%%%%%%%%%%%%%%%%%%%%%%%%%%%%%%%%%%%%%%%%%%%%%%%%%
\section{Optimal quantum linear-system solvers}
\label{sec:solvers}

We compare three methods for preparing the normalised solution
of $\mathcal L_d\mathbf u_m=\mathbf g_m$. We write the solvers
in terms of the positive rescaled Laplacian
$B_d=\mathcal L_d/\alpha_d$, with $\alpha_d=4d/h^2$, and the
source oracle $U_g\ket{0^n}=\ket{g}$. Their common target is \cref{eq:target_sol}. Writing $\theta_m=\pi/[2(m+1)]$, the smallest and largest
eigenvalues of $B_d$ are $\sin^2\theta_m$ and
$\cos^2\theta_m$, respectively.

The shift circuit in \cref{sec:laplacian-block-encoding} uses
the signed stencil
\begin{equation}
    \hat{\mathcal L}_d
    =-B_d
    =-\frac12 I+\frac{1}{4d}\sum_{\ell=1}^d
      \bigl(S_{\ell,+}+S_{\ell,-}\bigr).
    \label{eq:rescL}
\end{equation}
If $U_{\hat{\mathcal L}_d}$ encodes this stencil, then
$U_{B_d}=-U_{\hat{\mathcal L}_d}$ encodes the positive matrix
used in the solver description. For a controlled call, the
sign change is implemented by a $Z$ gate on the control and
adds no arithmetic Toffolis. In particular, the walk
interpolates from $I$ to $B_d$.

Equivalently, the physical system can be written as
$\hat{\mathcal L}_d\mathbf u_m=\hat{\mathbf g}_m$, with
$\hat{\mathbf g}_m=-\mathbf g_m/\alpha_d$. In this convention
the normalised source is $\ket{\hat g_m}=-\ket{g}$, so
$\hat{\mathcal L}_d^{-1}\ket{\hat g_m}=B_d^{-1}\ket{g}$.
Both conventions therefore give the same solution state,
including the phase used for the signed regional average.

\subsection{Discrete adiabatic quantum walk}
\label{sec:discrete-adiabatic}

The discrete adiabatic solver of Costa et al.~\cite{costa22} prepares the normalised solution in two stages. First, it starts from the normalised source state and applies a sequence of quantum walk steps. At each step, the solver changes an auxiliary Hamiltonian so that the state approximately follows its zero-energy eigenspace. At the endpoint of the interpolation, the zero-energy eigenspace
contains the exact normalised solution $\ket{u_m}$ in the designated ancilla sector.

A finite number of walk steps leaves some amplitude outside the
target eigenspace. The solver suppresses this component with a
Dolph--Chebyshev filter, implemented as a linear combination of
powers of the final walk. Conditioning on the ancilla outcome
that selects the solution gives an approximation to $\ket{u_m}$.
Our cost includes both the interpolation steps and the controlled
walk steps used by the filter. Appendix~\ref{app:discrete-adiabatic}
gives the corresponding circuits.

\subsection{Kernel-reflection shortcut}
\label{sec:shortcut}

Dalzell's shortcut~\cite{dalzell2024shortcut} augments the linear
system with a reference state and uses a trial solution norm $t$
to define an operator $G_t$. Starting from the reference state,
the solver uses QSVT to
approximate the reflection $2\Pi_{\ker G_t}-I$ about the kernel
of $G_t$. With an exact reflection, a successful projection onto
the original system space yields the normalised solution. The
trial norm determines the probability of this projection, which
reaches one when $t$ equals the solution norm.

For the unknown-norm benchmark we use the near-optimal random trial-norm variant analysed in Ref.~\cite{costa2026constant}. We sample $t$ and repeat the
preparation with a fresh trial value whenever the projection
fails~\cite{costa2026constant}. We implement the QSVT reflection
at intermediate accuracy, so the overlap of the accepted state
with the exact solution can depend on $t$. We then apply the same
endpoint filter used by the discrete adiabatic solver~\cite{costa22}.
A smaller overlap with the solution can require a higher filter degree to
reach the prescribed final state error and can reduce the
probability of passing the filter. The expected cost per accepted
solution state includes the matrix queries in every preparation
trial, the filter steps applied after a successful projection, and the cost of restarting when the filter rejects.
Appendix~\ref{app:shortcut_2} gives the circuit construction and derives the projection success probability.

\subsection{Low--Su block-preconditioned QSVT solver}
\label{sec:pre}

The Low--Su variant~\cite[Sec.~6.1, Theorem~4]{lowsu} uses the
left-preconditioned matrix $A_s=\bigl[I+(s-1)\ket{b}\!\bra{b}\bigr]A$ where $0<s\leq1$ and $\ket{b}$ is the normalised right-hand side. For the Poisson circuit, $A=B_d$, $\ket b=\ket g$, and $U_b=U_g$. Since $A_s^{-1}\ket{b}=s^{-1}A^{-1}\ket{b}$, the preconditioner
increases the solution norm by a factor $1/s$ while preserving
the normalised solution state. We choose $s$ to balance this gain against its effect on the smallest singular value of $A_s$.

Each query to the block encoding of $A_s$ or its adjoint uses one
matrix-oracle call, to $U_A$ or $U_A^\dagger$, respectively.
To rescale the source component, the circuit applies $U_b^\dagger$
to map $\ket{b}$ to $\ket{0^n}$, performs a flag rotation
conditioned on $\ket{0^n}$, and applies $U_b$ to restore the
original basis. Thus an inversion attempt with $L$ preconditioned
queries uses $L$ matrix-oracle calls and $2L+1$ source-oracle
calls, including the initial preparation of $\ket{b}$. We choose
the degree of the inverse QSVT polynomial so that the normalised
output conditioned on success meets the target solution-state
error directly. No separate endpoint filter is required.
Appendix~\ref{app:low-su} gives the block encoding, the choice
of $s$, the success probability, and the final error bound.

%%%%%%%%%%%%%%%%%%%%%%%%%%%%%%%%%%%%%%%%%%

\section{Benchmark solution-state preparation}
\label{sec:benchmark_method}

We compare the discrete adiabatic quantum-walk solver, Dalzell's shortcut, and the Low--Su block-preconditioned QSVT solver on the same discrete Poisson systems. We first count the oracle queries needed to prepare the normalized solution state. We then translate
these queries into logical Toffoli counts using the corresponding circuits. 

\subsection{Benchmark instances}

We perform tests in dimensions $d\in\{1,2\}$ on $\Omega=(0,1)^d$,
with $m=2^q$ interior grid points per axis, where $q\geq2$.
The grid spacing is $h=1/(m+1)$, and the total number of interior
points is $N=m^d$. We use the localized forcing
\begin{equation}
    g(\mathbf r)=\mathbf 1_{R_g}(\mathbf r),
    \qquad R_g=(0,1/4)^d,
    \label{eq:benchmark-forcing}
\end{equation}
where $\mathbf 1_{R_g}$ equals one inside $R_g$ and zero outside.
The source occupies the same physical region as the mesh is
refined. It excites multiple sine modes, so inversion changes
their relative amplitudes in the normalized solution state.

On these grids, the source region $R_g$ in \cref{eq:benchmark-forcing} contains the first $m/4$ interior points along each axis. In zero-based indexing, their coordinate labels run from $0$ to
$m/4-1$. The two most significant bits of each coordinate register
are therefore fixed to zero, while the remaining $q-2$ bits take
all possible values. Since the source equals one on $R_g$ and
zero elsewhere, the normalised source state is
\begin{equation}
\ket{g} = \left( \ket{00}\otimes\ket{+}^{\otimes(q-2)}
    \right)^{\otimes d}.
    \label{eq:benchmark-source-state}
\end{equation}
The preparation circuit $U_g$ applies $d(q-2)$ Hadamard gates
and uses zero Toffolis. We count every call to $U_g$ and $U_g^\dagger$ in the query benchmark and account separately
for the circuit costs of controlled calls and source reflections.

We compute the reference solution of the discrete system using a discrete sine transform and use it to assess the accuracy of the accepted quantum output. 

\subsection{Accuracy criteria}

Let $\mathbf u$ contain the exact continuum solution sampled at the grid points, let $\mathbf u_m$ be the exact solution of the
discrete linear system, and let $\tilde{\mathbf u}_m$ be an approximate physical solution. In a common norm,
\begin{align}
    \|\mathbf u-\tilde{\mathbf u}_m\|
    &\leq
    \underbrace{\|\mathbf u-\mathbf u_m\|}_{\epsilon_m}
    +
    \underbrace{\|\mathbf u_m-\tilde{\mathbf u}_m\|}
               _{\epsilon_{\mathrm{solve}}}.
    \label{eq:benchmark-error-split}
\end{align}
The first term measures the error from discretization and the
second measures the error from solving the discrete system.
When the objective is to improve the physical solution by grid
refinement, we choose the solver tolerance so that the second
term is comparable to or smaller than the first. Because the source jumps from one to zero at the edge of $R_g$,
we estimate the discretisation error on each mesh using the same
error measure as in the benchmark. For the normalized solution state, we compare the normalized samples of the continuum solution with the normalized solution of the discrete system. 

For the solution-state benchmark, we compare the normalized output
conditioned on success, $\ket{\tilde u_m}$, with the exact normalized
discrete solution $\ket{u_m}$. Since a global phase does not affect
the prepared state, we use the phase-aligned two-norm error
\begin{equation}
\label{eq:epsi_sol}
\varepsilon_{\mathrm{sol},m}
= \min_{\theta\in\mathbb R}
    \bigl\|\ket{\tilde u_m}-e^{i\theta}\ket{u_m}\bigr\|_2.
\end{equation}
At each grid size $m$, we set the same target solution-state error
$\epsilon_{\mathrm{sol}}(m)$ for all three solvers. For each solver, we vary the walk length or polynomial degree, as applicable, and
evaluate the phase-aligned error $\varepsilon_{\mathrm{sol},m}$ of
the state conditioned on success. For an ensemble of accepted shortcut trials with density matrix $\rho_{\rm acc}$, the corresponding pure-target distance is $[2(1-\sqrt{\langle u_m|\rho_{\rm acc}|u_m\rangle})]^{1/2}$. The ensemble weights condition on acceptance. For a pure output this reduces to \cref{eq:epsi_sol}. Among the tested configurations satisfying $\varepsilon_{\mathrm{sol},m}\leq\epsilon_{\mathrm{sol}}(m)$, we select the one with the fewest expected Laplacian-oracle queries
per accepted state. Figure~\ref{fig:three-solver-mesh} reports this
query count.

\subsection{Query counts and logical Toffoli costs}

All three solvers use the same underlying block encoding $U_{B_d}$ (\cref{sec:laplacian-block-encoding})
of the positive rescaled Laplacian $B_d$, \cref{eq:B_d}, and the same source-preparation
circuit $U_g$, with $U_g\ket{0^n}=\ket{g}$. We count matrix-oracle
calls separately from calls to $U_g$ and $U_g^\dagger$. To estimate
logical Toffoli costs, we charge each call according to the circuit
used at that stage, including any additional controls.

\begin{itemize}
    \item \textit{Discrete adiabatic quantum walk.}
    Each attempt starts with one call to $U_g$. Each adiabatic or controlled filter step counts as one Laplacian query. The source-query
    benchmark counts one $U_g,U_g^\dagger$ pair per adiabatic step. For the reference gate estimate, we cost the original circuit with
    two source reflections per adiabatic step, each using one such pair
    (\cref{tab:solver-toffolis-per-call}).
    
    \item \textit{Unknown-norm shortcut.}
    We sample the trial norm $t$ classically and count the matrix
    and state-preparation calls used by the QSVT kernel reflection.
    A successful projection onto the original system space is
    followed by the same endpoint filter used for the quantum walk.
    The expected count per accepted state includes failed trials
    and the filter steps executed before acceptance or rejection.

    \item \textit{Low--Su block-preconditioned QSVT.}
    The inverse QSVT sequence queries the block encoding of
    $[I+(s-1)\ket{g}\!\bra{g}]B_d$ or its adjoint. Each product
    query uses one application of $U_{B_d}$ or $U_{B_d}^\dagger$
    and one application each of $U_g$ and $U_g^\dagger$.
    Including the initial preparation of $\ket{g}$, an inversion
    attempt with $L$ product queries uses $L$ matrix queries,
    $L+1$ calls to $U_g$, and $L$ calls to $U_g^\dagger$.
    We choose the inverse polynomial so that the accepted state
    meets the target accuracy without a separate final filter.
\end{itemize}

Let $Q_j$ be the number of calls to circuit $j$ and let $T_j$ be
its Toffoli count per call. The total Toffoli count is
\begin{equation}
    T_{\mathrm{total}}
    = \sum_j Q_j T_j + T_{\mathrm{extra}},
    \label{eq:benchmark-toffoli-conversion}
\end{equation}
where $T_{\mathrm{extra}}$ includes the Toffoli gates for any reflections, flag checks, and arithmetic outside those circuits. If a stage is repeated independently until acceptance, its expected Toffoli count per accepted state is the mean count per
attempt divided by the acceptance probability. We charge reusable setup once for the attempts that share it.

\subsection{Solution-state preparation under grid refinement}
\label{sec:three-solver-grid-comparison}

\begin{figure}[t]
\centering
\includegraphics[width=.85\linewidth]{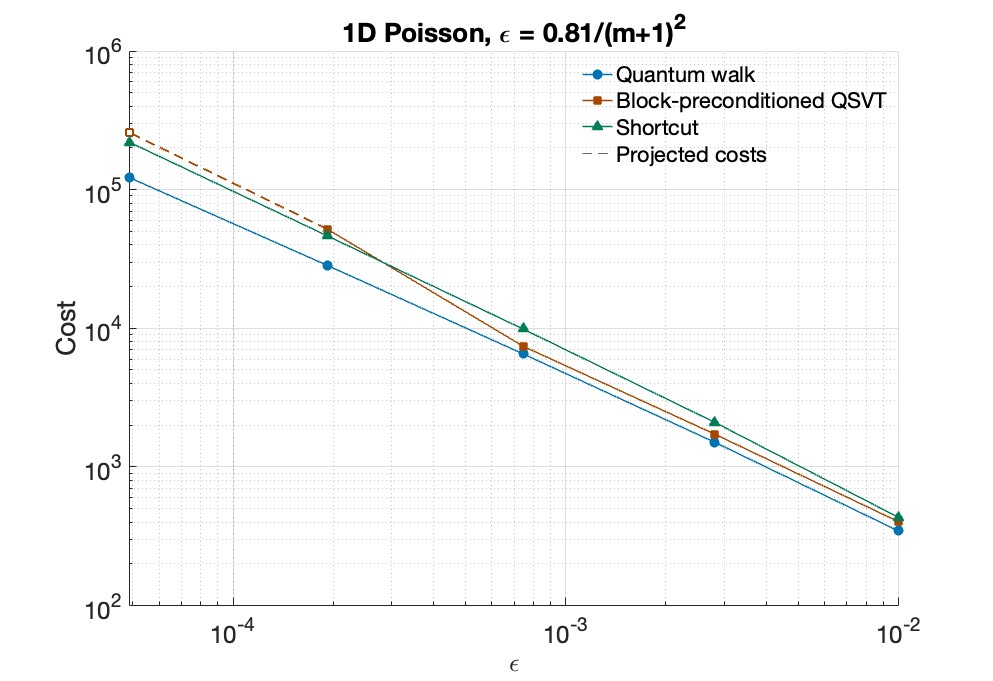}\hfill
\includegraphics[width=.85\linewidth]{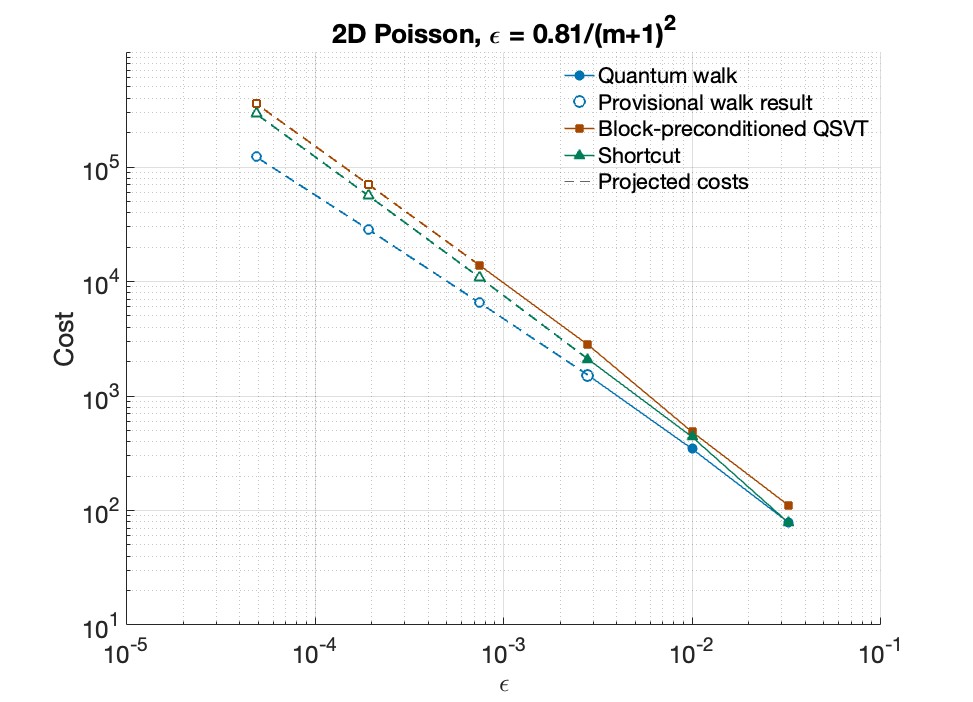}
\caption{Expected number of calls to the Laplacian block encoding
$U_{B_d}$ per accepted solution state in 1D (top) and 2D (bottom).
Adjoint and controlled calls each count as one query. All three
solvers use the same target error, $\epsilon_{\rm sol}(m)=0.81/(m+1)^2$.  Dashed segments show
projected costs. The 2D walk value at $m=16$ is a preliminary
estimate. For $m>16$, we estimate the 2D walk cost by scaling the
1D walk cost at the same grid size by the 2D-to-1D cost ratio
measured at $m=8$.}
\label{fig:three-solver-mesh}
\end{figure}

Figure~\ref{fig:three-solver-mesh} compares the expected number of Laplacian block-encoding queries per accepted solution state for the
discrete adiabatic quantum walk, the unknown-norm shortcut, and
Low--Su block-preconditioned QSVT. Each elementary walk step or
QSVT matrix query counts as one call to $U_{B_d}$ or its adjoint,
including controlled calls. For the walk and the shortcut, the count
includes the controlled endpoint steps executed during filtering.
Source-oracle calls are counted separately.

For each grid size $m$, we require the achieved solution-state error
to satisfy $\varepsilon_{\rm sol,m}\leq\epsilon_{\rm sol}(m)$, where
$\epsilon_{\rm sol}(m)=0.81/(m+1)^2$. Moving to the left therefore
corresponds to a finer grid and a tighter error target. The curves
cover $d=1,2$. The circuit estimates below also cover $d=3$.

In 1D the walk has the lowest recorded query cost at every grid size with data for all three methods. At $m=32$, the costs are $6536$ for the walk, $7427$ for Low--Su, and $9879$ for the shortcut. At $m=64$
the walk still has the lowest cost ($28440$), while the shortcut ($46464$) falls below Low--Su ($51994$). In 2D the shortcut and walk
are nearly tied at $m=4$ ($78.64$ and $78.93$, respectively). At $m=8$, the costs are $345.78$ for the walk, $439.74$ for the
shortcut, and $486.76$ for Low--Su. The preliminary walk estimate gives the same ordering at $m=16$. There is no directly benchmarked three-way comparison on a larger 2D grid. Appendix~\ref{app:numerical-tests-support} reports how the normalized query cost and prefilter error vary with target accuracy at fixed grid size in one and two dimensions. 

We stress that at each grid size $m$, all three solvers use the same discrete Poisson problem, with the same Laplacian, localized source (\cref{eq:benchmark-forcing}), and target solution-state error $\epsilon_{\rm sol}(m)=0.81/(m+1)^2$.

\paragraph{Logical circuit cost as a function of grid size.}
Let $m=2^q$ be the number of interior points per axis. A
$d$-dimensional grid has $N=m^d$ interior points, so the solution
register uses $n=dq$ qubits. All three solvers use the Laplacian
block encoding $U_{B_d}$ described in \cref{sec:laplacian-block-encoding} and costed in \cref{sec:spatial-toffoli}.
For $d=1,2,3$, one application of $U_{B_d}$ or $U_{B_d}^\dagger$
costs
\begin{equation}
    T_{B_d}(d,m)=2(d+1)\log_2 m-3
    \label{eq:spatial-grid-cost}
\end{equation}
arithmetic Toffolis. This count includes coordinate routing, the
Dirichlet boundary check, and the controlled increment. For
$q\geq2$, preparing the localised source state in
\cref{eq:benchmark-source-state} uses $d(q-2)$ Hadamards and zero
Toffolis per unconditional application of $U_g$.

Table~\ref{tab:solver-toffolis-per-call} gives the arithmetic
Toffoli cost of each listed operation, including its Laplacian-oracle
call. Each adiabatic walk step uses one matrix query by coherently
selecting between $U_{B_d}$ and $U_{B_d}^\dagger$. The two
controlled-$Z$ gates used for this selection contribute zero
Toffolis. The reference step also includes two source reflections
and one signal-register reflection. For the localised source,
$U_g$ uses only Hadamards. The Toffoli cost of each source
reflection comes from its controlled phase test.

The quantum walk and the shortcut use the same final filter, implemented as a linear combination of powers of the endpoint walk. The filter's $\mathrm{PREP}$ circuit prepares the coefficients in an ancilla register, $\mathrm{SELECT}$ applies the selected walk power, and $\mathrm{PREP}^\dagger$ unprepares the register before the success check. The filter row counts one controlled walk step
inside $\mathrm{SELECT}$. It includes one matrix query and the four arithmetic Toffolis for the additional control in the reference circuit.
The coefficient preparation, its inverse, and any selection gates outside these steps are separate costs.

For the shortcut, the kernel-reflection polynomial has degree
$2\ell$~\cite[Appendix~A.2]{costa2026constant}. Each trial uses
$\ell$ calls to $U_{G_t}$ and $\ell$ to $U_{G_t}^\dagger$, so
these calls contribute $2\ell$ times the ``Shortcut kernel''
entry in Table~\ref{tab:solver-toffolis-per-call}. For trials that
reach the final filter, each executed filter step is charged at the controlled endpoint rate in the same table.

For Low--Su, a degree-$L$ inverse QSVT polynomial uses $L$ product queries per inversion attempt, contributing $L$
times the ``Low--Su product'' entry. We choose $L$ to meet
the target solution-state accuracy upon successful postselection,
without a separate endpoint filter. QSVT signal phases and rotation
synthesis are accounted for separately for both solvers.

\begin{table}[t]
    \centering
    \small
    \setlength{\tabcolsep}{3pt}
    \caption{Arithmetic Toffolis per circuit application for $m=2^q$ interior points per axis. Each row includes one Laplacian query. The two endpoint rows refer to a single controlled walk step in the filter. Signal-phase rotations and filter-coefficient preparation are accounted for separately.}
    \label{tab:solver-toffolis-per-call}
    \begin{tabular}{@{}lccc@{}}
    \hline
    \textbf{Operation} & \textbf{1D} & \textbf{2D} & \textbf{3D} \\
    \hline
    Laplacian $U_{B_d}$ & $4q-3$ & $6q-3$ & $8q-3$ \\
    Adiabatic step & $8q+5$ & $14q+7$ & $20q+9$ \\
    Endpoint (original) & $8q+9$ & $14q+11$ & $20q+13$ \\
    Endpoint (simplified) & $6q+9$ & $10q+11$ & $14q+13$ \\
    Shortcut kernel & $6q-2$ & $10q-2$ & $14q-2$ \\
    Low--Su product & $6q-5$ & $10q-5$ & $14q-5$ \\
    \hline
    \end{tabular}
\end{table}

\paragraph{Expected Toffolis per accepted solution state.}
For each grid size, we multiply each solver operation's Toffoli
cost in \cref{tab:solver-toffolis-per-call} by its expected number
of applications per accepted state, including failed attempts.
The quantum walk uses adiabatic steps and filter steps, the
shortcut uses kernel queries and filter steps, and Low--Su uses
product queries during inversion.

Each table entry already includes its Laplacian-oracle call.
In a full accounting, filter-coefficient preparation and selection, QSVT signal tests, and amplification contribute wherever they occur outside the listed operations. The timing projections specify which arithmetic contributions are included (\cref{sec:qw-average-crossover}).
\Cref{app:worked-example} illustrates the calculation on the $8\times8$ grid and gives the corresponding CNOT and logical-qubit
counts.
%%%%%%%%%%%%%%%%%%%%%%%%%%%%%%%%%%%%%%%%
\section{Local box preconditioning}
\label{sec:box-preconditioning}

\subsection{Construction of the local box preconditioner}
\begin{figure}[h]
    \centering
    \includegraphics[width=\linewidth]{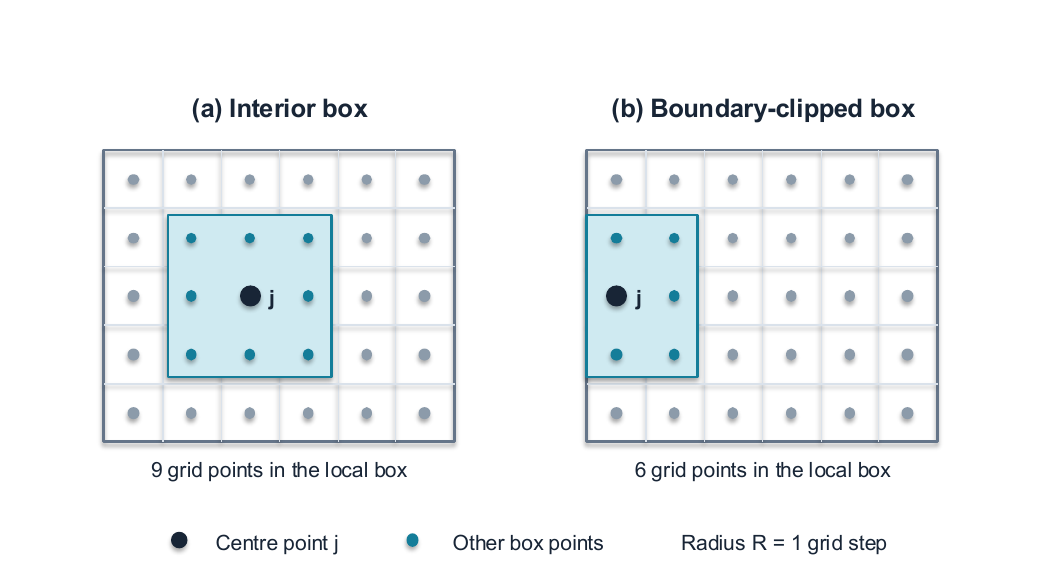}
    \caption{\label{fig:box_prec}Local boxes $\mathcal{B}_j$ on a two-dimensional Poisson grid for radius $R=1$. The dark dot marks the centre $j$, and the grid points
    in the blue shaded region, including $j$, form $\mathcal{B}_j$.
    (a) The full interior box contains nine unknowns.
    (b) The box clipped along one boundary contains six unknowns.}
\end{figure}

Let $Ax=b$ be the discrete system on a grid with $N=m^d$ unknowns, and let $\mathbf{k}_j \in \mathbb{Z}^d$ denote the grid coordinates of unknown $j$. For a nonnegative integer $R$, define  the local box centred at $j$ by 
\begin{equation}
 \mathcal{B}_j = \{i \in \{1,\dots, N\}: \|\mathbf{k}_i - \mathbf{k}_j\|_{\infty} \leq R\}.   
\end{equation}
A full box contains $(2R +1)^d$ grid points, see \cref{fig:box_prec} for $R=1$ and $d=2$. Near the physical boundary, the box contains only the unknowns present in the assembled
system. Write $\mathcal B_j=\{i_1,\ldots,i_{n_j}\}$, where
$n_j=|\mathcal B_j|$.

The restriction matrix $E_j\in\mathbb R^{n_j\times N}$ selects the entries
of a full-grid vector $v$ indexed by $\mathcal B_j$. For example, when
$d=1$, $N=6$, $R=1$, and $j=4$, the box is $\mathcal B_4=\{3,4,5\}$. Restriction and zero extension then give
\begin{equation}
E_4v=(v_3,v_4,v_5)^{\mathsf T},
\quad
E_4^{\mathsf T}(E_4v)=(0,0,v_3,v_4,v_5,0)^{\mathsf T}.   \end{equation}
Thus $E_j^{\mathsf T}$ extends a local vector by zero outside $\mathcal B_j$. The local matrix $A_j=E_jAE_j^{\mathsf T}$ is the principal submatrix of $A$ whose rows and columns are indexed by
$\mathcal B_j$.

The $j$th column of $A^{-1}$ is the solution of $Ax=e_j$, where $e_j\in \mathbb{R}^N$ has a one at grid point $j$ and zeros elsewhere. To approximate this column, we solve the unit-source problem only on the local box $\mathcal{B}_j$. We set the solution entries outside $\mathcal{B}_j$ to zero and impose the equations of $Ax=e_j$ at the grid points inside the box. Writing the full-grid approximation as $E_j^{\mathsf T}z_j$, where $z_j \in \mathbb{R}^{n_j}$ contains the values inside the box, we obtain
\begin{equation}
E_jAE_j^{\mathsf T}z_j =E_j e_j,    
\end{equation}
or $A_jz_j=E_je_j$. In the example above, $E_4e_4=(0,1,0)^{\mathsf T}$.
If $z_4=(a,b,c)^{\mathsf T}$, its zero extension is the fourth column
of $M_R$, namely $(0,0,a,b,c,0)^{\mathsf T}$. In general,
\begin{equation}
M_R e_j=E_j^{\mathsf T}z_j, \qquad
M_R= \begin{bmatrix}
E_1^{\mathsf T}z_1 & \cdots & E_N^{\mathsf T}z_N
\end{bmatrix}.
\end{equation}

We apply $M_R^{\mathsf T}$ to both sides of $Ax=b$ to obtain
\begin{equation}
    P_R x=g_R,
    \qquad
    P_R=M_R^{\mathsf T}A,
    \qquad
    g_R=M_R^{\mathsf T}b.
    \label{eq:box-preconditioned-system}
\end{equation}
The original solution $x$ satisfies this equation because $M_R^{\mathsf T}Ax=M_R^{\mathsf T}b$. For the operators covered by \cref{thm:local-box-condition-number},
$P_R$ is always invertible (\cref{app:local-box-condition-proof}), so $x$
is its unique solution.

%%%%%%%%%%%%%%%%%%%%%%%

\subsection{Classical validation}
For the two-dimensional Dirichlet problem on grids with $m=8,16,32$, a radius-three box reduces the Poisson condition number from $32.16$ to $1.67$, from $116.46$ to $4.80$, and from $440.69$ to $17.53$. At fixed radius, $\kappa_2(P_R)$ still grows under refinement. With reaction and drift ($\alpha=4$, $b=8$) on the $32\times32$ grid, the condition number falls from $265.06$ to $11.70$. Direct solves of the original and preconditioned systems agree to within a relative two-norm difference of $6.35\times10^{-15}$. \Cref{app:classical-validation} gives the full results, including \cref{tab:classical-box-cdr}.

\subsection{Condition-number improvement from local box preconditioning}
\label{sec:local-box-condition-number}
The numerical results show that increasing the box radius from $R=2$ to $R=3$ improves the conditioning of the discrete system on each grid tested. We now ask how this improvement depends on the grid size $m$ and the box radius $R$. The following theorem, whose proof is given in \cref{app:local-box-condition-proof}, 
bounds the spectral condition number of $P_R=M_R^{\mathsf T}
\mathcal{L}_{\alpha,\beta}$ in terms of both parameters. 

\begin{theorem}[Condition number of the local box system]
\label{thm:local-box-condition-number}
Fix a dimension $d\geq 1$, a reaction coefficient $\alpha\geq 0$, and a constant drift vector $\boldsymbol{\beta}\in\mathbb{R}^d$.
Let $\mathcal{L}_{\alpha,\boldsymbol{\beta}}$ be the $h^2$-scaled centred-difference matrix for the operator
\begin{equation}
-\nabla^2+\boldsymbol{\beta}\cdot\nabla+\alpha I,
    \qquad
    \boldsymbol{\beta}\cdot\nabla
    =\sum_{\ell=1}^{d}\beta_\ell\,\partial_{x_\ell},    
\end{equation}
on $(0,1)^d$ with homogeneous Dirichlet boundary conditions.
Let $m$ be the number of interior grid points per coordinate
direction and set $h=1/(m+1)$. Assume that
$h|\beta_\ell|/2\leq\rho$ in every coordinate direction, for
some fixed $0\leq\rho<1$.

For each integer radius $0\leq R\leq m-1$, construct $M_R$
from the exact local box solves defined above and set
$P_R=M_R^{\mathsf T}\mathcal{L}_{\alpha,\boldsymbol{\beta}}$.
Then
\begin{equation}
\label{eq:local-box-condition-bound}
\begin{aligned}
    \kappa_2(\mathcal{L}_{\alpha,\boldsymbol{\beta}})
        &=\Theta\!\left((m+1)^2\right)\\
    \kappa_2(P_R)
        &\leq C\left(\frac{m+1}{R+1}\right)^2 .
\end{aligned}
\end{equation}
Consequently, the condition-number reduction satisfies
\begin{equation}
\label{eq:local-box-condition-gain}
    \frac{\kappa_2(\mathcal{L}_{\alpha,\boldsymbol{\beta}})}
         {\kappa_2(P_R)}
    \geq c(R+1)^2 .
\end{equation}
The constants $c,C>0$ may depend on $d$, $\alpha$,
$\boldsymbol{\beta}$, and $\rho$, and are independent of $m$ and $R$.
\end{theorem}

The two-dimensional tests in Table~\ref{tab:classical-box-cdr} take $\boldsymbol{\beta}=(b,b)$. For the pure Poisson problem ($\alpha=0$ and $\boldsymbol{\beta}=\mathbf{0}$), the original matrix has the same condition number in every dimension,
\begin{equation}
    \kappa_2(\mathcal{L}_{0,\mathbf{0}})
    =\cot^2\!\left(\frac{\pi}{2(m+1)}\right).
\end{equation}
For fixed $R$, the theorem gives an $O(m^2)$ upper bound on
$\kappa_2(P_R)$. Choosing $R+1=\Theta(\sqrt{m})$ improves this bound to $O(m)$ and guarantees a condition-number reduction by a factor of at least order $m$.

\paragraph{Relation to existing preconditioners.}
The local box preconditioner is a sparse approximate inverse~\cite{GroteHuckle1997,Benzi2002} whose columns solve local Dirichlet problems exactly instead of fitting the residual in least squares. In terms of the box length $H=(R+1)h$, our bound has the same $H^{-2}$ dependence as the classical one-level additive Schwarz bound~\cite{ToselliWidlund2005}. \Cref{app:related-preconditioners} compares the construction with these methods and with earlier quantum preconditioners~\cite{clader13,ShaoXiang2018,Tong2021}.

\subsection{Block encoding of the local-box preconditioned matrix}
\label{sec:box-block-encoding}

For the signed rescaling $A=\hat{\mathcal L}_d$ and $b=\hat{\mathbf g}_m$, \cref{eq:box-preconditioned-system} gives $P_R\mathbf u_m=M_R^{\mathsf T}\hat{\mathbf g}_m$. The circuit prepares the normalised transformed source and encodes $P_R/\alpha_R$.

Since the Poisson matrix is symmetric, row $j$ of $P_R$ is $(A E_j^{\mathsf T}z_j)^{\mathsf T}$. The local equation gives a unit entry at $j$ and zeros elsewhere inside $\mathcal B_j$. Outside the box, the nearest-neighbour stencil can reach only grid points one step beyond a face. Each of the $2d$ faces has at most $(2R+1)^{d-1}$ such neighbours, giving at most $1+2d(2R+1)^{d-1}$ nonzero entries per row. For $R=2,3$ the bounds are $21,29$ in two dimensions and $151,295$ in three.

The circuit combines these displacements as a linear combination of phased modular shifts (\cref{app:box-block-encoding}). It gives an $(\alpha_R,b_R+1,0)$-block encoding $\mathcal U_R$, where $b_R=\lceil\log_2|\mathcal D_R|\rceil$ and $\mathcal D_R$ contains the displacements with nonzero coefficients. For the tested boxes with a full interior stencil, $\alpha_R=2$. At $m=8$ and $R=3$, the inverse encoded gap $\alpha_R/\sigma_{\min}(P_R)$ is $2.84$ in two dimensions and $2.67$ in three.

Preconditioning reduces the number of matrix queries but increases
the Toffoli cost of each query. In two dimensions ($d=2$), on a
$16\times16$ grid, the plain Laplacian costs $21$ Toffolis per
query. The radius-three box oracle costs $551$, or $413$ with symmetry compression. In three dimensions ($d=3$), on an
$8\times8\times8$ grid, the plain Laplacian also costs $21$
Toffolis per query. The radius-three box oracle costs $2543$,
or $1144$ with symmetry compression (\cref{app:box-cost}).
Thus, to save Toffolis on matrix queries alone, the compressed
oracle must reduce the query count by a factor greater than $19.7$ on the two-dimensional grid and $54.5$ on the
three-dimensional grid.

%%%%%%%%%%%%%%%%%%%%%%%%%%%%%%%%%%%%%%%%

\section{End-to-end cost of averaging over a subdomain}
\label{sec:average-readout}

\subsection{Estimating a signed spatial average}
\label{sec:signed-observable}

Let $u$ be the continuum solution on the spatial domain $\Omega$,
and let $R\subseteq\Omega$ be a fixed subdomain of positive volume.
We consider the spatial average
\begin{equation}
\label{eq:spat_avg}
    J=\frac{1}{|R|}\int_R u(\mathbf r)\,\mathrm d\mathbf r.
\end{equation}
On a grid of resolution $m$, we approximate $J$ by
$J_m=\mathbf w_m^{\mathsf T}\mathbf u_m$, where $\mathbf u_m$
is the discrete solution and $\mathbf w_m$ contains the quadrature
weights for the average over $R$. A quantum estimate $Q_m^{(J)}$
satisfies
\begin{equation}
    |Q_m^{(J)}-J|
    \leq
    |Q_m^{(J)}-J_m|+|J_m-J|.
    \label{eq:observable-error-split}
\end{equation}
The first term accounts for the solver and readout errors on the chosen grid. The second accounts for spatial discretization and quadrature from the observable $J$. In the fixed-grid benchmark, we measure accuracy relative to $J_m$.

\subsubsection{From solution-state error to error in the average}
For nonzero $\mathbf u_m$ and $\mathbf w_m$, define the normalized
solution and weight states by
\begin{equation}
\label{eq:um_wm}
    \ket{u_m}=\frac{\sum_j u_{m,j}\ket{j}}{\|\mathbf u_m\|_2},
    \qquad
    \ket{w_m}=\frac{\sum_j w_{m,j}\ket{j}}{\|\mathbf w_m\|_2}.
\end{equation}
Let $\ket{\widetilde u_m}$ be the normalized solver output
conditioned on success. The signed average associated with this
state, before readout, is
\begin{equation}
\label{eq:aproxJ_m1}
    \widetilde J_m
    =\|\mathbf w_m\|_2\,\|\mathbf u_m\|_2\,
      \operatorname{Re}\langle w_m|\widetilde u_m\rangle .
\end{equation}
For the exact state $\ket{u_m}$, this expression gives the discrete
average $J_m=\mathbf w_m^{\mathsf T}\mathbf u_m$.

The Hadamard test measures the real part of the overlap, so its
sign depends on the phase of the solver output relative to the
weight-state preparation. We therefore use the state error in
this fixed phase convention,
\begin{equation}
e_{\mathrm{sol},m}
    =\bigl\|\ket{\widetilde u_m}-\ket{u_m}\bigr\|_2 .    
\end{equation}
Since $\ket{w_m}$ is normalized, Cauchy--Schwarz gives
\begin{equation}
\label{eq:J_merror}
    |\widetilde J_m-J_m|
    \leq \|\mathbf w_m\|_2\,\|\mathbf u_m\|_2\,e_{\mathrm{sol},m}.
\end{equation}
When $\langle u_m|\widetilde u_m\rangle$ is real and nonnegative,
as in our filtered-walk simulations, $e_{\mathrm{sol},m}$ equals
the phase-aligned error $\varepsilon_{\mathrm{sol},m}$ defined
in \cref{eq:epsi_sol}.

For the measured estimate $Q_m^{(J)}$, the triangle inequality
then gives the fixed-grid error bound
\begin{equation}
\label{eq:Q_mJ_m}
    |Q_m^{(J)}-J_m|
    \leq |Q_m^{(J)}-\widetilde J_m|
       + \|\mathbf w_m\|_2\,\|\mathbf u_m\|_2\,e_{\mathrm{sol},m}.
\end{equation}
The first term accounts for estimating the signed overlap and,
when required, the physical solution norm. The second bounds the
error due to solution-state preparation.

\subsubsection{Readout from the successful solver component}
Let $U_{\mathrm{sol}}$ denote the coherent implementation of the
quantum linear solver, including right-hand-side preparation.
For the quantum-walk solver, $U_{\mathrm{sol}}$ prepares the
right-hand side, performs the discrete adiabatic evolution, and applies the final filter.

The circuit acts on the flag register $f$ and the grid register $g$, which holds the solution. We use the convention that success corresponds to the all-zero flag state $\ket{0^a}_f$, where $a$ is the number of flag qubits. The unnormalized successful component
on $g$ is
\begin{equation}
    |\tilde\phi_m\rangle_g
    = \bigl(\bra{0^a}_f \otimes I_g\bigr)
      U_{\mathrm{sol}}\ket{0}_{fg}.
\end{equation}
Its squared norm is the probability of obtaining the all-zero outcome on $f$.  In the ideal limit, the successful component is 
\begin{equation}
\label{eq:c_m}
    \ket{\phi_m}_g
    =s_m\ket{u_m}_g
    = c_m\sum_j u_{m,j}\ket{j}_g, \qquad c_m=\frac{s_m}{\|\mathbf u_m\|_2},
\end{equation}
where $s_m>0$ is the ideal success amplitude. For the implemented solver, the success probability is $p_{\mathrm{succ}}=\|\ket{\widetilde\phi_m}\|_2^2$.

We estimate the signed overlap with a Hadamard test that selects between
$U_{\mathrm{sol}}$ and a preparation $V_w$ of $\ket{0^a}_f\ket{w_m}_g$. The
reference flag pattern picks out the successful component, so the control
qubit is found in $\ket0$ with probability $p_0$, where
\begin{equation}
\operatorname{Re}(\langle w_m|\tilde\phi_m\rangle)=2p_0-1
\label{eq:signed-overlap-prob}
\end{equation}
(\cref{app:hadamard-test}).

The solver ancillas remain coherent throughout the circuit, and the actual successful component has norm $\sqrt{p_{\mathrm{succ}}}$.

In the ideal solver limit, the signed overlap satisfies
\begin{equation}
\operatorname{Re}(\langle w_m |\phi_m\rangle)
    = \frac{c_m}{\|\mathbf w_m\|_2}
      \mathbf w_m^{\mathsf T}\mathbf u_m
    = \frac{c_m}{\|\mathbf w_m\|_2}J_m.
\end{equation}
Given the amplitude-estimation result $\hat p_0$, we therefore estimate the physical average by
\begin{equation}
\label{eq:Q_Cm}
    Q_m^{(J)}=C_m(2\hat p_0-1),
    \qquad
    C_m=\frac{\|\mathbf w_m\|_2}{c_m}.
\end{equation}
The ideal conversion factor is $C_m=\|\mathbf w_m\|_2\|\mathbf u_m\|_2/s_m$. If it must be estimated, both its uncertainty and its query cost enter the readout analysis.

\subsection{Observable accuracy and query cost}
Let $p_0$ be the probability of measuring zero in the control qubit of the Hadamard test, and let $\hat p_0$ be its estimate
obtained by amplitude estimation. Using the readout formula in \cref{eq:Q_Cm} with a known conversion factor $C_m$, we bound the fixed-grid error
in \cref{eq:Q_mJ_m} by
\begin{equation}
\label{eq:error_Qm}
\bigl|Q_m^{(J)}-J_m\bigr| \leq
    \underbrace{ C_m\bigl\||\tilde\phi_m\rangle-\ket{\phi_m}\bigr\|_2
    }_{\text{solver contribution}}
    +
    \underbrace{
        2C_m\bigl|\hat p_0-p_0\bigr|
    }_{\text{readout contribution}},
\end{equation}
where the readout term bounds the change in the estimate $C_m(2p_0-1)$ when $p_0$ is replaced by $\hat p_0$. Here $|\tilde\phi_m\rangle$ and $\ket{\phi_m}$ are the approximate
and ideal unnormalized successful components, respectively. If both components have norm $\sqrt{p_{\mathrm{succ}}}$, their normalized state error in the phase convention of the readout is
\begin{equation}
\label{eq:eps_sol}
e_{\mathrm{sol},m}
= \frac{\bigl\||\tilde\phi_m\rangle-\ket{\phi_m}\bigr\|_2}
{\sqrt{p_{\mathrm{succ}}}}.
\end{equation}

If the conversion factor is estimated as $\widehat C_m$, the
resulting estimate has an additional error in \cref{eq:error_Qm} bounded by
$|\widehat C_m-C_m|\,|2\hat p_0-1|$.

The following theorem gives the query cost of meeting a prescribed absolute tolerance in $J_m$, including the cost of recovering the conversion norm. The proof is in
\cref{app:proo_poisson_theorem}.

\begin{theorem}[Error and query complexity of signed Poisson readout]\label{theo:error_query}
Let $\hat{\mathcal L}_d\mathbf{u}_m =\hat{\mathbf{g}}_m$ be the scaled Dirichlet Poisson system, and let $J_m =\mathbf{w}^T\mathbf{u}_m$. Write $\kappa_m = \kappa_2(\hat{\mathcal{L}}_d)$ for the matrix condition number and define 
\begin{equation}
\mathcal{D}_m=\frac{\|\mathbf w\|_2\|\hat{\mathbf g}_m\|_2}
{\sigma_{\min}(\hat{\mathcal L}_d)} = \kappa_m\frac{\|\mathbf w\|_2\|\hat{\mathbf g}_m\|_2}{\|\hat{\mathcal L}_d\|_2}.
\end{equation}
Assume that the source norm and the ideal success amplitude $s_m$
are known, with $s_m=\Theta(1)$, and that the normalized source and
weight states can be prepared coherently. Let $\ket{\phi_m}$ and
$|\widetilde\phi_m\rangle$ be the ideal and approximate unnormalized
successful components. Assume that the solver attains
$\delta_m=\||\widetilde\phi_m\rangle-\ket{\phi_m}\|_2$ in the phase convention of the Hadamard test using
$\mathcal O(\kappa_m\log(1+1/\delta_m))$ solver-oracle queries. The control-zero probability satisfies
$2p_0-1=\operatorname{Re}(\langle w_m|\widetilde\phi_m\rangle)$.
For $C_m=\|\mathbf w\|_2\|\mathbf u_m\|_2/s_m$, estimates $\widehat C_m$ and $\hat p_0\in[0,1]$ give
$Q_m^{(J)}=\widehat C_m(2\hat p_0-1)$ with error
\begin{align}
\bigl|Q_m^{(J)}-J_m\bigr|
&\leq
C_m\delta_m
+2C_m|\hat p_0-p_0|\nonumber\\
&\quad+
|\widehat C_m-C_m|\,|2\hat p_0-1|.
\end{align}
Thus, for any fixed-grid tolerance $0 < \varepsilon_{J,m}< \mathcal{D}_m$, the Hadamard test and spectral norm recovery yield $\bigl|Q_m^{(J)}-J_m\bigr| \leq \varepsilon_{J,m}$, with probability at least $2/3$, using
\begin{equation}
\mathcal{O}\left(
\kappa_m\frac{\mathcal{D}_m}{\varepsilon_{J,m}}
\log\!\left(1+\frac{\mathcal{D}_m}{\varepsilon_{J,m}}\right)
\right),
\end{equation}
solver-oracle queries and $\mathcal{O}(\mathcal{D}_m/\varepsilon_{J,m})$ calls to the spectral norm-recovery circuit and its inverse.
\end{theorem}
\textit{Remark.} In \cref{eq:J_merror}, the contribution of the normalised state is bounded by $\|\mathbf w_m\|_2\|\mathbf u_m\|_2\,e_{\mathrm{sol},m}$ in the phase convention of the signed readout. 

Let $\varepsilon_{\mathrm{read},m}$ bound
the remaining error $|Q_m^{(J)}-\tilde J_m|$, including estimation
of the conversion factor when required. By \eqref{eq:Q_mJ_m},
a sufficient solver tolerance for achieving
$|Q_m^{(J)}-J_m|\leq\varepsilon_{J,m}$ is
\begin{equation}
\label{eq:sol_read}
e_{\mathrm{sol},m}
\leq \frac{\varepsilon_{J,m}-\varepsilon_{\mathrm{read},m}} {\|\mathbf w_m\|_2\|\mathbf u_m\|_2}, \qquad
\varepsilon_{\mathrm{read},m}<\varepsilon_{J,m}.   \end{equation}
    
The theorem expresses the fixed-grid query cost in terms of the
condition number $\kappa_m$ and the scale $\mathcal D_m$ that determines the required readout precision. For a regional average, we can determine how $\mathcal D_m$ behaves as the grid is refined. The common scaling of the Poisson matrix and the sampled source $\mathbf g_m$ cancels in
$\mathcal D_m$. Moreover, for a fixed region containing $\Theta(N)$ grid points, the averaging weights satisfy $\|\mathbf w\|_2=\Theta(N^{-1/2})$,
while a source of bounded RMS magnitude satisfies
$\|\mathbf g_m\|_2=O(\sqrt N)$. Since the smallest eigenvalue of the physical Dirichlet Poisson matrix stays bounded away from zero, $\mathcal D_m=O(1)$. Thus, at fixed observable precision, grid refinement affects the solver-query bound through $\kappa_m=\Theta(N^{2/d})$. The following corollary gives the cost in dimension $d$ (proof in \cref{app:proof-poisson-regional-average}).

\begin{corollary}[Fixed-region average in $d$ dimensions]
\label{cor:fix_reg_d}
Fix $d \geq 1$. Let $\mathcal{L}_d$ be the standard positive finite-difference Dirichlet Laplacian on $[0,1]^d$, with $m$ interior grid points per coordinate, spacing $h=1/(m+1)$, and $N=m^d$ unknowns. Use the scaled system
\begin{equation}
\hat{\mathcal L}_d=-\frac{h^2}{4d}\mathcal{L}_{d},
\quad
\hat{\mathbf g}_m=-\frac{h^2}{4d}\mathbf g_m.  
\end{equation}
Let $J_m$ be the uniform average of the discrete solution over a fixed region containing $N_{\mathrm{reg}}=\Theta(N)$ grid points. Suppose the physical source has bounded RMS magnitude, $\|\mathbf g_m\|_2/\sqrt N=O(1)$. Under the assumptions of \cref{theo:error_query}, for $0<\varepsilon_{J,m}<\mathcal D_m$, the estimate satisfies $\bigl|Q_m^{(J)}-J_m\bigr|\leq\varepsilon_{J,m}$, with probability at least $2/3$, using
\begin{equation}
\mathcal O\!\left(
\frac{N^{2/d}}{\varepsilon_{J,m}}
\log\!\left(1+\frac{1}{\varepsilon_{J,m}}\right)
\right),    
\end{equation}
solver-oracle queries and $\mathcal O(1/\varepsilon_{J,m})$ additional calls to the spectral norm-recovery circuit and its inverse.
\end{corollary}

%%%%%%%%%%%%%%%%%%%%%%%%%%%%%%%%%%%%%%%%%%%%%%%%%%%%%%%%%%%%%

\section{Cost of estimating a Poisson solution average}
\label{sec:poisson-average-benchmark}

\subsection{Methodology}
\label{sec:poisson-average-methodology}

We study how local preconditioning affects the cost of estimating a
spatial average of the Poisson solution. We first compare the expected
number of matrix queries required to prepare one accepted solution
state at fixed accuracy. We then count the coherent queries required
to estimate the average to a prescribed absolute tolerance.

\paragraph{Problem and observable.}
We consider the Dirichlet problem
\begin{equation}
 -\nabla^2 u(\mathbf x)=\mathbf 1_{(0,1/4)^d}(\mathbf x)
 \quad\text{in }\Omega=(0,1)^d,\quad
 u|_{\partial\Omega}=0 .
\end{equation}
The source is supported in one corner of the domain, and we average
the solution over the entire domain. With $m$ interior grid points
per axis and spacing $h=1/(m+1)$, the five-point stencil in two
dimensions and the seven-point stencil in three dimensions give
the discrete system $\mathcal L_m\mathbf u_m=\mathbf g_m$ with
$N=m^d$ unknowns. We suppress the dependence on $d$ in the notation.

As before, $m$ denotes the number of interior grid points per axis, so that
the Poisson matrix has dimension $m^d\times m^d$ in $d$ dimensions.
In two dimensions, we benchmark local-box preconditioning at $m=8$
and $m=16$. In three dimensions, we benchmark preconditioning at
$m=8$ and compare the filtered quantum walk with the Low--Su solver
at both $m=8$ and $m=16$. These two three-dimensional systems have
$512$ and $4096$ unknowns, respectively.

We compute the average over the unit domain $\Omega=(0,1)^d$ by
integrating the multilinear interpolant of the discrete solution.
Each interior nodal basis function integrates to $h^d$, and the
boundary values vanish. Since $|\Omega|=1$, the integral equals
the spatial average,
\begin{equation}
J_m=\mathbf w_m^{\mathsf T}\mathbf u_m
    =h^d\sum_{\mathbf i\in\{1,\ldots,m\}^d}u_{\mathbf i}.
\label{eq:qw-domain-average}
\end{equation}
These quadrature weights also satisfy $\|\mathbf w_m\|_2=h^d\sqrt{N}=\Theta(N^{-1/2})$, as required for the bounded readout scale in \cref{cor:fix_reg_d}. On each grid, a classical direct solve provides the reference average $J_m$ and the solution norm $\|\mathbf u_m\|_2$ used to convert the quantum overlap into a physical average. We report the absolute error in the estimated average on that grid,
excluding the discretization error between $J_m$ and the
continuum average.

\paragraph{Accuracy of the average.}
Let $\ket{u_m}=\mathbf u_m/\|\mathbf u_m\|_2$ and
$\ket{w_m}=\mathbf w_m/\|\mathbf w_m\|_2$. For the normalized
filtered state $\ket{\widetilde u_m}$ conditioned on success, define
\begin{equation}
 K_m=\|\mathbf w_m\|_2\|\mathbf u_m\|_2,\qquad
 \widetilde J_m=K_m\,\operatorname{Re}(
 \langle w_m|\widetilde u_m\rangle).
\end{equation}
We require an absolute error $\varepsilon_{J,m}=10^{-5}$.
We allocate $5\times10^{-6}$ to state preparation and
$\varepsilon_{\mathrm{read},m}=5\times10^{-6}$ to signed readout.
In the phase convention of the Hadamard test,
\begin{align}
 |Q_m^{(J)}-J_m|
 &\leq |Q_m^{(J)}-\widetilde J_m|+|\widetilde J_m-J_m|
 \nonumber\\
 &\leq \varepsilon_{\mathrm{read},m}
       +K_me_{\mathrm{sol},m} ,
\end{align}
provided the readout meets its assigned tolerance. The corresponding sufficient tolerance for the fixed-phase state error is
\begin{equation}
    e_{\mathrm{sol},m}
    \leq \varepsilon_{\mathrm{sol},m}^{\max}
    = \frac{\varepsilon_{J,m}-\varepsilon_{\mathrm{read},m}}{K_m}.
    \label{eq:qw-average-state}
\end{equation}
The fixed-accuracy preparation benchmark uses $10^{-4}$ on every
grid. For the cost of estimating $J_m$, we use the full allowance
in Eq.~\eqref{eq:qw-average-state} on each grid.

\paragraph{Numerical simulation of the three-dimensional solvers.}
To simulate the $16^3$ problem, we use the symmetry of the problem under permutations of the coordinate axes. This reduces the simulated state to $816$ spatial amplitudes without changing the dynamics (\cref{app:crossover-details}).

\subsection{Local box preconditioning and quantum-walk preparation}
\label{sec:poisson-average-walk}

We compare the plain walk ($R=0$) with box radii $R=2$ and $R=3$.
Let $A_q=\mathcal L_m/\|\mathcal L_m\|_2$ and
$\mathbf b_q=\mathbf g_m/\|\mathbf g_m\|_2$.
For each grid point $\mathbf i$, we restrict $A_q$ to the interior
points satisfying $\|\mathbf j-\mathbf i\|_\infty\leq R$.
We solve the local Dirichlet problem with a unit source at
$\mathbf i$ and extend the solution by zero to obtain column
$\mathbf i$ of $M_R$. Setting $M_0=I$, we form
\begin{equation}
 P_R=M_R^{\mathsf T}A_q,\qquad
 \mathbf g_R=M_R^{\mathsf T}\mathbf b_q .
\end{equation}
Applying the same transformation to both sides preserves the
normalized solution for the systems tested. All radii therefore
share the same reference average and state-error allowance on
a given grid.

\paragraph{Choosing the preparation length.}
For each grid and radius, we simulate the discrete adiabatic walk at 16 lengths between $T=4$ and $T=232$. We record
\begin{equation}
 \Delta_R(T)=\bigl\|
 \Pi_{\mathrm{clean}}\ket{\Psi_{m,R}(T)}
 -\ket{0}\otimes\ket{u_m}\bigr\|_2 ,
 \label{eq:qw-average-delta}
\end{equation}
where $\Pi_{\mathrm{clean}}$ projects the auxiliary registers
onto their designated zero states. We retain the norm and phase
of the projected output. For each measured pair $(T,\Delta_R(T))$,
the filter-cost model of Sec.~IV of Ref.~\cite{costa25} determines the filter tolerance $\epsilon_f$
and the expected cost of preparation and filtering, including
repetitions. We choose the tested length $T_\star$ that minimizes
this cost. The corresponding $\Delta_R(T_\star)$ is an output
of the optimization.

%%%%%%%%%%%%%%%%%%%%%%%%%%%%%%%%%%%%%%%%%%%%%%
\subsection{Numerical results}
\label{sec:poisson-average-results}

\paragraph{Solution-state preparation.}
For the preparation results, all radii use the same final tolerance $\varepsilon_{\mathrm{sol},m}\leq10^{-4}$ (\cref{eq:epsi_sol}). The filter parameter $\epsilon_f$ controls the attenuation required to meet that tolerance from the measured prefilter error $\Delta_R(T_\star)$.

The discrete reference averages are $J_8=0.00125409$ and
$J_{16}=0.00114815$ in two dimensions, and $J_8=0.00015255$
in three dimensions. Since
$|\widetilde J_m-J_m|\leq K_m e_{\mathrm{sol},m}$ and the walk has positive target amplitude in the readout convention, the corresponding errors before readout are bounded by
$2.08\times10^{-7}$, $1.95\times10^{-7}$, and $4.93\times10^{-8}$.
Each is below the $5\times10^{-6}$ allocated to state preparation
in the error budget for the average.

\begin{table*}[tbp]
\centering
\caption{Expected matrix queries per accepted solution state at
final two-norm tolerance $10^{-4}$. The walk uses
$P_R/\|P_R\|_2$ and the normalized transformed source.
$\Delta_R(T_\star)$ is the error before filtering, and $\epsilon_f$
is the chosen attenuation of the orthogonal component. The last
column includes walk steps, filter steps, and repetitions.}
\label{tab:poisson-average-walk-localized}
\begin{tabular}{r|r|r|r|r|r|r|r}
$d$ & $m$ & $R$ & $\kappa_2(P_R)$ & $T_\star$
 & $\Delta_R(T_\star)$ & $\epsilon_f$ & Expected queries \\
\hline
2 &  8 & 0 &  32.163 &  32 & 0.26797 & $3.631\times10^{-4}$ &  335.92 \\
2 &  8 & 2 &   2.592 &   8 & 0.02704 & $3.697\times10^{-3}$ &   24.34 \\
2 &  8 & 3 &   1.665 &   4 & 0.06246 & $1.599\times10^{-3}$ &   15.96 \\
2 & 16 & 0 & 116.461 & 160 & 0.24463 & $3.995\times10^{-4}$ & 1236.82 \\
2 & 16 & 2 &   8.499 &  16 & 0.13084 & $7.594\times10^{-4}$ &   84.67 \\
2 & 16 & 3 &   4.796 &  12 & 0.06421 & $1.555\times10^{-3}$ &   46.57 \\
3 &  8 & 0 &  32.163 &  32 & 0.14183 & $6.997\times10^{-4}$ &  294.56 \\
3 &  8 & 2 &   2.191 &   4 & 0.07864 & $1.269\times10^{-3}$ &   20.28 \\
3 &  8 & 3 &   1.462 &   4 & 0.03768 & $2.652\times10^{-3}$ &   13.71 \\
\end{tabular}
\end{table*}

Among the tested radii, $R=3$ gives the lowest expected query
count on all three grids. In two dimensions, it reduces the count
relative to the plain walk by factors of $21.05$ at $m=8$ and
$26.56$ at $m=16$. At $m=16$, the selected walk length falls
from $160$ to $12$ steps and the prefilter error from $0.24463$
to $0.06421$. The smaller prefilter error permits weaker
attenuation, while the improved conditioning makes that attenuation
cheaper to implement. The expected filtering cost consequently
falls from $1056.15$ to $34.48$ matrix queries.

In three dimensions at $m=8$, radius three reduces the selected
walk length from $32$ to $4$ steps and the expected filtering cost
from $261.24$ to $9.70$ queries. The total falls from $294.56$ to
$13.71$ queries per accepted state, a factor of approximately $21.5$.

These preparation costs use the spectral normalization $\|P_R\|_2$.
For the cost per average, we use the displacement-encoding
normalization $\alpha_R$ from \cref{sec:box-block-encoding} and
choose the final state tolerance from the observable error budget
in \cref{eq:qw-average-state}.

\paragraph{Cost of the signed readout.}
For one coherent call to the filtered walk, the unnormalized
successful component is
$|\widetilde\phi_m\rangle=\sqrt{p_{\mathrm{succ}}}\ket{\widetilde u_m}$,
where $p_{\mathrm{succ}}$ is the simulated success probability.
The Hadamard test gives
$2p_0-1=\operatorname{Re}(\langle w_m|\widetilde\phi_m\rangle)$.
\begin{equation}
    \widetilde J_m=C_m^{(\mathrm{filt})}(2p_0-1),
    \qquad
    C_m^{(\mathrm{filt})}
    =\frac{K_m}{\sqrt{p_{\mathrm{succ}}}},
\end{equation}
where $K_m=\|\mathbf w_m\|_2\|\mathbf u_m\|_2$. We treat $C_m^{(\mathrm{filt})}$ as known, using the reference
solution norm and the simulated success probability. Replacing
$p_0$ by its estimate $\widehat p_0$ gives the quantum estimate
$Q_m^{(J)}$. Its readout error satisfies
\begin{equation}
    |Q_m^{(J)}-\widetilde J_m|
    =2C_m^{(\mathrm{filt})}|\widehat p_0-p_0|.
\end{equation}

For amplitude estimation, let $c$ be the number of qubits in the
control register and set $M=2^c$. We choose the smallest $c$ for
which the amplitude-estimation bound~\cite[Theorem~12]{qwamp}
satisfies
\begin{equation}
    2C_m^{(\mathrm{filt})}
    \left(\frac{\pi}{M}+\frac{\pi^2}{M^2}\right)
    \leq \varepsilon_{\mathrm{read},m},
    \quad \varepsilon_{\mathrm{read},m}=5\times10^{-6}.
\end{equation}
The estimate then meets the readout tolerance with probability at
least $8/\pi^2$. We count $c$ control qubits toward the circuit
width. The query cost comes from $M$ forward and $M-1$ inverse
calls to the coherent Hadamard-test preparation. Each call uses
$T$ adiabatic walk steps and $d_f$ controlled endpoint steps (filter steps),
with one matrix query per step. The total is therefore
\begin{equation}
    Q_{\mathrm{avg}}
    =(2M-1)(T+d_f)
    =(2^{c+1}-1)(T+d_f).
    \label{eq:qw-average-queries}
\end{equation}
Amplitude estimation leaves the solver's ancilla registers unmeasured. The conversion factor $C_m^{(\mathrm{filt})}$ already accounts for $p_{\mathrm{succ}}$, so the query count requires no
additional repetition factor.

\paragraph{Optimizing the cost per average.}
For each grid size and box radius $R$, we test the same walk lengths
$T$ as in the solution-state benchmark. To cost the observable, we
use the normalization of the displacement block encoding. For each
displacement $\nu$, we take the largest absolute matrix entry
connecting a grid point $\mathbf i$ to $\mathbf i+\nu$, and sum
these values to obtain
\begin{equation}
    \alpha_R=\sum_{\nu}\max_{\mathbf i\in\Omega_m}
    \bigl|(P_R)_{\mathbf i+\nu,\mathbf i}\bigr|,
\end{equation}
where the entry is zero if $\mathbf i+\nu$ lies outside the grid.
We simulate the walk using a unitary dilation of $P_R/\alpha_R$,
restricted to the subspace symmetric under permutations of the
coordinate axes. Here the target is the absolute error in the average. Allocating
$5\times10^{-6}$ to state preparation gives the sufficient
solution-state tolerance
$\varepsilon_{\mathrm{sol},m}^{\max}=5\times10^{-6}/K_m$
from \cref{eq:qw-average-state}. In two dimensions this tolerance
is $2.40\times10^{-3}$ at $m=8$ and $2.57\times10^{-3}$ at $m=16$.
In three dimensions it is $1.01\times10^{-2}$ at $m=8$.

For each walk length $T$, we write the unnormalized projected
output before filtering as
\begin{equation}
\ket{\psi_T}=a\ket{u_m}+\ket{\perp},
    \qquad \langle u_m|\perp\rangle=0 .    
\end{equation}
In the simulated walk, $a=\langle u_m|\psi_T\rangle$ is real and
positive in the phase convention of the Hadamard test. Let
$\ket{g_R}$ denote the normalized transformed source. The preconditioned system maps $\ket{u_m}$ to a multiple of the normalized source state $\ket{g_R}$. The projector
$I-\ket{g_R}\!\bra{g_R}$ removes this source component, so
\begin{equation}
 G_R\ket{u_m}=0,
    \qquad
    G_R=\frac{(I-\ket{g_R}\!\bra{g_R})P_R}{\alpha_R}.    
\end{equation}
Thus the target solution lies in the kernel of $G_R$.

For the observable benchmark, we filter the singular values of $G_R$ as defined above. Setting $f=1$ in the adiabatic circuit of
\cref{eq:adiabatic-encoded-block} introduces an extra factor of $1/\sqrt{2}$. To encode $G_R$ at the normalization used in the
simulation, we replace $C_f$ and $C_f^\dagger$ in
\cref{fig:adiabatic-block} by $X$ gates on $a_1$. The first $X$
sets $a_1$ to $\ket{1}$ to select the matrix operation, and the
second returns it to $\ket{0}$. Together with the source projector, the matrix oracle and its adjoint give the off-diagonal blocks $G_R^\dagger$ and $G_R$. The filter combines powers of the resulting walk~\cite{costa22}. In the timing model, we use the reference
Toffoli count for each controlled filter step.

Since $G_R\ket{u_m}=0$ and the filter polynomial equals one at zero, filtering preserves the target component $a\ket{u_m}$.
Every nonzero singular value of $G_R$ is at least
$\gamma_R=\sigma_{\min}(P_R)/\alpha_R$. A filter of degree $d_f$
therefore reduces the norm of the orthogonal component
$\ket{\perp}$ to at most $\eta_R(d_f)\|\ket{\perp}\|_2$,
where~\cite{lin2020optimal}
\begin{equation}
    \eta_R(d_f)
    =\frac{1}{\cosh\!\bigl(d_f\operatorname{arctanh}\gamma_R\bigr)}.
\end{equation}

 After filtering and normalization, the fixed-phase state error satisfies
\begin{equation}
    e_{\mathrm{sol},m}
    \leq \frac{\eta_R(d_f)\|\ket{\perp}\|_2}{a}.
\end{equation}
Using the reference solution to evaluate $a$ and $\|\ket{\perp}\|_2$, we choose the smallest nonnegative even $d_f$ for which the bound meets $\varepsilon_{\mathrm{sol},m}^{\max}$ in \cref{eq:qw-average-state}. This gives $d_f=0$ when the unfiltered state already meets the tolerance.

For each tested $T$, we then evaluate the success
probability, determine $c$, and select the configuration with the
fewest matrix queries in \cref{eq:qw-average-queries}.

\begin{table*}[tbp]
\centering
\caption{Cost of estimating the whole-domain average to absolute
error $10^{-5}$ with known conversion norm. For each dimension $d$,
grid size $m$, and box radius $R$, we report the selected walk
length $T$, filter degree $d_f$, simulated success probability, and
absolute error before readout. The $c$ amplitude-estimation control
qubits give $M=2^c$ and $Q_{\mathrm{avg}}=(2^{c+1}-1)(T+d_f)$
coherent matrix queries.}
\label{tab:qw-signed-average}
\begin{tabular}{r|r|r|r|r|r|r|r|r}
$d$ & $m$ & $R$ & $T$ & $d_f$ & $p_{\mathrm{succ}}$
& $10^6|\widetilde J_m-J_m|$ & $c$ & $Q_{\mathrm{avg}}$ \\
\hline
2 &  8 & 0 & 20 & 190 & 0.7673 & 2.832 & 12 & 1\,720\,110 \\
2 &  8 & 2 &  4 &  22 & 0.7985 & 2.297 & 12 &   212\,966 \\
2 &  8 & 3 &  4 &  12 & 0.8460 & 1.678 & 12 &   131\,056 \\
2 & 16 & 0 & 48 & 690 & 0.7404 & 2.487 & 12 & 6\,044\,958 \\
2 & 16 & 2 &  4 &  72 & 0.6982 & 1.693 & 12 &   622\,516 \\
2 & 16 & 3 &  4 &  40 & 0.7438 & 2.733 & 12 &   360\,404 \\
3 &  8 & 0 & 24 & 118 & 0.9008 & 2.329 & 10 &   290\,674 \\
3 &  8 & 2 &  4 &  12 & 0.8470 & 1.982 & 10 &    32\,752 \\
3 &  8 & 3 &  8 &   0 & 0.9823 & 1.388 & 10 &    16\,376 \\
\end{tabular}
\end{table*}

All nine configurations meet the $5\times10^{-6}$ allowance for
the error before readout (\cref{tab:qw-signed-average}). The two-dimensional
grids require $c=12$ control qubits ($M=4096$).
On the three-dimensional grid, the smaller conversion factor
permits $c=10$ ($M=1024$) at the same readout tolerance.
For $R=3$ on this grid, eight walk steps already meet the
solution-state tolerance, so the selected filter degree is zero.

Relative to the plain walk, $R=3$ reduces the matrix queries per
average by factors of $13.13$ and $16.77$ in two dimensions at
$m=8$ and $m=16$, respectively, and by $17.75$ in three dimensions
at $m=8$. The gate comparison also includes the cost of each
preconditioned query and of preparing the transformed source
(\cref{app:box-cost}). With left preconditioning, the modelled
Toffoli count per average is $5$--$16$ times that of the plain walk.

Right preconditioning transfers the preconditioner to the averaging
weight (\cref{tab:box-right-sim}). We compare it with the plain walk simulated in the same way, whose query counts differ slightly from \cref{tab:qw-signed-average}. At $R=3$, this gives a
$1.7$-fold Toffoli saving in two dimensions at $m=16$. At $m=8$,
the larger conversion factor for the transformed weight increases
the readout cost, and the total is about $3.5$ times the plain-walk
cost in two dimensions and $9.1$ times in three. Symmetry compression
increases the saving at $d=2$, $m=16$ to a factor of $2.1$.
The plain walk remains cheaper on both $m=8$ grids
(\cref{tab:box-compress}).

\paragraph{Comparison with classical conjugate gradient.}
As classical baselines we use conjugate gradients (CG) applied directly to the Poisson system, CG preconditioned with the symmetrized local box or with SSOR, and CG on the normal equations (CGLS). Each run stops once a residual-based certificate guarantees an absolute error of $10^{-5}$ in the average. For $R=0,2,3$, this takes $(16,5,4)$ iterations on the $8^2$ grid, $(31,9,7)$ on the $16^2$ grid, and $(15,4,3)$ on the $8^3$ grid. On the $8^3$ grid, SSOR-PCG had the shortest median solve time, while radius-three box-PCG used the fewest iterations but was slightly slower than plain CG. \Cref{app:crossover-details} gives the certificate, the preconditioners, and the timings.

\subsection{Projected quantum--classical crossover}
\label{sec:qw-average-crossover}

We compare the quantum solvers with the three classical Krylov methods previously defined, namely
direct CG, SSOR-PCG, and CGLS. These methods use repeated
matrix--vector products to build successive approximations to the
solution. For each quantum solver and classical method, we define
the \emph{projected crossover} as the number of interior grid points
per axis, $m_\star$, at which both take the same modelled time to
estimate the same spatial average to absolute error $10^{-5}$. 

In two
dimensions, we compare the plain quantum walk with radius-two
and radius-three right-preconditioned walks on a $32^2$ reference
grid. In three dimensions, we compare the filtered quantum walk
and the Low--Su solver without local-box preconditioning. We test
both quantum solvers on the $8^3$ and $16^3$ grids and use the
$16^3$ circuit costs for the projection. The three-dimensional
classical timings are calibrated on the $8^3$ grid. Throughout,
we assume that the norm converting the measured overlap into the
physical average is known.

\paragraph{Timing models.}
We project the classical times from measured solve times. We assume that the iteration count grows as $m$ for CG and SSOR-PCG and as $m^2$ for CGLS, so the time per average grows as $m^{d+1}$ or $m^{d+2}$ [\cref{eq:qw-time-classical}]. We project the quantum time from the arithmetic Toffoli count per average. We assume that the query count grows as $m^2$, that the cost per query grows as $\log m$, and that one CCZ state is consumed per Toffoli. The states are supplied by six factories, each producing one state every $150\,\mu\mathrm{s}$~\cite{gidney2025factoring} [\cref{eq:qw-time-quantum}]. Unless stated otherwise, we assume a tenfold faster supply ($s_{\mathrm Q}=10$), or $2.5\,\mu\mathrm{s}$ per Toffoli. This rate is optimistic (\cref{app:crossover-details}).

\paragraph{Two-dimensional crossover.}
In two dimensions, the timing model predicts a quadratic scaling
advantage over CG on the normal equations (CGLS), up to a logarithmic factor. At fixed observable accuracy, the projected
time per average grows as $m^4$ for CGLS and as $m^2\log m$ for
the quantum walk, where $m$ is the number of interior points per axis. Thus $t_{\mathrm{CGLS}}/t_{\mathrm{QW}}\propto m^2/\log m$. Direct CG exploits the symmetry and positive definiteness of the
Poisson matrix and has projected cost proportional to $m^3$, giving
a smaller ratio $t_{\mathrm{CG}}/t_{\mathrm{QW}}\propto m/\log m$.

At $m=32$, with six CCZ factories, $s_{\mathrm Q}=10$, and $s_{\mathrm C}=1$, the original circuit gives $76.4$ minutes per
whole-square average for the plain walk and $44.6$ and $29.5$ minutes for the radius-two and radius-three right-preconditioned walks.
For the box circuits we model the extra filter control at the same four-Toffoli allowance as for the plain walk. At fixed walk length
and filter degree, the adiabatic saving in \cref{eq:qw-endpoint-saving} reduces these times by $1.43\%$, $0.24\%$, and $0.09\%$, respectively.

Radius three gives the earliest projected crossover with the original
circuit. It crosses CGLS at $m\simeq47{,}137$, or about $378$ years per average, and direct CG at $m\simeq1.83\times10^9$, or about $1.12\times10^{12}$ years per average. Even for CGLS, the projected quadratic factor in $m$ gives a crossover far beyond a practical runtime.

\paragraph{Three-dimensional crossover.}
We compare the filtered quantum walk and Low--Su in three dimensions at $m=16$, giving a $4096\times4096$ Poisson matrix. Both solvers estimate the whole-cube average for the same localized source to
absolute error $10^{-5}$, assuming a known conversion norm. We apply the Low--Su source-scaling rule selected at $m=8$ without retuning. For the walk, we test every even number of adiabatic steps from $4$ to $232$ and select the configuration with the lowest modelled arithmetic Toffoli count per average.

On the $16^3$ grid, the lowest-cost tested configuration of
the original quantum walk uses $T=70$ adiabatic steps and $d_f=434$
filter steps. Each adiabatic step costs $89$ arithmetic Toffolis,
and each filter step costs $93$. Both solvers use $c=10$ amplitude-estimation control qubits, so $M=1024$ and each average uses $2M-1=2047$ forward and inverse solver calls. The walk therefore
costs $2047(70\times89+434\times93)=95{,}373{,}824$ arithmetic Toffolis. Low--Su uses a degree-$493$ inverse polynomial, with
$51$ Toffolis per product query and $10$ to compute and uncompute the signal predicate for each of the $494$ phases. Its total is
$2047(493\times51+494\times10)=61{,}579{,}901$ Toffolis per average. Low--Su thus uses $2.2\%$ fewer matrix queries and $35.4\%$ fewer modelled arithmetic Toffolis. At
$2.5\,\mu\mathrm{s}$ per Toffoli, the projected times are $238.4$ seconds for the walk and $153.9$ seconds for Low--Su. Reoptimising the walk with one active source reflection per adiabatic
step and the original filter selects $T=112$ and $d_f=396$. Its cost is $9.03\times10^7$ arithmetic Toffolis, $5.3\%$ below the original walk. The crossover curves use the original walk for comparison with Low--Su.

\begin{figure*}[tbp]
    \centering
    \includegraphics[width=.85\textwidth]{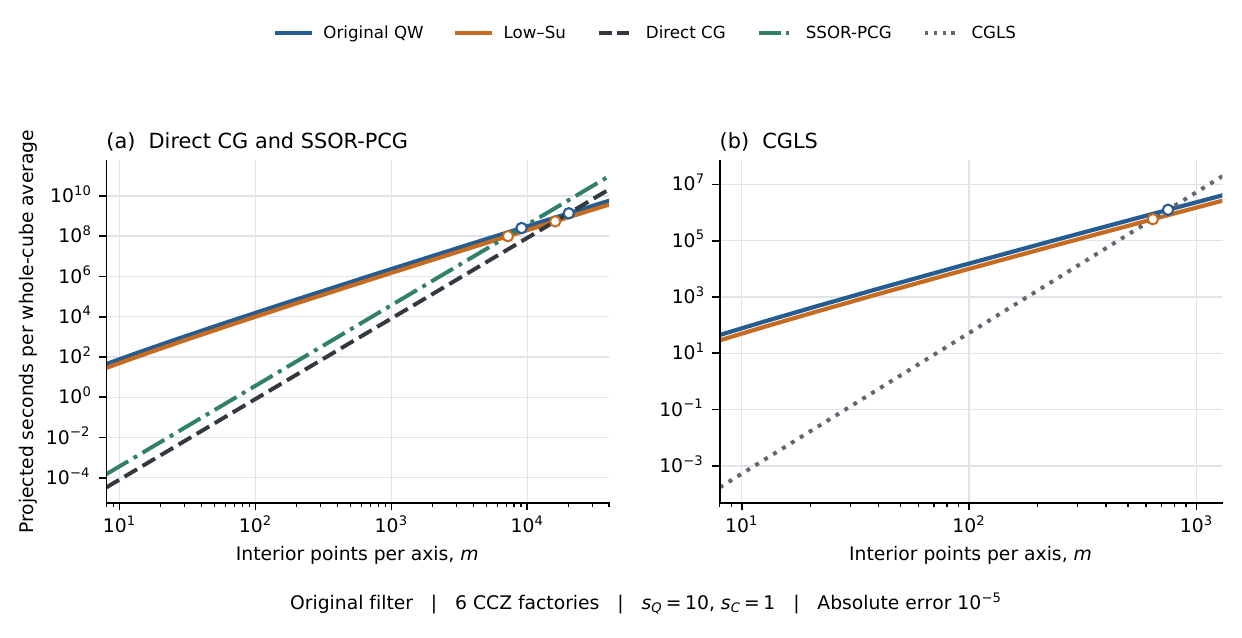}
    \caption{Projected time to estimate the whole-cube average of the Poisson solution to absolute error $10^{-5}$, assuming a known
    conversion norm. Panel (a) compares the original quantum walk
    (including its filter) and Low--Su with direct CG and SSOR-PCG.
    Panel (b) compares the same quantum solvers with CGLS. Open circles mark the grid sizes at which the projected quantum and classical times are equal. The quantum curves use arithmetic Toffoli counts from the $16^3$ grid and an effective time of $2.5\,\mu\mathrm{s}$ per Toffoli (six CCZ factories, $s_{\mathrm Q}=10$). The classical
curves use measured timings on the $8^3$ grid ($s_{\mathrm C}=1$).}
    \label{fig:qw-crossover}
\end{figure*}

Direct CG exploits the symmetry and positive definiteness of the
Poisson matrix. The projected crossovers with direct CG occur at $m\simeq20{,}191$ for the original walk and $m\simeq16{,}034$ for
Low--Su, corresponding to $43.0$ and $17.1$ years per whole-cube
average, respectively (\cref{fig:qw-crossover}). Against SSOR-PCG,
the respective crossovers occur at $m\simeq9{,}077$ and $7{,}200$, or $8.0$ and $3.2$ years per average.

The earliest projected crossovers occur with CGLS, at $m\simeq750$ for the original walk and $m\simeq643$ for Low--Su, or $14.5$ and $6.7$ days per average. These earlier crossings follow from the
assumed $m^5$ growth in CGLS time, compared with $m^2\log m$ for
the quantum solvers. At $m=643$, the direct-CG projection gives
about $23$ minutes for the same average.

\paragraph{Scope of the comparison.}
Increasing the quantum throughput moves the crossover to smaller grids, and increasing the classical throughput moves it to larger ones (\cref{fig:qw-hardware-sensitivity}). Geometric multigrid would reduce the classical cost to $O(m^3)$ in three dimensions. For this separable benchmark, the whole-cube average can also be computed directly from at most $55^3$ sine modes, independently of the grid size. \Cref{app:crossover-details} discusses these alternatives.

\section{Discussion}
\label{sec:discussion}

One goal of this work is to establish how to compare the best
available quantum linear-system solvers with classical methods for
the same computational task. We start with the Poisson equation
because its discretization, spectrum, and classical solution methods
are well understood. We first compare three solver families at matched solution-state accuracy. We then follow
the computation through to a signed spatial average at prescribed
absolute accuracy. This distinction matters because the resources
needed to prepare a solution state can differ substantially from
those needed to extract a physical observable.

\paragraph{Solver comparison.}
At the matched tolerance
$\epsilon_{\rm sol}(m)=0.81/(m+1)^2$, the discrete adiabatic walk of Costa \emph{et al.}~\cite{costa22} had the lowest expected query cost on every one-dimensional
grid for which data were available for all three methods.  At $m=32$, the expected
counts were $6{,}536$ for the walk, $7{,}427$ for Low--Su, and
$9{,}879$ for the shortcut. In two dimensions, the walk and the
shortcut were nearly tied at $m=4$, and the walk had the lowest
query cost at $m=8$. The estimate at $m=16$ also favours the walk,
although the ordering on that grid still requires confirmation.

For $m=2^q$ interior points per axis, the plain spatial oracle
used in our comparison costs $2(d+1)q-3$ arithmetic Toffolis per
call. Its cost therefore grows only logarithmically with $m$ at
fixed dimension. The three solvers nevertheless incur different
costs outside this oracle. The walk uses adiabatic and filtering
steps, the shortcut uses kernel reflections and a final filter, and
Low--Su sets the inversion accuracy through its QSVT polynomial.
Consequently, a gate comparison must weight the calls at each stage
and include any norm estimation and repetitions needed to obtain an
accepted state. Aggregate query counts alone do not determine the
Toffoli ranking.

\paragraph{Readout of a signed average.}
Preparing the normalized solution state is only the first step
in estimating a physical average. The signed overlap with the
averaging weights gives the average up to a conversion factor.
Consequently, the final accuracy depends on the solution-state error,
the precision of the overlap estimate, and, if the conversion norm
must also be estimated, the uncertainty in that norm
(\cref{theo:error_query}). For a fixed averaging region and a source
of bounded root-mean-square magnitude, the readout scale
$\mathcal D_m$ remains bounded as the grid is refined
(\cref{cor:fix_reg_d}). For the plain Poisson system, the resulting
matrix-query bound grows as $N^{2/d}/\varepsilon_{J,m}$, up to
logarithmic factors, where $N=m^d$.

Even with a known conversion norm, the precision required for
the average makes readout costly. At an absolute tolerance of
$10^{-5}$, amplitude estimation uses $8{,}191$ coherent solver
calls on each of the two-dimensional grids in
\cref{tab:qw-signed-average} and $2{,}047$ on the three-dimensional
grid at $m=8$, counting forward and inverse calls. Thus, on either
two-dimensional grid, saving a single matrix query in each solver
call saves $8{,}191$ queries per average.

\paragraph{Local box preconditioning.}
Local box preconditioning lets us improve the conditioning of
the discrete system while preserving the physical solution and its
regional averages. For the constant-coefficient
advection--diffusion--reaction operators in
\cref{thm:local-box-condition-number}, we prove that a box of
radius $R$ improves the condition number by a factor of at least
$c(R+1)^2$, with $c$ independent of the grid size and box radius
at fixed dimension. Our classical tests confirm that the original
and preconditioned systems give the same solution and regional
averages to within roundoff
(\cref{tab:classical-box-regional-average} and \cref{app:classical-validation}).

For the Poisson problem with a localised source, this
improvement translated into fewer quantum-walk queries. At a
solution-state tolerance of $10^{-4}$, a radius-three box reduced
the expected queries per accepted state by factors of $21.1$ and
$26.6$ in two dimensions at $m=8$ and $m=16$, respectively.
The benefit also carried through to the observable: estimating
the whole-domain average to absolute error $10^{-5}$ required
$13.1$ to $17.8$ times fewer matrix queries across the tested
two- and three-dimensional grids (\cref{tab:qw-signed-average}).
At each grid size, amplitude estimation required the same number
of coherent solver calls for every radius. The saving came from
reducing the combined number of walk and filter steps in each
call. At gate level, the left-preconditioned circuit was more expensive on all three grids. Moving the box preconditioner into the averaging weight and exploiting its symmetries halved the Toffoli cost on the $16^2$ grid (\cref{app:box-cost}).

\paragraph{Sparsity and matrix access.}
Recent quantum linear-system algorithms improve the worst-case
dependence on matrix sparsity in the sparse-access model
\cite{BravoPrieto2026optimal,Patel2026lower,Berry2026root}.
For our Poisson systems, the allowed grid shifts are known, and
at fixed dimension and box radius their number is independent of
$m$. The improved sparsity dependence therefore gives no additional
scaling advantage under grid refinement. A saving in Toffolis on
the tested grids remains possible, but establishing it would require
costing the circuits that return the matrix entries. In our box
encoding, exploiting coefficient symmetries gives a concrete saving:
at $d=2$, $m=16$, and $R=3$, it reduces the cost of one matrix
query from $551$ to $413$ Toffolis (\cref{app:box-cost}).

\paragraph{Classical baselines and the scope of the crossover.}
The crossovers in \cref{sec:qw-average-crossover} identify
the grid sizes at which the quantum circuits would match the
benchmarked Krylov solvers under our timing assumptions. The
regular Poisson grid also supports geometric multigrid. In three
dimensions, each cycle costs $\mathcal O(m^3)$, and mesh-independent
convergence means that a fixed number of cycles reduces the error
by a fixed factor~\cite{briggs2000multigrid}.

For the whole-cube average, there is a more direct classical
calculation. The discrete sine basis diagonalizes the Laplacian,
and the sine coefficients of both the source and the averaging
weights factorize across coordinates. The average can therefore
be evaluated without computing the full solution. Retaining at
most $55$ modes per coordinate suffices for absolute error
$10^{-5}$ on every grid. The Krylov crossovers alone therefore
provide insufficient evidence for a practical quantum advantage
on this observable. The benchmark instead quantifies how much
each stage of the quantum calculation contributes to the cost
of obtaining the same physical quantity at the same accuracy.

\paragraph{Hardware requirements.}
If the quantum circuit uses $G_{\rm Q}$ Toffolis per average
and the classical solver takes time $t_{\rm C}$, matching it requires
at least $G_{\rm Q}/t_{\rm C}$ Toffolis per unit time. More CCZ
factories can supply states faster at the cost of more physical
qubits~\cite{gidney2019factories}. If gates must wait for earlier
steps to finish, the circuit also needs faster operations or fewer
sequential steps. \Cref{fig:qw-hardware-sensitivity} shows how the
crossover shifts as either solver becomes faster.

\paragraph{More effective preconditioners.}
At fixed box radius $R$, our condition-number bound grows as
$\mathcal O(m^2)$. Choosing $R+1=\Theta(\sqrt m)$ improves the bound to $\mathcal O(m)$ but increases the cost of encoding each box. An alternative is to keep the boxes small and add a coarse-grid correction
for errors that extend over many boxes.

Gharat \emph{et al.}~\cite{gharat2026slac} use Shannon wavelets to precondition the periodic SLAC Laplacian. Rescaling the wavelet
coefficients at each spatial scale gives a condition number of four
for the exact one-dimensional operator after removing its constant
mode. The periodic boundary conditions and constant coefficients also
make this problem easy to solve classically. A fast Fourier transform
diagonalises the Laplacian, so each nonzero Fourier coefficient of the solution is obtained by dividing the corresponding source coefficient
by its Laplacian eigenvalue. Our constant-coefficient Dirichlet problem
admits a similar direct solve using a discrete sine transform.

We would test whether multiscale preconditioning reduces the total Toffoli count for estimating the signed average to absolute
error $10^{-5}$, including the transforms, source preparation, and readout. Since improved conditioning can also reduce the number of
classical CG iterations, we would time CG both with and without the same preconditioner on the same grids and at the same accuracy
in the average. The timings would include the cost of applying the preconditioner at every iteration, with one-time setup reported separately.

\paragraph{Outlook.}
A longer-term question is whether a polynomial advantage survives for less structured differential equations at matched accuracy in
the observable. In our three-dimensional projection, each CGLS
iteration costs $\Theta(m^3)$. If the number of iterations needed to certify the average grows in proportion to $\kappa=\Theta(m^2)$,
the classical work grows as $m^5$. The projected quantum cost of $m^2\log m$ then gives a factor of $m^3/\log m$ relative to CGLS.
For the positive-definite Poisson matrix, direct CG has the stronger
$\mathcal O(\sqrt{\kappa})$ iteration bound at fixed relative
energy-norm accuracy~\cite{qwtemplates}.

A related result for elliptic equations is the multilevel quantum
finite-element algorithm of Deiml and Peterseim~\cite{deiml26}.
Under their input-access assumptions, it estimates a linear functional to accuracy $\varepsilon$ in
$\widetilde{\mathcal O}(\varepsilon^{-1})$ time. In the regime $h=\Theta(\varepsilon)$, a classical low-order discretisation on a uniform three-dimensional grid has $\Theta(\varepsilon^{-3})$
unknowns. For more general operators, the practical question is
whether the saving persists after accounting for block encoding, source preparation, and readout, and after giving the classical
solver access to the same multilevel structure.

A natural next benchmark is steady advection--diffusion with spatially varying coefficients, where the observable could be the
mean concentration in a region downstream of the source. Advection
can make the discrete matrix $A$ nonsymmetric, while nonseparable coefficients generally prevent the direct sine-basis evaluation used for our Poisson average. For a nonsingular $A$, CGLS has an
$\mathcal O(\kappa_2(A))$ iteration bound for a fixed reduction in the residual norm~\cite{qwtemplates}. A classical comparison should also include preconditioned methods for nonsymmetric systems. For example, algebraic multigrid has been effective for advection--diffusion discretisations on unstructured meshes~\cite{manteuffel2018air}. On the quantum side, variable coefficients can increase the cost of block encoding, and a less structured source can increase the cost of state preparation. Comparing the cost of the same downstream average at matched absolute accuracy would test whether the projected advantage
survives these changes.

For time-dependent problems, the comparison should extend beyond linear-system solvers. Classical time-stepping methods provide a natural baseline, while equations admitting a Hamiltonian
formulation, such as the wave equation, also permit quantum Hamiltonian simulation~\cite{costa2019quantum}. For linear equations with time-dependent coefficients, a truncated Dyson series provides
a quantum linear-system formulation~\cite{berry2024quantum}.

For nonlinear equations, Carleman linearisation approximates the dynamics by a larger linear system. This approach has been studied
for nonlinear reaction--diffusion equations~\cite{costa2025further}
and for a lattice Boltzmann formulation of Navier--Stokes flow~\cite{li2025fluid}. Across these settings, the common task is
to predict the same physical observable at the same final time and absolute accuracy. The comparison should include the cost of preparing the initial data and extracting the observable, with the Carleman truncation error included in the accuracy budget whenever that approximation is used.

\section*{Acknowledgments}
I would like to thank Stephen Jordan for the initial ideas on preconditioning that arose during our work on the quantum simulation of the wave equation and for the subsequent discussions that motivated this work. I would also like to thank Guang Hao Low for introducing me
to his quantum linear-system solver and for taking the time to explain the algorithm in great detail.

%\bibliographystyle{unsrt}
%\bibliography{odesol_review}

\appendix

\section{Summary of notation}
\label{app:notation}

\begin{table*}[t]
\centering
\small
\setlength{\tabcolsep}{4pt}
\caption{Notation for the discrete Poisson system, local box
preconditioning, and solution-state preparation.}
\label{tab:notation}
\begin{tabular}{@{}p{0.24\linewidth}|p{0.72\linewidth}@{}}
\textbf{Symbol} & \textbf{Meaning} \\
\hline

\multicolumn{2}{@{}l@{}}{\textit{Grid and discrete Poisson system}} \\[2pt]

$d$, $m$, $h$
  & Spatial dimension, number of interior grid points per axis,
    and grid spacing $h=1/(m+1)$. \\

$N$, $q$, $n$
  & The grid has $N=m^d$ unknowns. For $m=2^q$, each coordinate
    uses $q$ qubits and the grid register uses $n=dq$ qubits. \\

$\mathcal L_d$, $\mathbf g_m$, $\mathbf u_m$
  & Physical discrete Laplacian, source, and solution, satisfying
    $\mathcal L_d\mathbf u_m=\mathbf g_m$. \\

$\alpha_d$, $B_d$, $\hat{\mathcal L}_d$
  & The solvers use the positive rescaled Laplacian
    $B_d=\mathcal L_d/\alpha_d$, where $\alpha_d=4d/h^2$.
    The signed shift circuit encodes $\hat{\mathcal L}_d=-B_d$. \\

$A_q$, $\bar{\mathcal L}_d$
  & $A_q=\mathcal L_d/\|\mathcal L_d\|_2$ is the positive
    unit-norm matrix used to construct the numerical boxes.
    The signed unit-norm matrix is $\bar{\mathcal L}_d=-A_q$. \\

$\kappa_2(A)$, $\kappa_m$
  & Singular-value condition number
    $\kappa_2(A)=\sigma_{\max}(A)/\sigma_{\min}(A)$.
    For the plain Dirichlet Poisson matrix,
    $\kappa_m=\cot^2[\pi/(2(m+1))]$. \\[4pt]

\multicolumn{2}{@{}l@{}}{\textit{Local box preconditioning}} \\[2pt]

$R$, $\mathcal B_j$
  & Box radius in grid steps and box centred at $j$, restricted
    to the interior grid. In the benchmark, $R=0$ denotes the
    plain walk. \\

$E_j$, $A_j$, $z_j$
  & Restriction to $\mathcal B_j$, local matrix
    $A_j=E_jAE_j^{\mathsf T}$, and local solution of
    $A_jz_j=E_je_j$, where $e_j$ is the $j$th unit vector. \\

$M_R$, $P_R$
  & Column $j$ of $M_R$ is the zero extension
    $E_j^{\mathsf T}z_j$. The left-preconditioned matrix is
    $P_R=M_R^{\mathsf T}A$. \\

$\mathbf b_q$, $\mathbf g_R$, $\ket{g_R}$
  & Normalised source $\mathbf b_q=\mathbf g_m/\|\mathbf g_m\|_2$,
    transformed source $\mathbf g_R=M_R^{\mathsf T}\mathbf b_q$,
    and its normalised state $\ket{g_R}$. \\

$\mathcal D_R$, $\alpha_R$
  & Set of active grid displacements and block-encoding
    normalisation $\alpha_R=\sum_{\nu\in\mathcal D_R}
    \max_i|(P_R)_{i+\nu,i}|$. The observable benchmark encodes
    $P_R/\alpha_R$. \\

$G_R$, $\gamma_R$
  & The filter acts on
    $G_R=(I-\ket{g_R}\!\bra{g_R})P_R/\alpha_R$, with
    $G_R\ket{u_m}=0$. Every nonzero singular value of $G_R$
    is at least $\gamma_R=\sigma_{\min}(P_R)/\alpha_R$. \\[4pt]

\multicolumn{2}{@{}l@{}}{\textit{Solution-state preparation and filtering}} \\[2pt]

$U_{B_d}$, $U_g$
  & Poisson matrix oracle and source-preparation oracle, with
    $U_g\ket{0^n}=\ket g$. The generic solver notation is
    $U_A$ and $U_b$, respectively. \\

$T$, $T_\star$
  & Number of adiabatic steps per walk and tested walk length
    that minimises the expected matrix queries per accepted state
    in the preparation benchmark. \\

$\Delta_R(T)$
  & Two-norm error of the unnormalised projected walk output
    after $T$ adiabatic steps and before filtering, with the
    circuit phase retained. \\

$d_f$, $\epsilon_f$, $\eta_R(d_f)$
  & Filter degree, target attenuation in the preparation benchmark,
    and upper bound on the fraction of orthogonal amplitude
    remaining after filtering in the observable benchmark. \\

$\ket{\phi_m}$, $|\widetilde\phi_m\rangle$, $\delta_m$
  & Ideal and approximate unnormalised successful components of
    the solver output. Their fixed-phase two-norm error is
    $\delta_m=\||\widetilde\phi_m\rangle-\ket{\phi_m}\|_2$.
    For the filtered walk, this error is evaluated after filtering. \\

$\ket{u_m}$, $\ket{\widetilde u_m}$
  & Exact normalised discrete solution and approximate normalised
    solution conditioned on success. \\

$\varepsilon_{\mathrm{sol},m}$, $\epsilon_{\mathrm{sol}}(m)$
  & Achieved phase-aligned state error and prescribed tolerance.
    The three-solver mesh comparison uses
    $\epsilon_{\mathrm{sol}}(m)=0.81/(m+1)^2$. \\

$e_{\mathrm{sol},m}$, $\varepsilon_{\mathrm{sol},m}^{\max}$
  & Fixed-phase state error
    $e_{\mathrm{sol},m}=\|\ket{\widetilde u_m}-\ket{u_m}\|_2$
    for signed readout. Its observable-error allowance is
    $\varepsilon_{\mathrm{sol},m}^{\max}
    =(\varepsilon_{J,m}-\varepsilon_{\mathrm{read},m})/K_m$. \\

$t$, $s$, $A_s$
  & $t$ is the shortcut trial solution norm. In Low--Su,
    $s\in(0,1]$ rescales the source direction, giving
    $A_s=[I+(s-1)\ket g\!\bra g]B_d$ for Poisson. \\

$r$, $K$, $K_s$, $p$
  & In Low--Su inversion, $r=\|A^{-1}\ket b\|_2$,
    $K=\|A^{-1}\|_2$, and $K_s\geq\|A_s^{-1}\|_2$.
    The ideal inverse block $A^{-1}/K$ succeeds with
    probability $p=(r/K)^2$. \\
\end{tabular}
\end{table*}

\begin{table*}[t]
\centering
\small
\setlength{\tabcolsep}{4pt}
\caption{Notation for the signed spatial average, coherent readout,
circuit costs, and projected execution times.}
\label{tab:notation-readout}
\begin{tabular}{@{}p{0.24\linewidth}|p{0.72\linewidth}@{}}
\textbf{Symbol} & \textbf{Meaning} \\
\hline

\multicolumn{2}{@{}l@{}}{\textit{Signed spatial average and readout}} \\[2pt]

$\mathbf w_m$, $\ket{w_m}$
  & Quadrature weights for the averaging region $R\subseteq\Omega$
    and their normalised amplitude encoding. \\

$J$, $J_m$
  & Continuum regional average and exact discrete average
    $J_m=\mathbf w_m^{\mathsf T}\mathbf u_m$. \\

$K_m$
  & Factor $K_m=\|\mathbf w_m\|_2\|\mathbf u_m\|_2$ converting
    the normalised signed overlap into the physical average. \\

$\widetilde J_m$
  & Average before readout,
    $\widetilde J_m=K_m\operatorname{Re}
    \langle w_m|\widetilde u_m\rangle$.
    Its fixed-grid absolute error is $|\widetilde J_m-J_m|$. \\

$Q_m^{(J)}$
  & Quantum estimate after readout. Its fixed-grid absolute
    error is $|Q_m^{(J)}-J_m|$. \\

$p_{\mathrm{succ}}$, $s_m$, $c_m$
  & The implemented solver succeeds with probability
    $p_{\mathrm{succ}}=\|\ket{\widetilde\phi_m}\|_2^2$.
    The ideal successful component is $\ket{\phi_m}=s_m\ket{u_m}$,
    with success amplitude $s_m$ and
    $c_m=s_m/\|\mathbf u_m\|_2$. \\

$p_0$, $\hat p_0$
  & Probability of measuring zero on the Hadamard-test control
    and its estimate from amplitude estimation. \\

$C_m$, $C_m^{(\mathrm{filt})}$
  & Conversion factors for the signed signal $2p_0-1$.
    The ideal factor is $C_m=K_m/s_m$. For the simulated filtered
    walk, $C_m^{(\mathrm{filt})}=K_m/\sqrt{p_{\mathrm{succ}}}$. \\

$\mathcal D_m$
  & Readout scale
    $\mathcal D_m=\|\mathbf w_m\|_2\|\hat{\mathbf g}_m\|_2/
    \sigma_{\min}(\hat{\mathcal L}_d)$, where $\hat{\mathbf g}_m$
    is scaled consistently with $\hat{\mathcal L}_d$. \\

$\varepsilon_{J,m}$, $\varepsilon_{\mathrm{read},m}$
  & Target absolute error in the discrete average and the portion
    allocated to readout. \\

$c$, $M$, $Q_{\mathrm{avg}}$
  & Amplitude estimation uses $c$ control qubits and $M=2^c$.
    Its $M$ forward and $M-1$ inverse preparation calls give
    $Q_{\mathrm{avg}}=(2M-1)(T+d_f)$ matrix queries per average
    for the filtered walk. \\[4pt]

\multicolumn{2}{@{}l@{}}{\textit{Circuit costs and projected execution times}} \\[2pt]

$Q_j$, $T_j$, $T_{\mathrm{extra}}$
  & Calls to operation $j$, arithmetic Toffolis per call, and
    arithmetic Toffolis outside the listed operations. The total
    is $T_{\mathrm{total}}=\sum_jQ_jT_j+T_{\mathrm{extra}}$. \\

$T_{B_d}(d,m)$
  & Arithmetic Toffolis per plain Laplacian-oracle call,
    $T_{B_d}(d,m)=2(d+1)\log_2 m-3$ for $d=1,2,3$. \\

$m_{\mathrm C}$, $m_0$
  & Classical and quantum calibration grid sizes in interior points
    per axis. In two dimensions both are $32$. In three dimensions,
    $m_{\mathrm C}=8$ and $m_0=16$. \\

$G_{\mathrm Q}(m_0)$, $G_R(m_0)$
  & Modelled arithmetic Toffolis per average on the quantum
    calibration grid for the chosen solver and for the walk of
    radius $R$, respectively. \\

$G_R^{\mathrm{orig}}(m)$, $G_R^{\mathrm{one}}(m)$
  & Toffoli counts per average for the original walk and the walk
    with one source reflection per adiabatic step. Both use the
    original filter. At fixed $T$, $d_f$, and $c$, the saving is
    $(2M-1)T\,2d\log_2 m$ arithmetic Toffolis. \\

$t_{\mathrm C}(m_{\mathrm C})$, $t_{\mathrm C}(m;s_{\mathrm C})$
  & Measured classical time per average on the calibration grid
    and projected classical time at grid size $m$, respectively. \\

$p_{\mathrm C}$
  & Exponent in the classical timing projection. The model uses
    $d+1$ for direct CG and SSOR-PCG, and $d+2$ for CGLS. \\

$s_{\mathrm C}$, $s_{\mathrm Q}$
  & Classical and quantum throughput factors. A value of $1$
    gives the reference throughput and $10$ gives a tenfold increase. \\

$F$, $\tau_F$
  & Number of CCZ factories and mean interval between supplied
    CCZ states, $\tau_F=150\,\mu\mathrm{s}/F$. The timing model
    uses $\tau_F/s_{\mathrm Q}$ per arithmetic Toffoli. \\

$t_{\mathrm Q}(m;F,s_{\mathrm Q})$, $m_\star$
  & Projected quantum time per average and grid size at which it
    equals the projected time for the chosen classical solver. \\

$\tau_R^\star(m;s_{\mathrm C})$
  & Break-even time per arithmetic Toffoli at grid size $m$.
    The walk is faster in the model when
    $\tau_F/s_{\mathrm Q}<\tau_R^\star(m;s_{\mathrm C})$. \\
\end{tabular}
\end{table*}
\section{Derivations and circuit implementations of the three solvers} \label{app:solver-derivations}

\subsection{Discrete adiabatic quantum walk}
\label{app:discrete-adiabatic}

The discrete adiabatic solver of Costa \emph{et al.}~\cite{costa22}
prepares the solution by following a zero-energy state of a
Hamiltonian that changes along an interpolation. For the Poisson
problem we take $A=B_d$ and write $\ket b$ for the normalised
right-hand side. Define
\begin{equation}
    A_f=(1-f)I+fA, \quad
    Q_b=I-\ket b\!\bra b, \quad 0\leq f\leq1 .
\end{equation}
Since $A$ is positive definite, $A_f$ is invertible throughout
the interpolation. The Hamiltonian and its target state are
\begin{equation}
    H(f)=
    \begin{bmatrix}
        0 & A_fQ_b\\
        Q_bA_f^\dagger & 0
    \end{bmatrix},
    \qquad
    \ket{u_f}=
    \frac{A_f^{-1}\ket b}{\|A_f^{-1}\ket b\|_2}.
\end{equation}
The ancilla $a_h$ labels the two blocks. Since $A_f$ is Hermitian
and $A_f\ket{u_f}$ is proportional to $\ket b$, we have
$Q_bA_f^\dagger\ket{u_f}=0$. Thus $\ket{0}_{a_h}\ket{u_f}$
lies in the kernel of $H(f)$ and interpolates from
$\ket{0}_{a_h}\ket b$ to $\ket{0}_{a_h}\ket u$.
The kernel also contains the fixed state $\ket{1}_{a_h}\ket b$.
The walk and filter prepare the endpoint kernel, and the final
check on $a_h$ selects the solution.

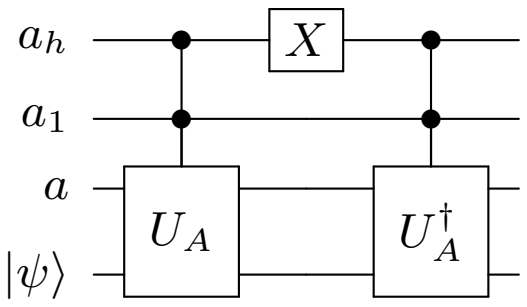
\begin{figure}[t]
\centering
$\Qcircuit @R=.85em @C=.62em {
\lstick{a_h} & \ctrl{2} & \gate{X} & \ctrl{2} & \qw \\
\lstick{a_1} & \ctrl{1} & \qw & \ctrl{1} & \qw \\
\lstick{a}
    & \multigate{1}{U_A} & \qw & \multigate{1}{U_A^\dagger} & \qw \\
\lstick{\ket{\psi}}
    & \ghost{U_A} & \qw & \ghost{U_A^\dagger} & \qw \\
}$
\caption{Middle SELECT. The control on $U_A^\dagger$ uses the
value of $a_h$ after the $X$ gate.}
\label{fig:adiabatic-mid}
\end{figure}

\paragraph{Block encoding of the interpolation.}
Let $U_A$ block-encode $A$ with ancilla register $a$. To implement
the weights $1-f$ and $f$, define
\begin{equation}
    R_f\ket0=\frac{(1-f)\ket0+f\ket1}{\rho_f},
    \quad \rho_f=\sqrt{(1-f)^2+f^2}.
\end{equation}
The gate $C_f$ applies a Hadamard to $a_1$ when $a_h=0$ and applies $R_f$ when $a_h=1$. Between $C_f$ and $C_f^\dagger$,
the SELECT circuit in \cref{fig:adiabatic-mid} flips $a_h$.
For $a_1=0$, it acts as the identity on the matrix registers. For $a_1=1$, it applies $U_A$ on the transition
$\ket1_{a_h}\to\ket0_{a_h}$ and $U_A^\dagger$ on the reverse transition. In the upper-right block, preparing $R_f\ket0$ and
projecting onto $\bra{+}$ therefore gives
$A_f/(\sqrt{2}\rho_f)$. For the Poisson oracle, the two directions use the same spatial circuit, so this coherent selection counts
as one matrix query per adiabatic step.

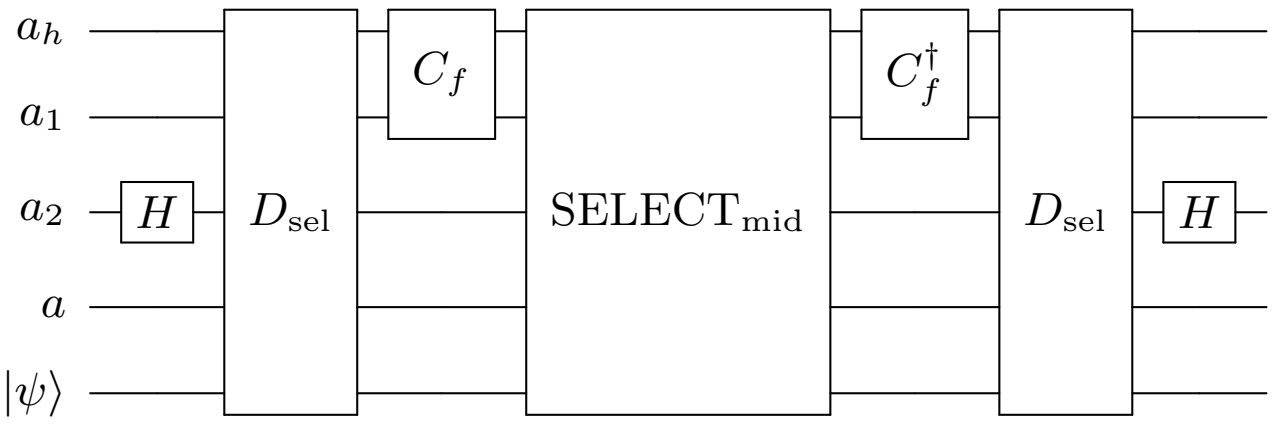
\begin{figure}[t]
\centering
\resizebox{.90\columnwidth}{!}{%
$\Qcircuit @R=.9em @C=.65em {
\lstick{a_h}
 & \qw
 & \multigate{4}{D_{\mathrm{sel}}}
 & \multigate{1}{C_f}
 & \multigate{4}{\mathrm{SELECT}_{\mathrm{mid}}}
 & \multigate{1}{C_f^\dagger}
 & \multigate{4}{D_{\mathrm{sel}}}
 & \qw & \qw \\
\lstick{a_1}
 & \qw
 & \ghost{D_{\mathrm{sel}}}
 & \ghost{C_f}
 & \ghost{\mathrm{SELECT}_{\mathrm{mid}}}
 & \ghost{C_f^\dagger}
 & \ghost{D_{\mathrm{sel}}}
 & \qw & \qw \\
\lstick{a_2}
 & \gate{H}
 & \ghost{D_{\mathrm{sel}}}
 & \qw
 & \ghost{\mathrm{SELECT}_{\mathrm{mid}}}
 & \qw
 & \ghost{D_{\mathrm{sel}}}
 & \gate{H} & \qw \\
\lstick{a}
 & \qw
 & \ghost{D_{\mathrm{sel}}}
 & \qw
 & \ghost{\mathrm{SELECT}_{\mathrm{mid}}}
 & \qw
 & \ghost{D_{\mathrm{sel}}}
 & \qw & \qw \\
\lstick{\ket{\psi}}
 & \qw
 & \ghost{D_{\mathrm{sel}}}
 & \qw
 & \ghost{\mathrm{SELECT}_{\mathrm{mid}}}
 & \qw
 & \ghost{D_{\mathrm{sel}}}
 & \qw & \qw \\
}$%
}
\caption{Block encoding of the discrete adiabatic interpolation.
The two outer SELECT gates share the ancilla $a_2$. The middle
SELECT flips $a_h$, so the source projector enters only once in
each off-diagonal block.}
\label{fig:adiabatic-block}
\end{figure}

\begin{figure}[t]
\centering
$\Qcircuit @R=1.0em @C=.7em {
\lstick{a_h} & \qw & \ctrl{2} & \qw & \qw \\
\lstick{a_2} & \qw & \ctrl{1} & \qw & \qw \\
\lstick{\ket{\psi}}
    & \gate{U_b^\dagger} & \gate{R_0} & \gate{U_b} & \qw \\
}$
\caption{Outer gate $D_{\mathrm{sel}}$, where
$U_b\ket 0=\ket{b}$ and $R_0=I-2\ket 0\bra 0$.
When both controls are one, the conjugated reflection flips the
sign of the source component and preserves its orthogonal
complement.}
\label{fig:adiabatic-qb}
\end{figure}
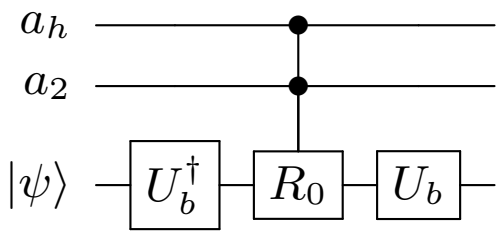

To insert $Q_b$, the outer gate $D_{\mathrm{sel}}$ in \cref{fig:adiabatic-qb} applies $I-2\ket b\!\bra b$ when
$a_h=a_2=1$. Because SELECT flips $a_h$, this reflection acts
on the input side of the upper-right block and on the output side of its adjoint. Preparing and projecting $a_2$ in $\ket{+}$
gives
\begin{equation}
 \tfrac12\bigl[I+(I-2\ket b\!\bra b)\bigr]=Q_b.    
\end{equation}
The full circuit $U_H(f)$ in \cref{fig:adiabatic-block} therefore
has zero-signal block
\begin{equation}
    \bigl(\bra{0_{\rm sig}}\otimes I\bigr)U_H(f)
    \bigl(\ket{0_{\rm sig}}\otimes I\bigr)
    =\frac{H(f)}{\sqrt{2}\rho_f},
    \label{eq:adiabatic-encoded-block}
\end{equation}
where $\ket{0_{\rm sig}}$ denotes the all-zero state of $(a_1,a_2,a)$ in the ancilla registers.

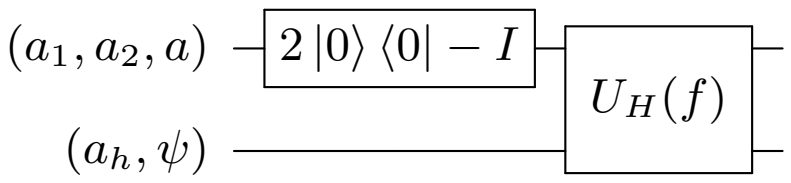
\begin{figure}[t]
\centering
$\Qcircuit @R=.85em @C=.62em {
\lstick{(a_1,a_2,a)}
    & \gate{2\ket{0}\bra{0}-I} & \multigate{1}{U_H(f)} & \qw \\
\lstick{(a_h,\psi)}
    & \qw & \ghost{U_H(f)} & \qw \\
}$
\caption{One discrete adiabatic walk step. The Hamiltonian
qubit $a_h$ belongs to the system register.}
\label{fig:walk}
\end{figure}

\paragraph{Walk and final filtering.}
Let $\Pi_0=\ket{0_{\rm sig}}\!\bra{0_{\rm sig}}\otimes I$.
At each value of $f$ in the adiabatic schedule, we apply the qubitized walk step shown in \cref{fig:walk},
\begin{equation}
    W(f)=U_H(f)(2\Pi_0-I).
\end{equation}
During the adiabatic interpolation, each walk step $W(f)$ uses
one matrix query. For the Poisson block encoding, a single spatial
circuit implements the coherent choice between $U_A$ and
$U_A^\dagger$ by controlling the direction of the selected shift
\cite[Appendix~A.3]{costa2026constant}. Thus $T$ adiabatic steps
use $T$ matrix queries.

After the interpolation, we apply the Dolph--Chebyshev filter as
a linear combination of powers of the endpoint walk $W(1)$ \cite{costa22}. We count these filtering queries separately. After successful filtering, we project the signal registers onto
zero and retain the solution sector $a_h=0$.

\subsection{Kernel-reflection shortcut}
\label{app:shortcut_2}

The shortcut of Dalzell~\cite{dalzell2024shortcut} prepares a candidate
solution by reflecting an auxiliary basis state about the
kernel of an augmented operator. Let $A=B_d$ and define
\begin{equation}
    r=\|A^{-1}\ket b\|_2,
    \qquad
    \ket u=\frac{A^{-1}\ket b}{r}.
\end{equation}
We consider the unknown-norm setting and use a trial value
$t\geq 1$ for $r$. Let $\ket e$ be an appended basis state
orthogonal to the original system space. We define
\begin{align}
A_t &= A\oplus t^{-1} \nonumber\\
    \ket{b'} &= \frac{\ket b+\ket e}{\sqrt{2}}\nonumber \\
G_t &= (I-\ket{b'}\bra{b'})A_t .
\label{eq:G_t}
\end{align}

Since $A_t$ is invertible, the kernel of $G_t$ is spanned by
$A_t^{-1}\ket{b'}$. The normalized kernel state is
\begin{equation}
    \ket{k_t}
    =
    \frac{r\ket u+t\ket e}{\sqrt{r^2+t^2}}.
\end{equation}

\paragraph{Kernel reflection.}
When $t=r$, the kernel state is the equal superposition of $\ket u$ and $\ket e$, so reflection about it maps $\ket e$
to $\ket u$. For general $t$, the ideal reflection gives
\begin{equation}
    \begin{aligned}
    (2\ket{k_t}\bra{k_t}-I)\ket e
    &=
    \frac{2rt}{r^2+t^2}\ket u
    +\frac{t^2-r^2}{r^2+t^2}\ket e .
    \end{aligned}
    \label{eq:shortcut-reflection}
\end{equation}
Projecting onto the original system space removes the $\ket e$ component. The accepted state is $\ket u$ for an ideal reflection, and its success probability is
\begin{equation}
    p_{\mathrm{ideal}}(t)
    =
    \frac{4r^2t^2}{(r^2+t^2)^2}.
\end{equation}
Thus a trial value close to $r$ gives a high probability of
accepting the solution.

\begin{figure}[t]
\centering
$\Qcircuit @R=.85em @C=.55em {
\lstick{a_A} & \multigate{2}{U_{A_t}} & \qw & \qw & \qw & \qw \\
\lstick{f_G} & \ghost{U_{A_t}} & \qw & \targ & \qw & \qw \\
\lstick{S_{\mathrm{aug}}}
    & \ghost{U_{A_t}} & \gate{U_{b'}^\dagger}
    & \ctrlo{-1} & \gate{U_{b'}} & \qw \\
}$
\caption{Block encoding of $G_t$. The open control tests whether the entire augmented system register $S_{\mathrm{aug}}$ is zero. The first block acts trivially on $f_G$.}
\label{fig:shortcut-G}
\end{figure}
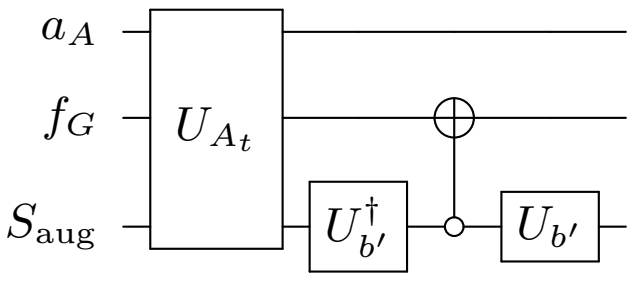

\paragraph{Circuit implementation.}
The circuit in \cref{fig:shortcut-G} first applies the block
encoding $U_{A_t}$ and then marks the component along $\ket{b'}$
with a flag qubit $f_G$. To do this, we apply $U_{b'}^\dagger$,
flip the initially zero flag if the augmented system register is
in $\ket{0}$, and apply $U_{b'}$ to restore the original basis.
Since $U_{b'}\ket{0}=\ket{b'}$, the component with $f_G=0$ is
orthogonal to $\ket{b'}$. The block obtained by taking both the
flag and the signal ancillas of $U_{A_t}$ to be zero at input
and output is therefore
\begin{equation}
G_t = U_{b'}(I-\ket{0}\bra{0})U_{b'}^\dagger A_t
    = (I-\ket{b'}\bra{b'})A_t .    
\end{equation}

We use QSVT to approximate the reflection
$2\Pi_{\ker G_t}-I$ about the kernel of
$G_t$~\cite{dalzell2024shortcut}. Let $\Delta_{\rm sv}$ be a lower bound on the smallest nonzero singular value of the encoded
matrix. The even polynomial $K_{\Delta_{\rm sv},\ell}$ equals
$+1$ at zero and approximates $-1$ on $[\Delta_{\rm sv},1]$.
Acting on the right singular subspaces of $G_t$, it therefore preserves the component of the reference state $\ket e$ in
$\ker G_t$ and approximately reverses the sign of its orthogonal component. We accept a trial when the QSVT signal check passes
and the system is projected onto the original system space. In the unknown-norm benchmark, we then apply the final filter
to the accepted state to reach the target solution-state accuracy.

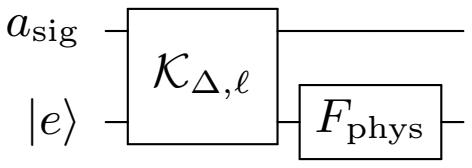
\begin{figure}[t]
\centering
$\Qcircuit @R=.65em @C=.45em {
\lstick{a_{\mathrm{sig}}}
    & \multigate{1}{\mathcal K_{\Delta,\ell}}
    & \qw & \qw \\
\lstick{\ket{e}}
    & \ghost{\mathcal K_{\Delta,\ell}}
    & \gate{F_{\mathrm{phys}}} & \qw \\
}$
\caption{Kernel-reflection stage of the shortcut.
$\mathcal K_{\Delta,\ell}$ implements $K_{\Delta,\ell}$ using
the block encoding of $G_t$ and its adjoint.
$F_{\mathrm{phys}}$ checks that the output lies in the
original system space.}
\label{fig:shortcut-run}
\end{figure}

\paragraph{Final filtering.}
After a successful kernel reflection, we append the Hamiltonian
qubit in $\ket{1}_{a_h}$ and initialize% REVIEW: should this be |0>_{a_h} (solution sector a_h=0)?
 the endpoint walk's
signal registers to zero. We then apply the same endpoint
filter as in the discrete adiabatic solver. This follows the
unknown-norm comparison in Ref.~\cite{costa2026constant}, which used the sequential LCU filter because it can detect some failures before
the full filtering circuit has run. We choose the reflection
and filtering degrees jointly to meet the prescribed
solution-state accuracy.

\subsection{Low--Su block-preconditioned QSVT solver}
\label{app:low-su}

We implement the block-preconditioned inversion of
Low and Su~\cite[Sec.~6.1, Theorem~4]{lowsu}. Their method rescales
the source direction and then applies an inverse QSVT polynomial. A constant-factor estimate of the inverse-state norm suffices to
choose a scale with constant success probability in their analysis. In our benchmark, the inversion circuit receives the source scale
$s$ and an inverse bound $K_s$ as inputs.

\paragraph{Inverse normalization and success probability.}
Let $A$ be the invertible contraction encoded by the matrix oracle and let $\ket b$ be the normalized source. Write
\begin{equation}
    \ket{x}=A^{-1}\ket b,\qquad
    r=\|\ket{x}\|_2,\qquad K=\|A^{-1}\|_2.
\end{equation}
An ideal block encoding of $A^{-1}/K$ gives the successful component $\ket{x}/K$. Its success probability is $p=(r/K)^2$,
and the normalized output conditioned on success is $\ket{x}/r$. For Poisson, $A=B_d=\mathcal L_d/\alpha_d$ and $\ket b=\ket g$. The smallest eigenvalue of $B_d$ is $\sin^2\theta_m$, where $\theta_m=\pi/[2(m+1)]$. Hence $K=\csc^2\theta_m$ and
$r=\alpha_d\|\mathbf u_m\|_2/\|\mathbf g_m\|_2$.

\paragraph{Scaling the right-hand side.}
Set $P_b=\ket b\!\bra b$ and define
\begin{equation}
    S_s=sP_b+(I-P_b),\qquad A_s=S_sA,\qquad 0<s\leq1.
\end{equation}
Since $S_s\ket b=s\ket b$, applying the preconditioned inverse to the normalized source gives $A_s^{-1}\ket b=\ket{x}/s$.
The inverse-state norm increases by a factor $1/s$, while the normalized solution remains $\ket{x}/r$. Even for the positive
Poisson matrix $B_d$, the product $S_sB_d$ can be non-Hermitian.

\paragraph{Block encoding and query count.}
Let $U_b\ket{0}=\ket b$. We apply $U_b^\dagger$, rotate a flag
qubit initially in $\ket0$ by $R_y(2\arccos s)$ when the source
register is all zero, and then apply $U_b$. The zero-to-zero
block on the flag is
\begin{equation}
    U_b\bigl[I+(s-1)\ket0\!\bra0\bigr]U_b^\dagger=S_s.
\end{equation}
Applying this circuit after $U_A$, with separate signal
ancillas, encodes $A_s=S_sA$. For Poisson, $U_A=U_{B_d}$ and
$U_b=U_g$. When $s<1$, each product query or its adjoint uses one Laplacian-oracle call and one call each to $U_g$ and
$U_g^\dagger$. Including the initial preparation of $\ket g$,
a degree-$L$ inversion attempt uses $L$ Laplacian-oracle calls,
$L+1$ calls to $U_g$, and $L$ calls to $U_g^\dagger$.
At $s=1$, the source-rescaling circuit can be omitted.

\paragraph{Spectral bound and choice of scaling.}
Using $A_s^{-1}=A^{-1}S_s^{-1}$ and
$S_s^{-2}=I+(s^{-2}-1)P_b$ gives
\begin{align}
    A_s^{-1}(A_s^{-1})^\dagger
    &=A^{-1}(A^{-1})^\dagger
      +(s^{-2}-1)\ket{x}\!\bra{x}, \nonumber\\
    K^2 &\leq\|A_s^{-1}\|_2^2
          \leq K^2+(s^{-2}-1)r^2.
    \label{eq:pre-gap}
\end{align}
Choose $K_s\geq\|A_s^{-1}\|_2$. For a polynomial
normalization $\nu\geq1$, the ideal inverse block
$A_s^{-1}/(\nu K_s)$ succeeds with probability
$p_s=r^2/(\nu^2s^2K_s^2)$. The balanced choice
$s=r/K=\sqrt p$ permits $K_s=K\sqrt{2-p}$, giving
$p_s=1/[\nu^2(2-p)]$.

In the three-dimensional Poisson readout benchmark, we obtain $r$ from the classical reference solution and set
$s=\min\{1,1.55\,r/K\}$. We use the same multiplier at $m=8$ and $m=16$. The simulation sets the polynomial cutoff from the singular values of the preconditioned matrix in the simulated subspace. The reported inversion cost treats these quantities as
supplied inputs and includes no quantum norm-estimation stage.

\paragraph{Inverse polynomial and final accuracy.}
Choose a real odd polynomial $P$ satisfying
\begin{equation}
    \max_{z\in[-1,1]}|P(z)|\leq\nu,\qquad
    \max_{z\in[1/K_s,1]}
    \left|P(z)-\frac{1}{K_sz}\right|\leq\eta.
    \label{eq:pre-poly}
\end{equation}
For a minimax construction, $Q(z)=K_szP(z)$ is even and
$Q(0)=0$. The full-interval constraint becomes
$|Q(z)|\leq\nu K_sz$ on $[0,1]$, and the inverse-error constraint becomes $|Q(z)-1|\leq\eta K_sz$ on $[1/K_s,1]$. We use
Ref.~\cite[Theorem~1]{berntsoninverse} as a degree benchmark.

For $A_s=U_s\Sigma_sV_s^\dagger$, QSVT implements the
inverse orientation $V_sP(\Sigma_s)U_s^\dagger/\nu$~\cite{qsvt}.
On input $\ket b$, its successful component differs from $\ket{x}/(\nu sK_s)$ by at most $\eta/\nu$ in two-norm. The ideal component has norm $a_s=r/(\nu sK_s)$. If $\eta/\nu<a_s$, the normalized output is within $2\eta/(\nu a_s)$ of $\ket{x}/r$. We choose the polynomial degree to meet the final solution-state tolerance upon successful postselection. This is why the Low--Su inversion requires no separate final filter.

\section{Laplacian block encoding and right-hand-side state preparation}
\label{sec:common-oracles}

All three solvers use two common circuits. The matrix oracle $U_A$ block-encodes the normalized Laplacian $B_d$, and the
state-preparation oracle $U_b$ loads the normalized right-hand
side. We describe the Laplacian block encoding and the role of the
right-hand-side preparation oracle here. In the benchmark
methodology, we define the source function $g(\mathbf r)$ used
in the numerical tests and give the circuit that prepares the
corresponding state.

\subsection{Laplacian block encoding}
\label{sec:laplacian-block-encoding}

Let $\mathcal L_d$ denote the centred-difference approximation to
$-\Delta$ on the unit cube with homogeneous Dirichlet conditions,
$m$ interior points per axis, $h=1/(m+1)$, and $N=m^d$. If
$L=\operatorname{tridiag}(-1,2,-1)$, then the rescaled matrix is
\begin{align}
\hat{\mathcal L}_d
&=-\frac{h^2}{4d}\mathcal L_d
=-\frac{1}{4d}\sum_{\ell=1}^d
 I_m^{\otimes(\ell-1)}\otimes L\otimes I_m^{\otimes(d-\ell)}
 \nonumber\\
&=-\frac12 I_N+
  \frac{1}{4d}\sum_{\ell=1}^d(S_{\ell,+}+S_{\ell,-}).
\label{eq:rescaled-laplacian-shifts}
\end{align}
Here $S_{\ell,\pm}$ shifts one step along coordinate $\ell$ and
maps a basis state to zero if the step would leave the interior grid.
In one and two dimensions this gives
\[
 \hat{\mathcal L}_1=-L/4,\qquad
 \hat{\mathcal L}_2=-(L\otimes I_m+I_m\otimes L)/8 .
\]
The rescaled system has right-hand side
$\hat{\mathbf g}_m=-h^2\mathbf g_m/(4d)$ and the same solution
as $\mathcal L_d\mathbf u_m=\mathbf g_m$.
The unit-norm matrix is
$\bar{\mathcal L}_d=\hat{\mathcal L}_d/
\cos^2(\pi/[2(m+1)])$. We block encode $\hat{\mathcal L}_d$
directly using the coefficients in \eqref{eq:rescaled-laplacian-shifts}.

The
selector qubit $b$ chooses between the identity ($b=0$) and a
shift ($b=1$). The axis register $\ell$ chooses the coordinate
to shift, and the direction qubit $s$ chooses a positive
($s=0$) or negative ($s=1$) shift. A boundary flag records
whether the selected shift would leave the grid.

\paragraph{Preparing the selector registers.}
The preparation circuit $P_d$ applies a Hadamard to each of
$b$ and $s$ and prepares $\ell$ uniformly over the $d$ axes.
In one dimension the axis is fixed, so no axis register is
required. In two dimensions a single Hadamard prepares the
axis qubit. In three dimensions, the axis preparation is
\begin{equation}
\ket{00}
\longmapsto
\frac{\ket{00}+\ket{01}+\ket{10}}{\sqrt{3}},    
\end{equation}
with the three labels assigned to $x$, $y$, and $z$,
respectively. We prepare this state by applying
$R_y(2\arcsin(1/\sqrt{3}))$ to the high bit, followed by a
Hadamard on the low bit controlled on the high bit being zero.

\begin{figure}[t]
\centering
\resizebox{0.87\columnwidth}{!}{%
\begin{tikzpicture}[
    x=1cm, y=.60cm,
    every node/.style={font=\small},
    gate/.style={draw, fill=white, minimum height=.46cm, inner sep=2pt}
]
% Panel (a)
\node[anchor=west] at (-1.05,.55) {\textbf{(a)}};
\node[anchor=east] at (-.12, 0) {$L\colon\ket{0}$};
\node[anchor=east] at (-.12,-1) {$f\colon\ket{0}$};
\node[anchor=east] at (-.12,-2) {$\mathbf{x}$};

\foreach \row in {0,-1,-2}
    \draw (0,\row)--(6.5,\row);

\node[gate] at (.45,0) {$P_d$};
\node[gate] at (1.35,0) {$-Z_b$};
\foreach \pos/\op in {
    2.35/{R_\ell},
    3.85/{C_s X^{\otimes q}},
    5.65/{\mathrm{BND}_b}
}{
    \draw (\pos,0)--(\pos,-2);
    \fill (\pos,0) circle (1.3pt);
    \node[gate] at (\pos,-2) {$\op$};
}
\node[gate] at (5.65,-1) {$\oplus$};

% Panel (b)
\begin{scope}[yshift=-2.10cm]
\node[anchor=west] at (-1.05,.55) {\textbf{(b)}};
\node[anchor=east] at (-.12, 0) {$L$};
\node[anchor=east] at (-.12,-1) {$f$};
\node[anchor=east] at (-.12,-2) {$\mathbf{x}$};

\foreach \row in {0,-1,-2}
    \draw (0,\row)--(6.5,\row);

\foreach \pos/\op in {
    .85/{C_b\mathrm{INC}},
    2.65/{C_s X^{\otimes q}},
    4.25/{R_\ell^\dagger}
}{
    \draw (\pos,0)--(\pos,-2);
    \fill (\pos,0) circle (1.3pt);
    \node[gate] at (\pos,-2) {$\op$};
}
\node[gate] at (5.65,0) {$P_d^\dagger$};
\end{scope}
\end{tikzpicture}%
}
\caption{Spatial block encoding of $\hat{\mathcal L}_d$ for $d=1,2,3$. In 1D omit both routing gates.
The output wires of panel (a) continue into the corresponding
input wires of panel (b). Dots on the grouped register $L$
indicate controls on the selector bits specified by each gate.
The signal registers are $L$ and the boundary flag $f$.
The carry ancillas are returned to zero.}
\label{fig:spatial-circuit}
\end{figure}
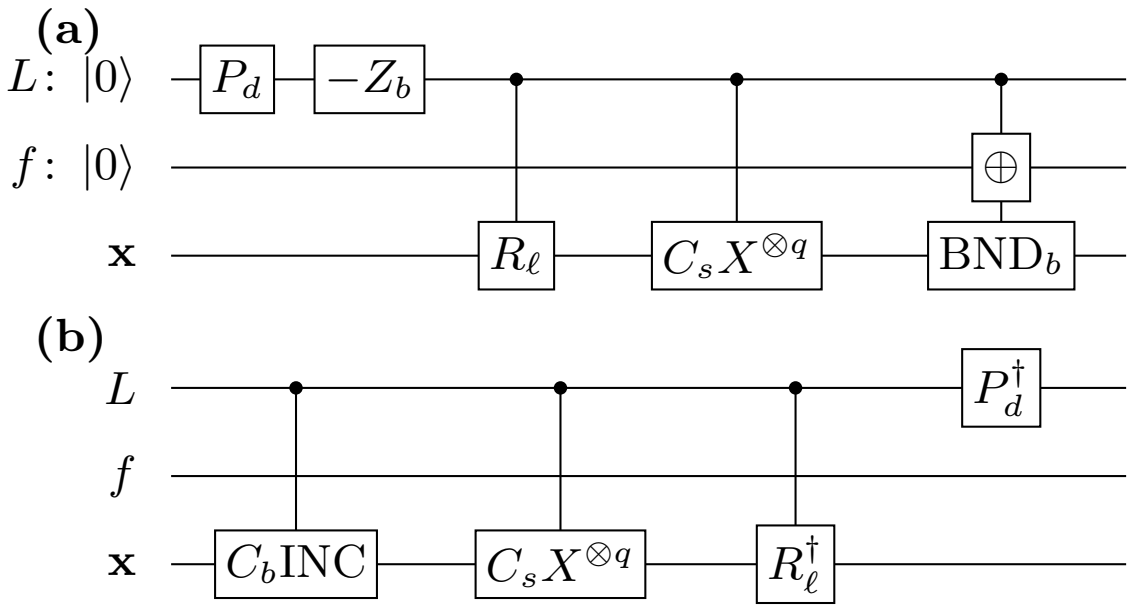

\paragraph{Applying the selected shift.}
For the arithmetic circuit and gate counts below we take $m=2^q$,
$q\geq1$, and label the interior points from $0$ to $2^q-1$ on each
axis. Thus the terminal address has all bits equal to one.
Figure~\ref{fig:spatial-circuit} shows the circuit that shares
one increment circuit across all coordinate axes. The gate
$R_\ell$ routes the selected coordinate to the position register
on which the increment acts. For a negative shift, we complement
the coordinate bits before and after the increment. This turns
increment into decrement. Before the increment, $\mathrm{BND}_b$
toggles the boundary flag if $b=1$ and the active coordinate
equals $m-1$ after the optional complement. This detects the
forbidden input $m-1$ for a positive shift and the forbidden
input $0$ for a negative shift. The increment is controlled
on $b$, and $R_\ell^\dagger$ restores the coordinate order.

The gate $-Z_b=X_bZ_bX_b$ multiplies the amplitude by $-1$ when
$b=0$ selects the identity and by $+1$ when $b=1$ selects a shift.
After applying $P_d^\dagger$ and projecting the selector registers
and boundary flag onto zero, the encoded matrix has coefficient
$-1/2$ for the identity and $+1/(4d)$ for each truncated shift.

In one dimension, the selector uses only two bits: $b$ selects the identity or a shift, and $s$ selects the shift direction.
Both shifts act on the single coordinate register, giving
\begin{equation}
\hat{\mathcal L}_1=-\tfrac12 I_m+\tfrac14(S_++S_-).   
\end{equation}

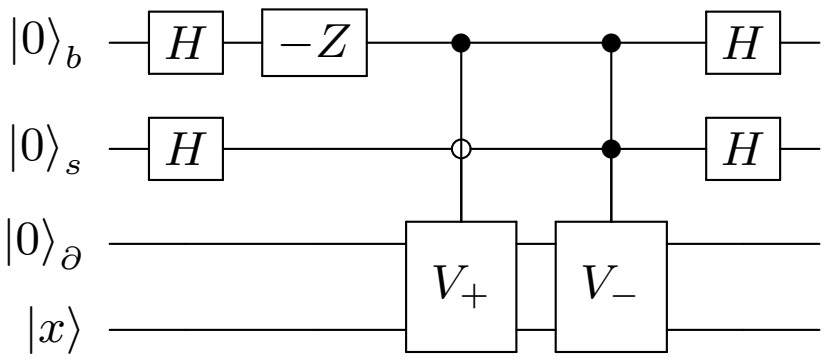
\begin{figure}[htbp]
\centering
$\Qcircuit @R=.85em @C=.8em {
\lstick{\ket{0}_b} & \gate{H} & \gate{-Z} & \ctrl{2} & \ctrl{2} & \gate{H} & \qw \\
\lstick{\ket{0}_s} & \gate{H} & \qw & \ctrlo{1} & \ctrl{1} & \gate{H} & \qw \\
\lstick{\ket{0}_{\partial}} & \qw & \qw & \multigate{1}{V_+} & \multigate{1}{V_-} & \qw & \qw \\
\lstick{\ket{x}} & \qw & \qw & \ghost{V_+} & \ghost{V_-} & \qw & \qw \\
}$
\caption{One-dimensional block encoding of $\hat{\mathcal L}_1$.
The bit $b$ selects identity or shift, and $s$ selects direction.
The flag removes the wraparound at either end of the interval.}
\label{fig:lap-select-1}
\end{figure}

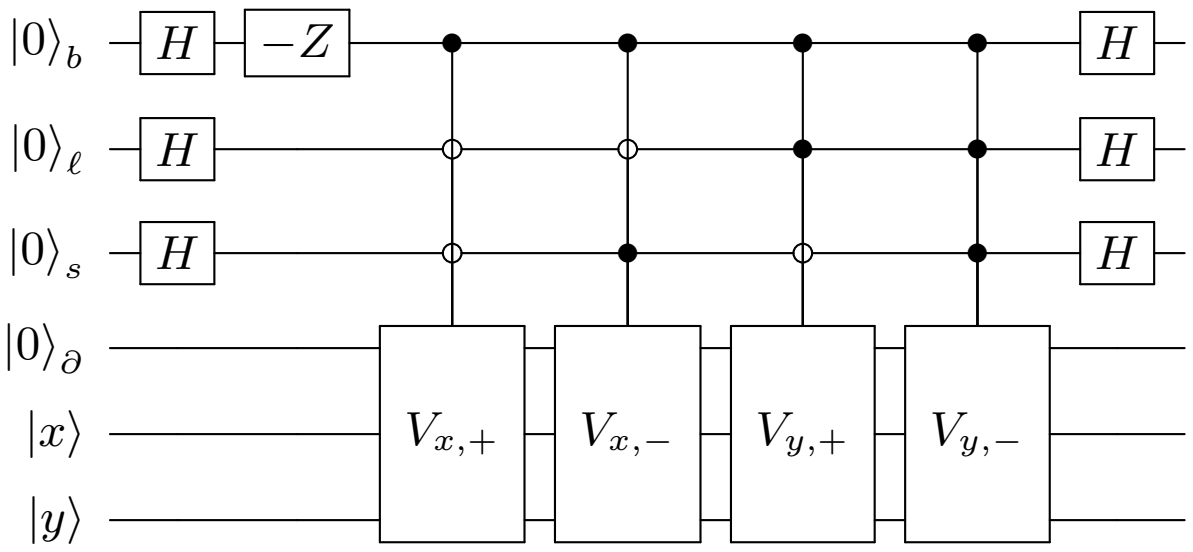
\begin{figure}[htbp]
\centering
$\Qcircuit @R=.85em @C=.62em {
\lstick{\ket{0}_b} & \gate{H} & \gate{-Z} & \ctrl{3} & \ctrl{3} & \ctrl{3} & \ctrl{3} & \gate{H} & \qw \\
\lstick{\ket{0}_{\ell}} & \gate{H} & \qw & \ctrlo{2} & \ctrlo{2} & \ctrl{2} & \ctrl{2} & \gate{H} & \qw \\
\lstick{\ket{0}_s} & \gate{H} & \qw & \ctrlo{1} & \ctrl{1} & \ctrlo{1} & \ctrl{1} & \gate{H} & \qw \\
\lstick{\ket{0}_{\partial}} & \qw & \qw & \multigate{2}{V_{x,+}} & \multigate{2}{V_{x,-}} & \multigate{2}{V_{y,+}} & \multigate{2}{V_{y,-}} & \qw & \qw \\
\lstick{\ket{x}} & \qw & \qw & \ghost{V_{x,+}} & \ghost{V_{x,-}} & \ghost{V_{y,+}} & \ghost{V_{y,-}} & \qw & \qw \\
\lstick{\ket{y}} & \qw & \qw & \ghost{V_{x,+}} & \ghost{V_{x,-}} & \ghost{V_{y,+}} & \ghost{V_{y,-}} & \qw & \qw \\
}$
\caption{Block encoding of the two-dimensional Laplacian. The selector bits choose the coordinate axis $\ell$ and shift direction $\pm$. Open controls select zero and filled controls select one. Each $V_{\ell,\pm}$ uses the shared boundary flag to implement a
unitary dilation of the corresponding truncated shift.}
\label{fig:lap-select-2}
\end{figure}

\begin{figure}[htbp]
\centering
\resizebox{.86\linewidth}{!}{$\Qcircuit @R=.85em @C=.62em {
\lstick{\ket{0}_b} & \gate{H} & \gate{-Z} & \ctrl{4} & \ctrl{4} & \ctrl{4} & \ctrl{4} & \ctrl{4} & \ctrl{4} & \gate{H} & \qw \\
\lstick{\ket{0}_{\ell_1}} & \multigate{1}{P_3} & \qw & \ctrlo{3} & \ctrlo{3} & \ctrlo{3} & \ctrlo{3} & \ctrl{3} & \ctrl{3} & \multigate{1}{P_3^\dagger} & \qw \\
\lstick{\ket{0}_{\ell_0}} & \ghost{P_3} & \qw & \ctrlo{2} & \ctrlo{2} & \ctrl{2} & \ctrl{2} & \ctrlo{2} & \ctrlo{2} & \ghost{P_3^\dagger} & \qw \\
\lstick{\ket{0}_s} & \gate{H} & \qw & \ctrlo{1} & \ctrl{1} & \ctrlo{1} & \ctrl{1} & \ctrlo{1} & \ctrl{1} & \gate{H} & \qw \\
\lstick{\ket{0}_{\partial}} & \qw & \qw & \multigate{3}{V_{x,+}} & \multigate{3}{V_{x,-}} & \multigate{3}{V_{y,+}} & \multigate{3}{V_{y,-}} & \multigate{3}{V_{z,+}} & \multigate{3}{V_{z,-}} & \qw & \qw \\
\lstick{\ket{x}} & \qw & \qw & \ghost{V_{x,+}} & \ghost{V_{x,-}} & \ghost{V_{y,+}} & \ghost{V_{y,-}} & \ghost{V_{z,+}} & \ghost{V_{z,-}} & \qw & \qw \\
\lstick{\ket{y}} & \qw & \qw & \ghost{V_{x,+}} & \ghost{V_{x,-}} & \ghost{V_{y,+}} & \ghost{V_{y,-}} & \ghost{V_{z,+}} & \ghost{V_{z,-}} & \qw & \qw \\
\lstick{\ket{z}} & \qw & \qw & \ghost{V_{x,+}} & \ghost{V_{x,-}} & \ghost{V_{y,+}} & \ghost{V_{y,-}} & \ghost{V_{z,+}} & \ghost{V_{z,-}} & \qw & \qw \\
}$}
\caption{Block encoding of the three-dimensional Laplacian. The selector bits choose the coordinate axis $\ell\in\{x,y,z\}$ and shift direction $\pm$.
Open controls select zero and filled controls select one. Each $V_{\ell,\pm}$ uses the shared boundary flag to implement a unitary dilation of the corresponding truncated shift.}
\label{fig:lap-select-3}
\end{figure}
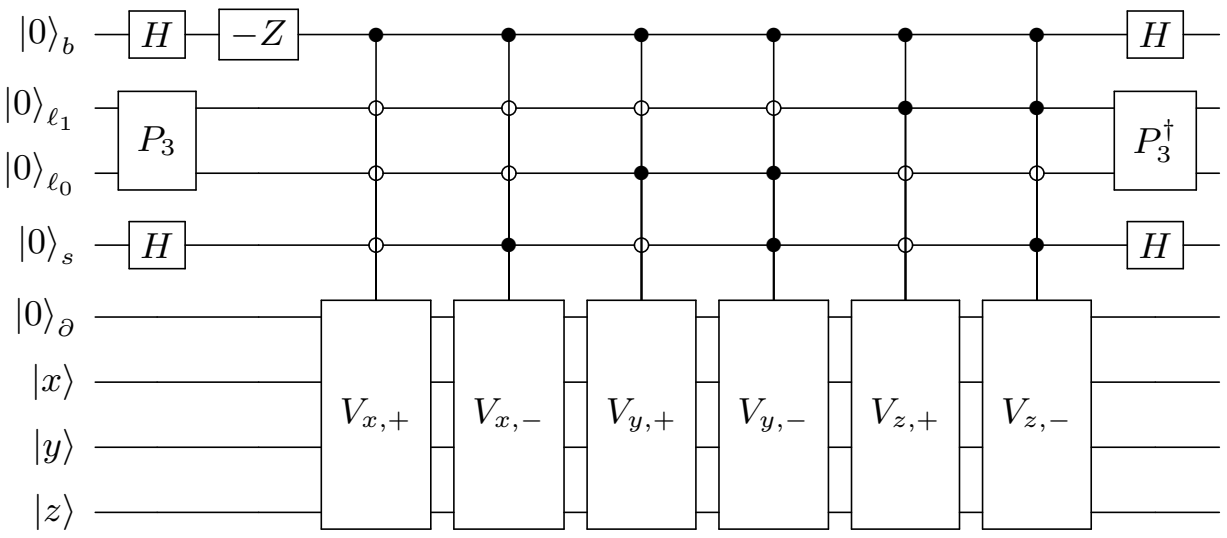

Figures~\ref{fig:lap-select-1}--\ref{fig:lap-select-3}
show the same selection rule with one controlled gate
$V_{\ell,\pm}$ for each signed shift. Each $V_{\ell,\pm}$
performs the corresponding modular shift and toggles the flag
on the forbidden input. Its flag-zero block is therefore the
truncated shift $S_{\ell,\pm}$. The unused axis label $11$ in
three dimensions selects the identity and has zero amplitude
in the prepared axis state.

\subsection{Spatial routing and Toffoli count}
\label{sec:spatial-toffoli}

The circuit in Fig.~\ref{fig:spatial-circuit} uses the same increment circuit for every coordinate axis. When $b=1$, it routes the selected
coordinate to the $x$ register. For a positive shift, it flags the all-ones address and increments the register. For a negative shift,
it complements the bits before these operations and restores them afterwards. This turns the increment into a decrement and flags the
original all-zeros address. The circuit then undoes the routing. Projecting the boundary flag onto $\ket{0}$ removes any shift that
would wrap around the grid. When $b=0$, the coordinates are restored, the boundary flag remains zero, and $-Z_b$ gives the identity term
its minus sign.

For a selected coordinate $z=(z_{q-1},\ldots,z_0)$, the boundary check toggles the flag by $b\prod_{i=0}^{q-1}z_i$. A conjunction
ladder computes $q-1$ intermediate values, toggles the flag with one Toffoli, and uncomputes the intermediate values. The total is $2q-1$ Toffolis.

The controlled increment computes the carries
\begin{equation}
    c_i=b\prod_{j=0}^{i-1}z_j,
    \qquad 1\leq i\leq q-1.
\end{equation}
The circuit then updates the bits from most to least significant. After updating $z_i$ with a CNOT controlled by $c_i$, it uncomputes
$c_i$ while the lower bits still hold their original values. A final
CNOT controlled by $b$ updates the least significant bit. Computing
and uncomputing the carries uses $2q-2$ Toffolis. For example, with
$q=4$, $b=1$, and $z=1011_2$, the carries are
$(c_1,c_2,c_3)=(1,1,0)$, and the increment maps $1011_2$ to
$1100_2$ using six Toffolis. The boundary check and the increment reuse the same $q-1$ clean work qubits.

In one dimension, the increment acts directly on the sole coordinate, so routing costs zero Toffolis. In two dimensions, a controlled swap of the $x$ and $y$ registers routes the selected coordinate to the $x$ position. In three
dimensions, the axis labels $00$, $01$, and $10$ select $x$, $y$,
and $z$, respectively. The low axis bit controls a swap of $x$ and
$y$, and the high axis bit controls a swap of $x$ and $z$. At most
one swap is active on each prepared label. Both swaps act on the
unused label $11$, which has zero amplitude under ideal preparation.
A controlled swap of two $q$-qubit registers uses $q$ Fredkin gates,
each implemented with one Toffoli and two CNOTs. The circuit undoes
the routing in reverse order.

\begin{table}[t]
\centering
\caption{Arithmetic Toffoli counts for the spatial block encoding
in one, two, and three dimensions, where $q$ is the number of qubits per
coordinate. Routing includes its inverse, and the preparation row
includes both $P_d$ and $P_d^\dagger$.}
\label{tab:spatial-toffoli}
\begin{tabular}{@{}l|c|c|c@{}}
\hline
Operation & 1D & 2D & 3D \\
\hline
\hline
Routing                    & $0$ & $2q$   & $4q$   \\
\hline
Boundary check             & $2q-1$ & $2q-1$ & $2q-1$ \\
\hline
Controlled increment       & $2q-2$ & $2q-2$ & $2q-2$ \\
\hline
Spatial SELECT             & $4q-3$ & $6q-3$ & $8q-3$ \\
\hline
$P_d$ and $P_d^\dagger$     & $0$ & $0$    & $0$    \\
\hline
Total arithmetic Toffolis  & $4q-3$ & $6q-3$ & $8q-3$ \\
\end{tabular}
\end{table}

Table~\ref{tab:spatial-toffoli} gives the arithmetic Toffoli count
for one application of the circuit in Fig.~\ref{fig:spatial-circuit}.
The $T$ gates used to synthesize $P_3$ and $P_3^\dagger$ are not
included in the arithmetic Toffoli count. An externally controlled application of the Laplacian
block encoding requires a separate gate count.

\subsection{Worked example on the $8\times8$ grid}
\label{app:worked-example}

On the $8\times8$ grid, each coordinate uses $q=3$ qubits,
so the solution register contains six qubits. One application of
the Laplacian oracle $U_{B_d}$ costs $6q-3=15$ arithmetic Toffolis. In the original quantum walk, an adiabatic step costs $49$ Toffolis: $17$ for the controlled spatial oracle, $24$ for the two source reflections, and $8$ for the signal-register reflection. Omitting
the inactive source reflection saves $12$ Toffolis, reducing the adiabatic step to $37$.

Both walk implementations use the original filter. Each
controlled walk step in this filter costs $53$ Toffolis. Relative to the original adiabatic step, the extra control adds two Toffolis to the spatial oracle and two to the signal-register
reflection. On the same grid, a shortcut kernel query costs $28$ Toffolis and a Low--Su product query costs $25$, before QSVT signal-phase costs (\cref{tab:solver-toffolis-per-call}).

Let $\bar D$ and $\bar F$ denote the expected numbers of adiabatic
and filter steps per accepted solution state, including failed
attempts. On the $8\times8$ grid at $\epsilon_{\mathrm{sol}}=0.01$,
\cref{fig:three-solver-mesh} gives $\bar D+\bar F\simeq345.78$. These two stages cost $49\bar D+53\bar F$ arithmetic Toffolis for the original walk. Using one source reflection per adiabatic step reduces the cost to $37\bar D+53\bar F$, saving $12\bar D$
Toffolis per accepted state.

\paragraph{CNOTs and logical qubits.}
For $m=2^q$ and $d\in\{1,2,3\}$, the spatial oracle uses
$(d+1)(q+1)$ logical qubits. Its shift and routing operations use
$(4d-1)q$ explicit CNOTs when Toffolis are counted as primitive gates (\cref{sec:spatial-toffoli}). On the $8\times8$ grid, this gives $12$ logical qubits and $21$ CNOTs. With workspace reuse, $19$ logical qubits suffice for one original adiabatic
step, $17$ for one shortcut kernel query, and $16$ for one Low--Su product query. The peak width of a complete solver also
depends on which auxiliary registers are live at the same time.

%%%%%%%%%%%%%%%%%%%%%%%%%%%%%%%%%%%%%%%%%%%%%%%%%%%%%

\section{Numerical tests: supporting material}
\label{app:numerical-tests-support}

This appendix supplements the solution-state benchmarks in
\cref{sec:benchmark_method} and the projected crossover in
\cref{sec:qw-average-crossover}. We first examine how the cost of
preparing a solution state depends on the target accuracy in one
and two dimensions. We then report the one-dimensional walk cost
under grid refinement. The final subsection compares projected
classical and quantum times for estimating the whole-cube average
in three dimensions. Throughout, $m$ denotes the number of
interior grid points per coordinate axis.

For the solution-state benchmarks, $\epsilon$ denotes the target
error of the normalized state accepted after filtering, and
$\Delta$ denotes the error before the final filter. For the
quantum walk, we evaluate $\Delta$ after the adiabatic evolution.
For the unknown-norm shortcut, we evaluate it after successful
kernel-reflection preparation. At each target $\epsilon$, we report
the value of $\Delta$ for the tested configuration that minimizes
the expected number of matrix queries per accepted state, including
preparation, filtering, and repetitions.

\subsection{One-dimensional Poisson problem}
\label{app:qw-1d-support}

\begin{figure}[t]
    \centering
    \includegraphics[width=0.8\linewidth]{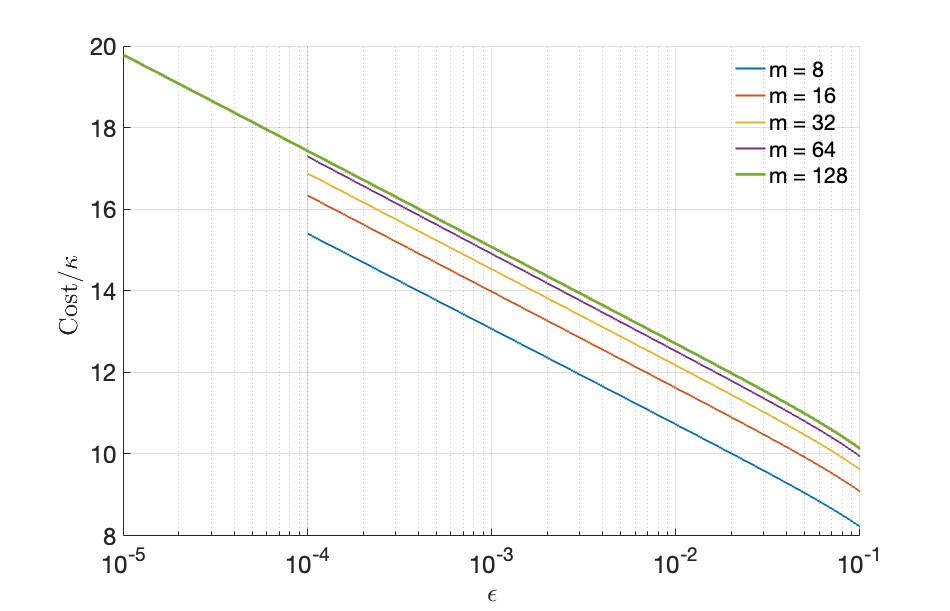}
    \par\smallskip
    \includegraphics[width=0.8\linewidth]{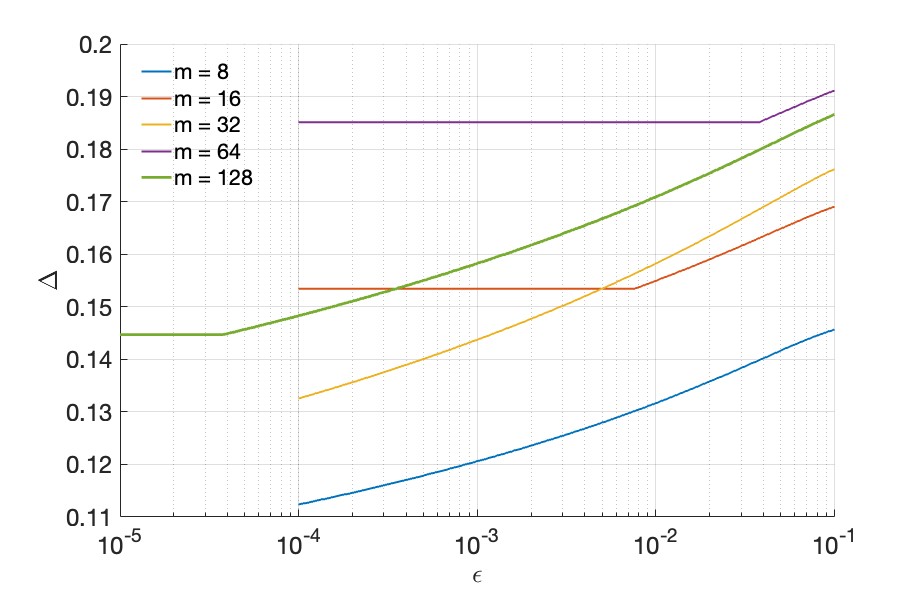}
    \caption{Quantum-walk benchmarks in one dimension. The upper
    panel shows the expected matrix queries per accepted solution
    state divided by $\kappa_m$. The lower panel shows the selected
    prefilter error $\Delta$. Each curve has a fixed grid size $m$.
    All five grids cover $10^{-4}\leq\epsilon\leq10^{-1}$, and
    the $m=128$ curve extends to $\epsilon=10^{-5}$.}
    \label{fig:qw-1d-fixed-grid}
\end{figure}

Figure~\ref{fig:qw-1d-fixed-grid} shows the quantum-walk cost and
the selected prefilter error for $m=8,16,32,64,128$. To compare
grids, we divide the expected query count by the spectral
condition number of the discrete Dirichlet Laplacian,
\begin{equation}
    \kappa_m=\cot^2\!\left(\frac{\pi}{2(m+1)}\right).
    \label{eq:app-poisson-kappa}
\end{equation}
At fixed $m$, the normalized cost grows approximately linearly
with $\log(1/\epsilon)$ over the range tested. At $m=32$, for
example, tightening the final tolerance from $10^{-1}$ to $10^{-4}$
raises the normalized cost from $9.62$ to $16.88$, while the
selected prefilter error falls from $0.176$ to $0.133$. Thus the
lowest-cost configuration tested for $\epsilon=10^{-4}$ ends the
adiabatic evolution at $\Delta\simeq0.133$ and uses the endpoint
filter to reach the final tolerance.

\subsection{Two-dimensional Poisson problem}
\label{app:qw-shortcut-2d-support}

We compare the quantum walk and the unknown-norm shortcut at
$m=4,8,16$. Each square grid gives $N=m^2$ unknowns and has
the same Laplacian condition number $\kappa_m$ as the
one-dimensional grid with $m$ interior points.

\begin{figure}[t]
    \centering
    \includegraphics[width=0.8\linewidth]{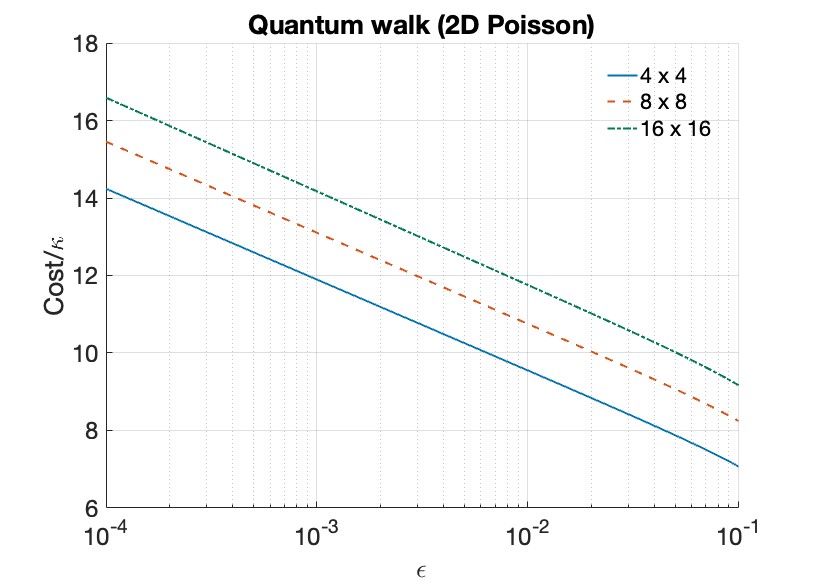}
    \par\smallskip
    \includegraphics[width=0.8\linewidth]{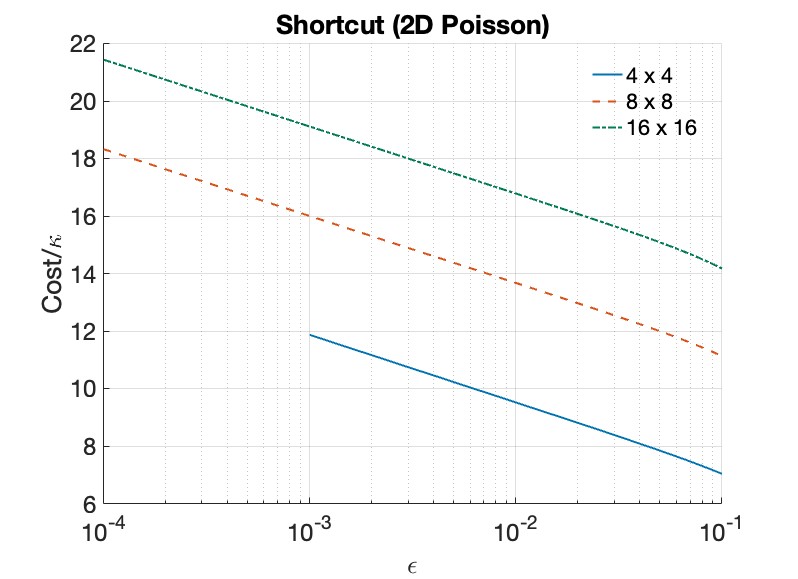}
    \caption{Expected matrix queries per accepted solution state,
    divided by $\kappa_m$, for the two-dimensional Poisson problem.
    The upper panel shows the quantum walk and the lower panel shows
    the unknown-norm shortcut. The panels use different vertical
    scales. For $m=4$, the shortcut curve ends at $\epsilon=10^{-3}$,
    the tightest tolerance tested on that grid.}
    \label{fig:cost-2d-support}
\end{figure}

Figure~\ref{fig:cost-2d-support} shows the expected query count
per accepted solution state divided by $\kappa_m$. At $m=4$,
the two solvers have similar costs over their common range of
tolerances. The difference grows on the finer grids. At
$\epsilon=10^{-4}$, the normalized costs are $15.46$ for the
walk and $18.32$ for the shortcut at $m=8$, and $16.60$ and
$21.44$, respectively, at $m=16$. The arithmetic Toffoli cost
of each solver operation is given in
\cref{tab:solver-toffolis-per-call}.

\begin{figure}[t]
    \centering
    \includegraphics[width=0.8\linewidth]{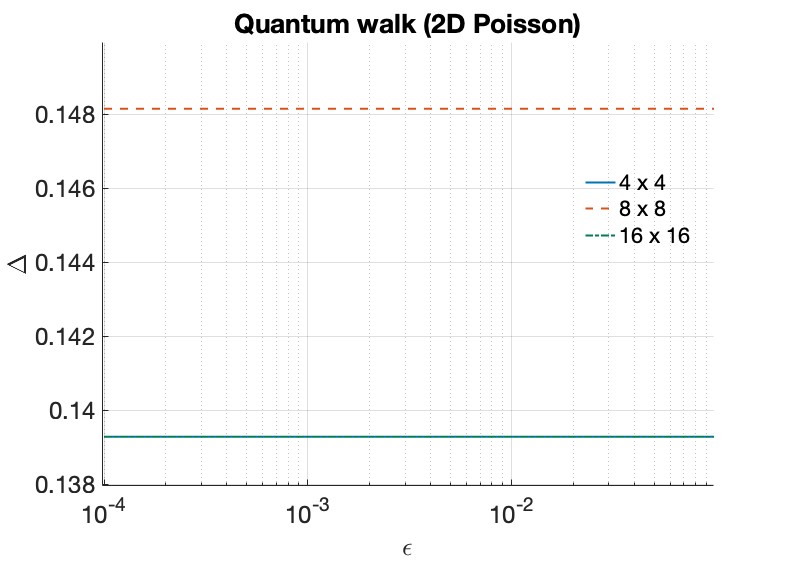}
    \par\smallskip
    \includegraphics[width=0.8\linewidth]{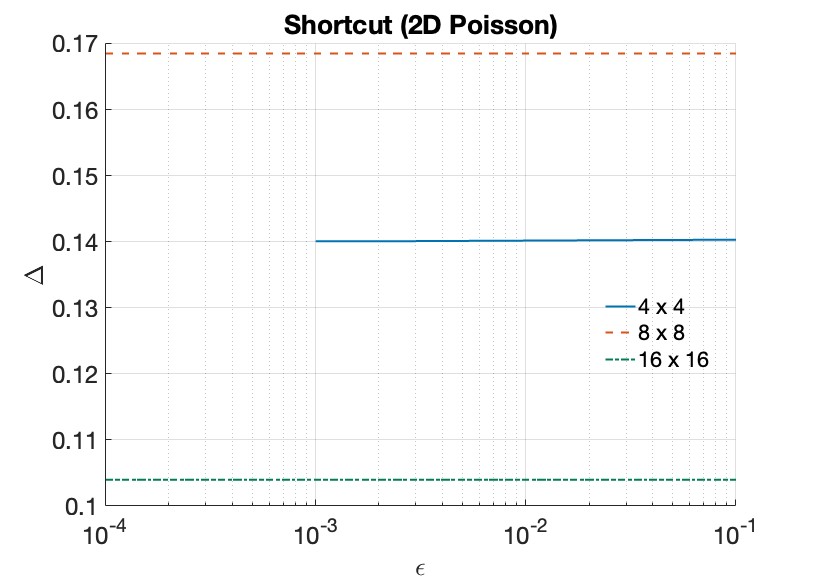}
    \caption{Selected prefilter error $\Delta$ as a function of
    the final solution-state tolerance $\epsilon$ in two dimensions.
    The upper panel shows the quantum walk and the lower panel
    shows the shortcut. The walk curves for $m=4$ and $m=16$
    overlap at the resolution shown. Horizontal segments indicate
    that the same prefilter error was selected for several final
    tolerances.}
    \label{fig:delta-2d-support}
\end{figure}

Figure~\ref{fig:delta-2d-support} shows the prefilter errors
selected at each final tolerance. In order of increasing grid
size ($m=4,8,16$), the walk gives
$\Delta\simeq0.139,0.148,0.139$, and the shortcut gives
$\Delta\simeq0.140,0.169,0.104$. These values vary little over
the plotted range. At $m=16$, the shortcut reaches the filter
with a smaller error than the walk, yet uses more queries per
accepted state at $\epsilon=10^{-4}$.

\subsection{One-dimensional cost under grid refinement}
\label{app:qw-1d-mesh}

For the grid-refinement comparison in \cref{sec:benchmark_method},
we set $\epsilon_{\mathrm{sol}}(m)=0.81/(m+1)^2$ and report the
expected number of walk queries per accepted state without
dividing by $\kappa_m$. Refining the grid therefore increases
the condition number and tightens the accuracy requirement. From
$m=32$ to $m=64$, the expected query count rises from approximately
$6{,}536$ to $28{,}440$, a factor of $4.35$.

\subsection{Three-dimensional crossover for the whole-cube average}
\label{app:qw-3d-crossover}

\begin{figure*}[tbp]
    \centering
    \includegraphics[width=0.9\textwidth]{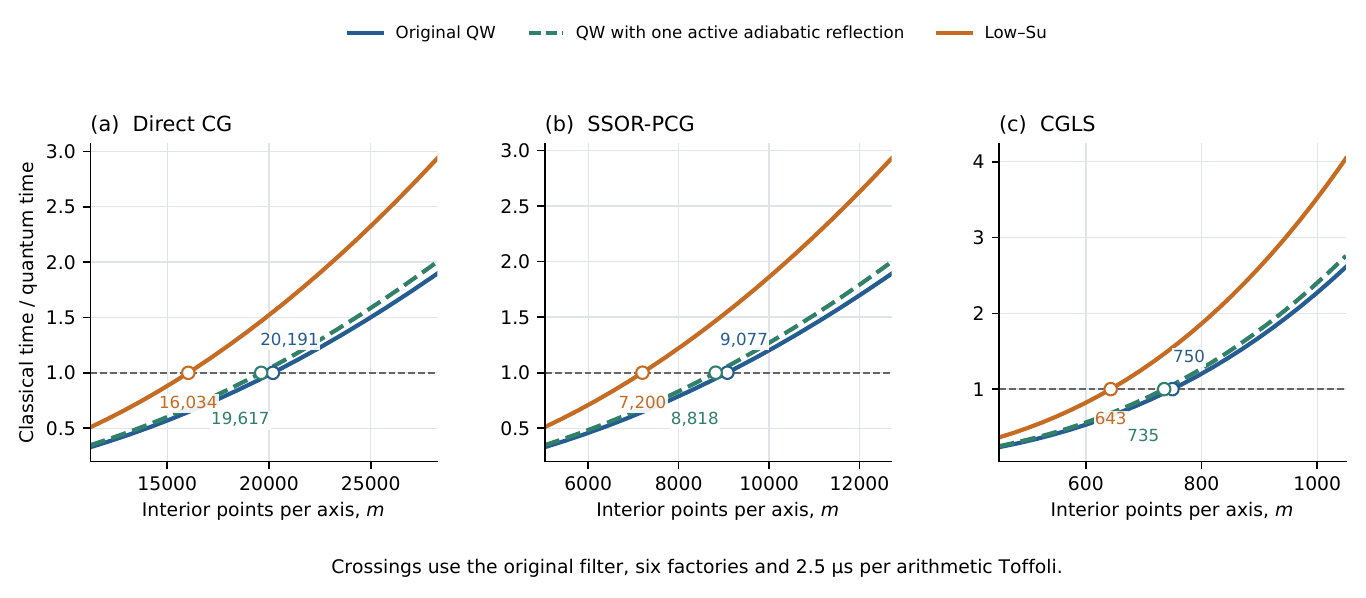}
    \caption{Projected ratio of classical to quantum time per whole-cube
    average at absolute error $10^{-5}$, assuming a known conversion
    norm. Each panel shows the original quantum walk (solid blue),
    the walk with the inactive source reflection omitted from each
    adiabatic step (dashed green), and Low--Su (solid orange). Both
    walks use the original filter. The classical solver is direct CG
    in (a), SSOR-PCG in (b), and CGLS in (c). The horizontal line
    marks equal times. Values above one favour the quantum solver.
    Each labelled crossing gives the number of interior points per
    axis, $m_\star$. The quantum model assumes $2.5\,\mu\mathrm{s}$
    per arithmetic Toffoli.}
    \label{fig:qw-crossover-3d-detail}
\end{figure*}

Figure~\ref{fig:qw-crossover-3d-detail} shows the crossings from
\cref{fig:qw-crossover} in more detail and adds a third curve for
the walk that omits the inactive source reflection during each
adiabatic step. Both walks use the original filter. We plot
$t_{\mathrm C}/t_{\mathrm Q}$ for the whole-cube average at
absolute error $10^{-5}$, so a ratio of one marks equal projected
times. The quantum projections use the $16^3$ results, a known
conversion norm, and $c=10$ amplitude-estimation control qubits
($M=2^c=1024$). The classical timings are measured on the $8^3$
grid.

The choice of classical solver has the larger effect on the
projected crossover. For the original walk, the crossing occurs
at $m\simeq750$ against CGLS, $9{,}077$ against SSOR-PCG, and
$20{,}191$ against direct CG. Omitting the inactive adiabatic
reflection shifts these crossings to $735$, $8{,}818$, and
$19{,}617$, respectively. Low--Su crosses the same three
classical solvers at $m\simeq643$, $7{,}200$, and $16{,}034$
interior points per axis, respectively.

\section{Proofs for the signed Poisson observable}
\label{app:signed-poisson-proofs}

\subsection{Hadamard-test readout}
\label{app:hadamard-test}

We use a Hadamard test to estimate the real overlap between the successful solver component and the normalized weight state
$\ket{w_m}$. Let $V_w$ be a reference preparation circuit on the
same registers as $U_{\mathrm{sol}}$, and write
\begin{align}
\ket{r_m}_{fg}
&= V_w\ket{0}_{fg}
= \ket{0^a}_f\otimes\ket{w_m}_g\nonumber\\    
\ket{s_m}_{fg}&=U_{\mathrm{sol}}\ket{0}_{fg}.
\end{align}
Both $\ket{r_m}_{fg}$ and $\ket{s_m}_{fg}$ are normalized.
The circuit uses the control qubit $c$ to select between the two preparations.

The open control applies $V_w$ when $c=0$, and the filled
control applies $U_{\mathrm{sol}}$ when $c=1$. Immediately before
the second Hadamard, the joint state is
\begin{equation}
\frac{\ket{0}_c\ket{r_m}_{fg}
          +\ket{1}_c\ket{s_m}_{fg}}{\sqrt{2}}.
\end{equation}
The second Hadamard transforms this state into
\begin{equation}
\frac{1}{2}
\left[\ket{0}_c\bigl(\ket{r_m}_{fg}+\ket{s_m}_{fg}\bigr) +\ket{1}_c\bigl(\ket{r_m}_{fg}-\ket{s_m}_{fg}\bigr) \right].
\end{equation}
Taking the squared norm of the component with $c=0$ gives
\begin{equation}
p_0=\frac{1+\operatorname{Re}\left(\langle r_m| s_m\rangle\right)}{2}.    
\end{equation}

The two unit contributions come from the norms of the full prepared states. In the interference term, the reference
flag pattern selects the successful solver component:
\begin{align}
\langle r_m | s_m\rangle  &= (\bra{0^a}_f \otimes\bra{w_m}_g) U_{\mathrm{sol}}\ket{0}_{fg} \nonumber\\
&= \langle w_m |\tilde\phi_m\rangle.
\end{align}
Thus the control measurement determines the signed overlap through the probability $p_0$
\begin{equation}
\operatorname{Re}(\langle w_m|\tilde\phi_m\rangle)
= 2p_0-1.
\end{equation}
Hence, when the successful component $|\tilde\phi_m\rangle=\sqrt{p_{\mathrm{succ}}}\ket{\tilde u_m}$ has norm $\sqrt{p_{\mathrm{succ}}}$, the probability $p_0$ determines $\tilde{J}_m$ in \cref{eq:aproxJ_m1} through
\begin{equation}
\label{eq:Jtilde2}
\tilde{J}_m = \frac{\|\mathbf w_m\|_2\,\|\mathbf u_m\|_2}{\sqrt{p_{\mathrm{succ}}}}(2p_0-1).
\end{equation}

\subsection{Proof of \cref{theo:error_query}}
\label{app:proo_poisson_theorem}

\begin{proof}
Let $\mathbf u_m$ solve the rescaled system
$\hat{\mathcal L}_d\mathbf u_m=\hat{\mathbf g}_m$, and write
$J_m=\mathbf w^{\mathsf T}\mathbf u_m$. The ideal successful
component is $\ket{\phi_m}=s_m\ket{u_m}$, where
$s_m>0$ is the known success amplitude. From \cref{eq:um_wm}, we have
\begin{equation}
J_m=C_m\operatorname{Re}(\langle w_m|\phi_m\rangle),
\qquad C_m=\frac{\|\mathbf w\|_2\|\mathbf u_m\|_2}{s_m}.
    \label{eq:app-poisson-conversion}
\end{equation}

\paragraph{Observable error.}
For the approximate solver, the Hadamard test gives
$2p_0-1=\operatorname{Re}(\langle w_m|\tilde\phi_m\rangle)$.
Subtracting \cref{eq:app-poisson-conversion} from the estimate
$Q_m^{(J)}=\widehat C_m(2\hat p_0-1)$ gives the exact decomposition
\begin{align}
Q_m^{(J)}-J_m
={}& C_m\operatorname{Re}\!\left(
\langle w_m|\tilde\phi_m\rangle
-\langle w_m|\phi_m\rangle\right)
        \nonumber\\
       &+2C_m(\hat p_0-p_0)+(\widehat C_m-C_m)(2\hat p_0-1).
\end{align}
Because $\ket{w_m}$ is normalized, Cauchy--Schwarz bounds the
absolute value of the first term by
$C_m\||\tilde\phi_m\rangle-\ket{\phi_m}\|_2\leq C_m\delta_m$.
The triangle inequality then yields
\begin{equation}
    |Q_m^{(J)}-J_m|
    \leq C_m\delta_m
       +2C_m|\hat p_0-p_0|
       +|\widehat C_m-C_m|\,|2\hat p_0-1|.
\end{equation}
If the two successful components have the same norm $s_m$, their
normalized state error is
$e_{\mathrm{sol},m}
=\||\tilde\phi_m\rangle-\ket{\phi_m}\|_2/s_m$, \cref{eq:eps_sol}, with $s_m=\sqrt{p_{\mathrm{succ}}}$.
In this case the solver contribution is bounded by
$\|\mathbf w\|_2\|\mathbf u_m\|_2\,e_{\mathrm{sol},m}$.

\paragraph{Recovery of the solution norm.}
To recover the solution norm we use the known eigenvalues of the Laplacian. When the spectrum is not known, one can instead use the norm-estimation procedure of Ref.~\cite{dalzell2024shortcut}, whose cost scales linearly with the condition number.  Let $\lambda_{\mathbf k}$ be the eigenvalues of the rescaled
matrix $\hat{\mathcal L}_d$, and set
$\sigma_{\min}=\min_{\mathbf k}|\lambda_{\mathbf k}|$.
Applying the tensor-product discrete sine transform to the
normalized source $|\hat g_m\rangle$ gives amplitudes
$c_{\mathbf k}$ in the sine basis. Since
$\mathbf u_m=\hat{\mathcal L}_d^{-1}\hat{\mathbf g}_m$,
\begin{equation}
    \|\mathbf u_m\|_2^2
    =\|\hat{\mathbf g}_m\|_2^2
      \sum_{\mathbf k}\frac{|c_{\mathbf k}|^2}{|\lambda_{\mathbf k}|^2}.
\end{equation}
We rotate a flag qubit so that its zero-state amplitude on mode
$\mathbf k$ is $\sigma_{\min}/|\lambda_{\mathbf k}|$. Summing over
the orthogonal mode states gives the flag probability
\begin{equation}
    p_{\mathrm{inv}}
    =\sum_{\mathbf k}|c_{\mathbf k}|^2
       \frac{\sigma_{\min}^2}{|\lambda_{\mathbf k}|^2}
    =\frac{\sigma_{\min}^2\|\mathbf u_m\|_2^2}
           {\|\hat{\mathbf g}_m}\|_2^2.
\end{equation}
Thus, with
$\mathcal D_m=\|\mathbf w\|_2\|\hat{\mathbf g}_m\|_2/\sigma_{\min}$,
the conversion factor satisfies
\begin{equation}
    C_m=\frac{\mathcal D_m}{s_m}\sqrt{p_{\mathrm{inv}}}
    \leq\frac{\mathcal D_m}{s_m}.
    \label{eq:app-poisson-conversion-bound}
\end{equation}
The absolute eigenvalues suffice here because this circuit estimates
a norm. The sign of $J_m$ is obtained from the Hadamard test.

\paragraph{Query complexity.}
For a target fixed-grid error $0<\varepsilon_{J,m}<\mathcal D_m$,
choose
\begin{equation}
    \eta=\frac{s_m\varepsilon_{J,m}}{3\mathcal D_m}.
\end{equation}
Run the solver at tolerance $\delta_m=\eta$, estimate $p_0$ to
additive error $\eta/2$, and estimate
$a_{\mathrm{inv}}=\sqrt{p_{\mathrm{inv}}}$ to additive error $\eta$.
Set $\widehat C_m=(\mathcal D_m/s_m)\hat a_{\mathrm{inv}}$.
By \cref{eq:app-poisson-conversion-bound} and $|2\hat p_0-1|\leq1$,
each of the three observable-error contributions is at most
$(\mathcal D_m/s_m)\eta=\varepsilon_{J,m}/3$.

At constant confidence, amplitude estimation uses $\mathcal O(1/\eta)$
calls to each estimation circuit and its inverse. For the norm
estimate, this follows by writing
$a_{\mathrm{inv}}=\sin\theta_{\mathrm{inv}}$: an additive error
$\eta$ in the amplitude angle gives an error at most $\eta$ in its
sine. Choosing failure probability at most $1/6$ for each estimate
gives joint success probability at least $2/3$.

Each coherent Hadamard-test call uses a constant number of solver
calls. By hypothesis, the solver cost at tolerance $\eta$ is
$\mathcal O(\kappa_m\log(1+1/\eta))$. Since $s_m=\Theta(1)$,
the total solver-oracle query count is
\begin{equation}
\label{eq:main_theo1}
    \mathcal O\!\left(
       \kappa_m\frac{\mathcal D_m}{\varepsilon_{J,m}}
       \log\!\left(1+\frac{\mathcal D_m}{\varepsilon_{J,m}}\right)
    \right).
\end{equation}
The norm-recovery circuit acts directly on the source state and
uses the known Poisson eigenvalues. Its cost is therefore an
additional $\mathcal O(\mathcal D_m/\varepsilon_{J,m})$ calls
to that circuit and its inverse.
\end{proof}

\subsection{Proof of \cref{cor:fix_reg_d}}
\label{app:proof-poisson-regional-average}

\begin{proof}
Fix $d\geq1$, let $h=1/(m+1)$, and write $N=m^d$. The physical
system $\mathcal L_d\mathbf u_m=\mathbf g_m$ and the rescaled
system used by the solver are related by
\begin{equation}
    \hat{\mathcal L}_d=-\frac{h^2}{4d}\mathcal L_d,
    \qquad
    \hat{\mathbf g}_m =-\frac{h^2}{4d}\mathbf g_m.
\end{equation}
Because $\mathcal L_d$ is positive definite, the common scaling
cancels in the observable bound:
\begin{equation}
    \mathcal D_m
    =\frac{\|\mathbf w\|_2\| \hat{\mathbf g}_m}\|_2
           {\sigma_{\min}(\hat{\mathcal L}_d)}
    =\frac{\|\mathbf w\|_2\|\mathbf g_m\|_2}
           {\lambda_{\min}(\mathcal L_d)}.
    \label{eq:app-poisson-scale-cancellation}
\end{equation}

To evaluate the denominator, set $\theta_m=\pi/(2(m+1))$.
The tensor-product sine mode indexed by
$\mathbf k\in\{1,\ldots,m\}^d$ has eigenvalue
\begin{equation}
    \lambda_{\mathbf k}(\mathcal L_d)
    =\frac{4}{h^2}\sum_{\ell=1}^{d}\sin^2(k_\ell\theta_m).
\end{equation}
Taking $k_\ell=1$ in every coordinate gives the smallest eigenvalue,
and taking $k_\ell=m$ gives the largest. Hence
\begin{equation}
 \lambda_{\min}(\mathcal L_d)
       =\frac{4d}{h^2}\sin^2\theta_m \longrightarrow d\pi^2,   
\end{equation}
and
\begin{equation}
\lambda_{\max}(\mathcal L_d) =\frac{4d}{h^2}\cos^2\theta_m.   
\end{equation}
Uniform rescaling preserves the matrix condition number, so
\begin{equation}
    \kappa_m=\kappa_2(\hat{\mathcal L}_d)
    =\cot^2\theta_m
    =\Theta(m^2)
    =\Theta(N^{2/d}).
\end{equation}

For a uniform average over $N_{\mathrm{reg}}$ grid points,
$\|\mathbf w\|_2=1/\sqrt{N_{\mathrm{reg}}}$. Substitution into
\cref{eq:app-poisson-scale-cancellation} gives
\begin{equation}
    \mathcal D_m
    =\frac{1}{\lambda_{\min}(\mathcal L_d)}
      \sqrt{\frac{N}{N_{\mathrm{reg}}}}\,
      \frac{\|\mathbf g_m\|_2}{\sqrt N}.
\end{equation}
The first factor is bounded for fixed $d$, the second is bounded
because $N_{\mathrm{reg}}=\Theta(N)$, and the third is the sampled
RMS magnitude of the physical source, which is bounded by assumption.
Therefore $\mathcal D_m=\mathcal O(1)$.

Substituting $\mathcal D_m=\mathcal O(1)$ and
$\kappa_m=\Theta(N^{2/d})$ into \cref{eq:main_theo1}
gives
\begin{equation}
    \mathcal O\!\left(
       \frac{N^{2/d}}{\varepsilon_{J,m}}
       \log\!\left(1+\frac{1}{\varepsilon_{J,m}}\right)
    \right)
\end{equation}
solver-oracle queries and $\mathcal O(1/\varepsilon_{J,m})$
additional spectral norm-recovery calls.
\end{proof}

\section{Classical validation of local box preconditioning}
\label{app:classical-validation}

\subsection{Conditioning and agreement of the solutions}
\label{sec:classical-box-validation}

We consider the two-dimensional Poisson equation $-\nabla^2 u=g$ on the unit square, with homogeneous Dirichlet boundary conditions. We use $m=8,16,32$ interior grid
points per axis, giving $N=m^2$ unknowns. On each grid, we compare the original system $\mathcal{L} \mathbf{u}_m =\mathbf{g}_m$ with
the left-preconditioned system
$P_R\mathbf{u}_m=M_R^{\mathsf T}\mathbf{g}_m$, where $P_R=M_R^{\mathsf T}\mathcal{L}$ and
$R\in\{2,3\}$. We compute the singular values of each matrix
and solve both systems by classical direct methods. We test how much the boxes improve conditioning and check that the direct solves reproduce the same discrete solution.

\paragraph{Conditioning of the discrete system.}
We use the spectral condition number $\kappa_2$ defined in
\cref{eq:cond_lap}. Since left preconditioning can produce a
nonsymmetric matrix $P_R$ even for the symmetric Poisson matrix,
we compute $\kappa_2(P_R)$ as the ratio of its largest to its
smallest singular value. This ratio depends only on the matrix
and is independent of the source.

A radius-three box reduces the Poisson condition number from
$32.16$ to $1.67$ on the $8\times8$ grid, from $116.46$ to $4.80$
on the $16\times16$ grid, and from $440.69$ to $17.53$ on the
$32\times32$ grid. The reduction reaches a factor of $25.1$ on
the finest grid, although $\kappa_2(P_R)$ still increases as the
grid is refined at fixed radius.

We also test the local box preconditioner when advection acts in both coordinate directions. With $\boldsymbol{\beta}=(b,b)$, the equation becomes
\begin{equation}
    -\nabla^2 u
    + b\bigl(\partial_{x_1}u+\partial_{x_2}u\bigr)
    + \alpha u = g ,
\end{equation}
with the same homogeneous Dirichlet boundary conditions. Here $b$ is the drift coefficient in each direction and $\alpha$ is the reaction coefficient. Table~\ref{tab:classical-box-cdr} compares
the condition numbers of the original matrix and its
preconditioned forms for $R=2$ and $R=3$. The rows with
$\alpha=b=0$ recover the Poisson results. On the $32\times32$ grid with $\alpha=4$ and $b=8$, the
radius-three box reduces the condition number from $265.06$ to $11.70$, a factor of $22.65$. Further details of the classical validation, including how the condition number varies with grid size and box radius, are given below.

\begin{table}[t]
    \centering
    \small
    \caption{Spectral condition numbers for the two-dimensional
    Dirichlet problem with $m$ interior points per axis, reaction
    coefficient $\alpha$, and drift vector $\boldsymbol{\beta}=(b,b)$.
    Each row compares the original matrix
    $A=\mathcal{L}_{\alpha,\boldsymbol{\beta}}$ with the
    left-preconditioned matrix $P_R=M_R^{\mathsf T}A$ for
    $R=2$ and $R=3$. The condition number
    $\kappa_2=\sigma_{\max}/\sigma_{\min}$ is independent of
    the source and the observable.}
    \label{tab:classical-box-cdr}
    \begin{tabular}{@{}r|r|r|r|r|r@{}}
        $m$ & $\alpha$ & $b$
            & $\kappa_2(A)$ & $\kappa_2(P_2)$ & $\kappa_2(P_3)$ \\
        \hline
         8 & 0 & 0 &  32.16 &  2.59 &  1.67 \\
         8 & 4 & 0 &  26.87 &  2.29 &  1.52 \\
         8 & 0 & 8 &  22.14 &  3.61 &  3.51 \\
         8 & 4 & 8 &  19.89 &  3.24 &  3.11 \\[2pt]
        16 & 0 & 0 & 116.46 &  8.50 &  4.80 \\
        16 & 4 & 0 &  96.96 &  7.19 &  4.11 \\
        16 & 0 & 8 &  78.56 &  7.09 &  4.95 \\
        16 & 4 & 8 &  70.48 &  6.40 &  4.47 \\[2pt]
        32 & 0 & 0 & 440.69 & 31.70 & 17.53 \\
        32 & 4 & 0 & 366.56 & 26.47 & 14.69 \\
        32 & 0 & 8 & 295.58 & 22.40 & 12.99 \\
        32 & 4 & 8 & 265.06 & 20.14 & 11.70 \\
    \end{tabular}
\end{table}

\subsection{Effect of drift and agreement of the solutions}

\begin{figure}[t]
    \centering
    \includegraphics[width=\linewidth]{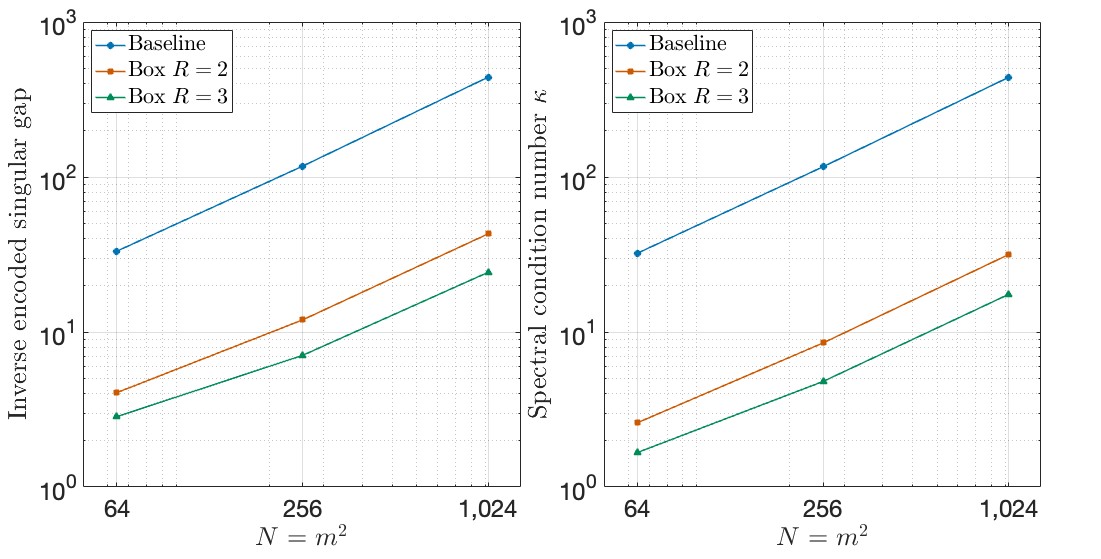}
    \caption{Conditioning of the two-dimensional Dirichlet Poisson
    matrix before and after local box preconditioning with radii
    $R=2$ and $R=3$. The left panel shows the inverse encoded
    singular gap, $\alpha_R/\sigma_{\min}(P_R)$, where $\alpha_R$
    is the shift-decomposition normalization. The right panel shows
    the spectral condition number,
    $\kappa_2(P_R)=\sigma_{\max}(P_R)/\sigma_{\min}(P_R)$.
    The horizontal axis gives the number of interior unknowns,
    $N=m^2$, for $m=8,16,32$.}
    \label{fig:classical-box-validation}
\end{figure}

\paragraph{Effect of drift on the local solves.}
With nonzero drift, $A$ is nonsymmetric. When the local
boxes are built from $A$, the residual estimate in
\cref{app:local-box-condition-proof} bounds $\kappa_2(AM_R)$. To apply that estimate to the left-preconditioned matrix $P_R=M_R^{\mathsf T}A$, we use
\begin{equation}
    P_R=(AM_R)^{\mathsf T}A^{-\mathsf T}A,
    \qquad
    \kappa_2(P_R)
    \leq \kappa_2(AM_R)\,\kappa_2(A^{-\mathsf T}A).
\end{equation}
The second factor is bounded independently of $m$ under the hypotheses of \cref{thm:local-box-condition-number}. It appears
even when each box covers the full grid: at $R=m-1$, the local
solves give $M_R=A^{-1}$ and hence $P_R=A^{-\mathsf T}A$.

Alternatively, we can build the boxes from $A^{\mathsf T}$.
Let $\widetilde M_R$ contain the zero extensions of the solutions
of $A_j^{\mathsf T}z_j=E_je_j$. The left-preconditioned matrix
then satisfies
$\widetilde M_R^{\mathsf T}A=(A^{\mathsf T}\widetilde M_R)^{\mathsf T}$,
so the residual estimate applies directly. On the $8\times8$ grid
with $R=3$, $\alpha=0$, and drift $\boldsymbol{\beta}=(8,8)$,
the condition number is $3.51$ for boxes built from $A$ and $1.92$
for boxes built from $A^{\mathsf T}$. At $R=m-1$, the latter
construction gives $\widetilde M_R=A^{-\mathsf T}$ and
$\widetilde M_R^{\mathsf T}A=I$ exactly. For the symmetric Poisson
matrix, the two constructions coincide and give a condition number
of $1.67$ on the same grid at $R=3$.

\paragraph{Agreement of the solutions and their regional averages.}
For each $m\in\{8,16,32\}$ and each of the three sources, we solve
the original Poisson system and the left-preconditioned systems
with $R=2,3$ by classical direct methods. Let
$\mathbf u_m^{\mathrm{dir}}$ and $\mathbf u_{m,R}^{\mathrm{dir}}$
denote the corresponding original and preconditioned solutions.
For this validation, we give equal weight to every interior grid
point in the upper-right quadrant. With
$\mathcal R_m=\{j:x_j>1/2,\ y_j>1/2\}$, the signed mean is
\begin{equation}
    J_{\mathcal R_m}(\mathbf v)
    =\frac{1}{|\mathcal R_m|}\sum_{j\in\mathcal R_m}v_j .
\end{equation}

For each grid and source, we report the largest absolute change
in the mean and the largest relative change in the solution over
the two radii,
\begin{align}
    E_J
    &=\max_{R\in\{2,3\}}
      \left|J_{\mathcal R_m}(\mathbf u_{m,R}^{\mathrm{dir}})
           -J_{\mathcal R_m}(\mathbf u_m^{\mathrm{dir}})\right|,
    \\
    E_u
    &=\max_{R\in\{2,3\}}
      \frac{\|\mathbf u_{m,R}^{\mathrm{dir}}
             -\mathbf u_m^{\mathrm{dir}}\|_2}
           {\|\mathbf u_m^{\mathrm{dir}}\|_2}.
\end{align}
On the $32\times32$ grid, for example, the sign-changing sine
source gives a mean of $-0.00874334$, and both preconditioned
solves reproduce it within $3.82\times10^{-17}$.
Across all cases in \cref{tab:classical-box-regional-average},
the largest values are $E_J=2.50\times10^{-16}$ and $E_u=6.35\times10^{-15}$. Both occur for constant forcing on
the $32\times32$ grid. The observed differences are consistent with roundoff.

\begin{table}[t]
    \centering
    \small
    \setlength{\tabcolsep}{3pt}
    \caption{Agreement of the original and left-preconditioned
    Poisson solutions on $m\times m$ interior grids. The third
    column gives the signed upper-right-quadrant mean from the
    original solve. Over the two radii $R=2,3$, $E_J$ is the
    largest absolute change in the mean and $E_u$ is the largest
    relative two-norm change in the solution. Both are computed
    before rounding.}
    \label{tab:classical-box-regional-average}
    \begin{tabular}{@{}r l r r r@{}}
        \hline
        $m$ & Source
            & $J_{\mathcal R_m}(\mathbf u_m^{\mathrm{dir}})$
            & $E_J$ & $E_u$ \\
        \hline
         8 & Constant & $ 0.04274657$ & $6.94\times10^{-18}$ & $3.36\times10^{-16}$ \\
         8 & Gaussian & $ 0.00303272$ & $4.34\times10^{-19}$ & $3.33\times10^{-16}$ \\
         8 & Sine     & $-0.01054222$ & $0$                  & $3.96\times10^{-16}$ \\
        \hline
        16 & Constant & $ 0.03923258$ & $4.86\times10^{-17}$ & $1.55\times10^{-15}$ \\
        16 & Gaussian & $ 0.00275432$ & $4.77\times10^{-18}$ & $1.55\times10^{-15}$ \\
        16 & Sine     & $-0.00930842$ & $6.94\times10^{-18}$ & $9.36\times10^{-16}$ \\
        \hline
        32 & Constant & $ 0.03726384$ & $2.50\times10^{-16}$ & $6.35\times10^{-15}$ \\
        32 & Gaussian & $ 0.00260800$ & $2.17\times10^{-17}$ & $5.32\times10^{-15}$ \\
        32 & Sine     & $-0.00874334$ & $3.82\times10^{-17}$ & $3.11\times10^{-15}$ \\
        \hline
    \end{tabular}
\end{table}

%%%%%%%%%%%%%%%%%%%%%%%%%%%%%%%%%%%%
\section{Relation to existing preconditioners}
\label{app:related-preconditioners}

The local box preconditioner belongs to the family of sparse approximate
inverses (SPAI)~\cite{GroteHuckle1997,Benzi2002}, in which each column of $M\approx A^{-1}$ is computed independently on a prescribed sparsity pattern.
Standard SPAI chooses column $j$ by minimizing $\|A M e_j - e_j\|_2$ in least squares over all rows. We instead impose the equations $AMe_j=e_j$ exactly on
the box $\mathcal B_j$, which amounts to solving a local Dirichlet problem and taking its
discrete Green's function. Column $j$ of $I-AM_R$ therefore vanishes on its own box $\mathcal B_j$. For Poisson, the stencil determines the possible nonzero locations, and the local solves supply their coefficients (\cref{sec:box-block-encoding}).

A one-level additive Schwarz method solves for a correction on
each overlapping subdomain using the current residual, then adds
the local corrections. For the Poisson problem, if the overlap
width is a fixed fraction of the subdomain diameter $H$, the
classical condition-number bound scales as
$H^{-2}$~\cite{ToselliWidlund2005}. Our construction uses a local
solve differently: a unit source at each grid point defines one
column of $M_R$. Writing $H=(R+1)h$ for the physical length scale
of a box, our theorem gives the same dependence on $H$ for the
singular-value condition number of the left-preconditioned matrix,
$\kappa_2(M_R^{\mathsf T}A)\leq C H^{-2}$.

Each local solve is exact inside its box. We bound the residual
at each exterior point by the probability that a nearest-neighbour
random walk first leaves the box at that point. This gives explicit
constants even when drift makes the matrix nonsymmetric or the
physical boundary clips a box. At fixed $R$, the bound still grows
as $m^2$. Whether a coarse-grid correction can remove this dependence
remains open for our construction.

For a quantum solver, the cost of applying the preconditioner can
offset the saving from improved conditioning. In an electromagnetic
scattering application, Clader, Jacobs, and Sprouse used a sparse
approximate inverse $M$ with the HHL solver. Their method requires the entries
of $MA$ to be efficiently computable and the product to remain
sparse~\cite{clader13}. Shao and Xiang proposed a
circulant preconditioner $C$ for dense systems, but their cost
depends on the conditioning of both $C$ and $C^{-1}A$, as well as
on $\|A\|_F$~\cite{ShaoXiang2018}. Tong \emph{et al.} applied
preconditioning to Green's-function calculations by exploiting a
part of the operator whose inverse has an efficient block
encoding~\cite{Tong2021}. For our Poisson benchmark, we therefore
cost both the circuit for $M_R^{\mathsf T}A$ and the preparation
of the transformed source $M_R^{\mathsf T}\mathbf g_m$.

\section{Proof of \cref{thm:local-box-condition-number}}
\label{app:local-box-condition-proof}

\begin{proof}
Write $A=\mathcal L_{\alpha,\boldsymbol{\beta}}$, $h=(m+1)^{-1}$,
$r=R+1$, and $\Omega_m=\{1,\ldots,m\}^d$. Grid functions are
extended by zero outside $\Omega_m$. For each $j\in\Omega_m$, let
\begin{equation}
\mathcal B_j
    =\{i\in\Omega_m:\|i-j\|_\infty<r\}.    
\end{equation}
Column $j$ of $M_R$ is the zero extension of the solution of
$A_{\mathcal B_j}z_j=e_{j,\mathcal B_j}$, where
$e_{j,\mathcal B_j}$ is the restriction of the coordinate vector
$e_j$ to $\mathcal B_j$. All condition numbers below are ratios
of the largest to the smallest singular value.

\medskip\noindent\textit{Condition number of the original matrix.}
Let $L$ be the $h^2$-scaled Dirichlet matrix for $-\nabla^2$. Then
\begin{equation}
A=L+hD_{\boldsymbol{\beta}}+\alpha h^2I,
\qquad
D_{\boldsymbol{\beta}}=\sum_{\ell=1}^d\beta_\ell D_\ell,    
\end{equation}
where $(D_\ell v)_i=(v_{i+e_\ell}-v_{i-e_\ell})/2$. Each $D_\ell$ is skew-symmetric. Moreover, each centred difference
is the average of two adjacent first differences. Summing their
squares over the grid gives
$\sum_{\ell=1}^d\|D_\ell v\|_2^2\leq v^{\mathsf T}Lv$.
Hence, by Cauchy--Schwarz,
\begin{equation}
    \|D_{\boldsymbol{\beta}}v\|_2
    \leq \|\boldsymbol{\beta}\|_2
          (v^{\mathsf T}Lv)^{1/2}.
    \label{eq:box-vector-drift-energy}
\end{equation}

The smallest eigenvalue of $L$ satisfies
\begin{equation}
 4dh^2\leq \lambda_1\coloneqq4d\sin^2(\pi h/2) \leq d\pi^2h^2.    
\end{equation}
Since $\alpha\geq0$ and $D_{\boldsymbol{\beta}}$ is skew-symmetric,
$v^{\mathsf T}Av\geq\lambda_1\|v\|_2^2$. This gives
$\sigma_{\min}(A)\geq\lambda_1$. For the reverse bound, choose a
unit first sine mode $v_1$ of $L$. By
\eqref{eq:box-vector-drift-energy},
\begin{equation}
\|Av_1\|_2 \leq \lambda_1+\alpha h^2
+h\|\boldsymbol{\beta}\|_2\sqrt{\lambda_1}
    =O(h^2).    
\end{equation}
Thus $\sigma_{\min}(A)=\Theta(h^2)$. The absolute row and column
sums of the stencil are bounded independently of $m$, while a
diagonal entry gives $\|A\|_2\geq 2d+\alpha h^2$. It follows that
\begin{equation}
\kappa_2(A)=\Theta(h^{-2})=\Theta((m+1)^2).   \end{equation}
\medskip\noindent\textit{Residual of a local solve.}
Set $H=I-AM_R$. Fix $j\in\Omega_m$ and write $B=\mathcal B_j$.
The local equation gives $H_{ij}=0$ for $i\in B$. For $i\notin B$,
the residual is $H_{ij}=-A_{iB}z_j$. We bound these entries using
a classical nearest-neighbour random walk on $\mathbb Z^d$.
With columns indexing departure sites, its transition probabilities
are
\begin{equation}
 W_{j\pm e_\ell,j}
    =\frac{1\pm h\beta_\ell/2}{2d},
    \qquad \ell=1,\ldots,d.  \end{equation}
The mesh condition makes these probabilities positive, and their sum over the $2d$ neighbours is one.

Set $s=2d/(2d+\alpha h^2)\leq1$. Restricting the stencil to $B$
gives
\begin{equation}
A_B=(2d+\alpha h^2)(I-sW_{BB}).    
\end{equation}
From every site in the finite box $B$, the walk has a positive probability of exiting within a bounded number of steps. Thus
$W_{BB}$ has spectral radius less than one, including when $\alpha=0$ and $s=1$. Expanding the inverse and using
$-A_{iB}=2dW_{iB}$ gives
\begin{equation}
  H_{ij}
    =\sum_{k=0}^{\infty}
       s^{k+1}W_{iB}W_{BB}^{\,k}e_{j,B},
    \qquad i\in\Omega_m\setminus B.    
\end{equation}
The $k$th term is the weight of paths that start at $j$, take
$k$ steps inside $B$, and exit at $i$ on the next step.

Let $\mathcal C_r=\{z\in\mathbb Z^d:\|z\|_\infty<r\}$, and let
$Z$ be the first exit site from $\mathcal C_r$ for the walk started
at the origin, with no reaction. Define
\begin{equation}
K_{ij}=\Pr(Z=i-j),\qquad i,j\in\Omega_m.    
\end{equation}
Since $B=(j+\mathcal C_r)\cap\Omega_m$, every path contributing to $H_{ij}$ stays in $j+\mathcal C_r$ until its final step.
If that step lands at $i\in\Omega_m\setminus B$, it also exits
$j+\mathcal C_r$. Its reaction weight $s^{k+1}$ is at most one.
Consequently, $0\leq H\leq K$ entrywise, including for boxes
clipped by the physical boundary. Each row sum and each column
sum of $K$ is at most one, since each sums a subset of the
probabilities of $Z$. Therefore,
\begin{equation}
 \|H\|_2\leq\sqrt{\|H\|_1\|H\|_\infty}\leq1,
    \qquad
    \|AM_R\|_2=\|I-H\|_2\leq2.    
\end{equation}
   \medskip\noindent\textit{Inverse bound from the exit time.}
Consider the process $Y_0=x\in\Omega_m$ and
$Y_{k+1}=Y_k+Z_{k+1}$, where the $Z_k$ are independent copies
of $Z$. Each step of this process represents one exit from a box.
Let $\tau=\inf\{k\geq0:Y_k\notin\Omega_m\}$. Since $K$ retains
only jumps that land in $\Omega_m$,
\begin{equation}
\sum_{y\in\Omega_m}(K^k)_{yx}=\Pr_x(\tau>k).    
\end{equation}
Thus the $x$th column sum of $\sum_{k\geq0}K^k$ is $\mathbb E_x\tau$.

To bound this expectation, let $\mu=\mathbb EZ$. Choose a corner
$c\in\{0,m+1\}^d$ by setting $c_\ell=0$ if $\mu_\ell\geq0$ and
$c_\ell=m+1$ otherwise. Then $(y-c)\cdot\mu\geq0$ throughout
$\Omega_m$. Each exit displacement satisfies $\|Z\|_\infty=r$.
Therefore, for every $y\in\Omega_m$,

\begin{align}
    \mathbb E\|y+Z-c\|_2^2-\|y-c\|_2^2
    &=2(y-c)\cdot\mu+\mathbb E\|Z\|_2^2 \nonumber\\
    &\geq r^2.
\end{align}

Summing this conditional increment bound up to the bounded time
$\tau\wedge t=\min\{\tau,t\}$ gives
\begin{align}
    r^2\mathbb E_x[\tau\wedge t]
    &\leq \mathbb E_x\|Y_{\tau\wedge t}-c\|_2^2
          -\|x-c\|_2^2 \nonumber\\
    &\leq d(m+1+r)^2.
\end{align}

The last inequality holds because the exit jump changes each
coordinate by at most $r$. Letting $t\to\infty$ and applying
monotone convergence yields
\begin{equation}
\mathbb E_x\tau\leq B_r,
    \qquad
    B_r\coloneqq\frac{d(m+1+r)^2}{r^2}.    
\end{equation}
This bounds every column sum of $\sum_{k\geq0}K^k$. Applying the
same argument to the jump law $-Z$, whose restricted transition
matrix is $K^{\mathsf T}$, bounds every row sum by $B_r$ as well.

Since $0\leq H^k\leq K^k$ entrywise, the series $\sum_{k\geq0}H^k$ converges and its row and column sums are bounded by $B_r$.
In particular, $H^k\to0$, so the geometric sum identity gives
\begin{equation}
(AM_R)^{-1}=(I-H)^{-1}=\sum_{k=0}^{\infty}H^k.   \end{equation}

It follows that $\|(AM_R)^{-1}\|_2\leq B_r$ and hence
$\kappa_2(AM_R)\leq2B_r$.

\medskip\noindent\textit{Transfer to the left-preconditioned matrix.}
The matrix used by the solver is $P_R=M_R^{\mathsf T}A$. Write
\begin{equation}
 P_R=(AM_R)^{\mathsf T}F,
    \qquad F=A^{-\mathsf T}A.    
\end{equation}
For zero drift, $A$ is symmetric and $F=I$. For general constant
drift, we show that $\kappa_2(F)$ is bounded independently of $m$.
Let $u=A^{-1}f$. Coercivity and Cauchy--Schwarz give
\begin{equation}
u^{\mathsf T}Lu
    \leq u^{\mathsf T}f
    \leq \lambda_1^{-1/2}
          (u^{\mathsf T}Lu)^{1/2}\|f\|_2.    
\end{equation}
Combining this with \eqref{eq:box-vector-drift-energy} yields
\begin{equation}
 \|D_{\boldsymbol{\beta}}A^{-1}\|_2
    \leq \frac{\|\boldsymbol{\beta}\|_2}{\sqrt{\lambda_1}}.    
\end{equation}
The same estimate holds with $A^{-\mathsf T}$ in place of
$A^{-1}$ because $A$ and $A^{\mathsf T}$ have the same symmetric
part. Using $A-A^{\mathsf T}=2hD_{\boldsymbol{\beta}}$, we obtain
\begin{align}
    F^{\mathsf T}
    &=I-2hD_{\boldsymbol{\beta}}A^{-1}\nonumber\\
    (F^{-1})^{\mathsf T}
    &=I+2hD_{\boldsymbol{\beta}}A^{-\mathsf T}.
\end{align}
Since $\lambda_1\geq4dh^2$, both $\|F\|_2$ and $\|F^{-1}\|_2$
are at most $1+\|\boldsymbol{\beta}\|_2/\sqrt d$. Finally,
$r=R+1\leq m$ gives $m+1+r\leq2(m+1)$, so
\begin{align}
    \kappa_2(P_R)
    &\leq \kappa_2(AM_R)\,\kappa_2(F)\nonumber\\
    &\leq 8d
       \left(1+\frac{\|\boldsymbol{\beta}\|_2}{\sqrt d}\right)^2
       \left(\frac{m+1}{R+1}\right)^2.
\end{align}

Combining this estimate with
$\kappa_2(A)=\Theta((m+1)^2)$ proves
\begin{equation}
\frac{\kappa_2(A)}{\kappa_2(P_R)}
\geq c(R+1)^2,    
\end{equation}
for some $c>0$ independent of $m$ and $R$.
\end{proof}

%%%%%%%%%%%%%%%%%%%%%%%%%%%%%%%%%%%%%%%%%%%%%%%%%%%%%%%%%%%%%%%%%%%%%%%%

\section{Block encoding of the local-box preconditioned matrix}
\label{app:box-block-encoding}

\subsection{Which grid points does the oracle connect?}

The original two-dimensional Poisson stencil connects each interior grid point to itself and its four nearest neighbours, subject to the physical boundary. To see how preconditioning changes these connections, let $\mathbf{z}_j$ be column $j$ of $M_R$, i.e., $M_R \mathbf{e}_j= \mathbf{z}_j$, extended by zero outside the local box $\mathcal{B}_j$. Since $\hat{\mathcal{L}}_2$ is symmetric, row $j$ of $P_R$ is $(\hat{\mathcal L}_2\mathbf z_j)^{\mathsf T}$, i.e.,
\begin{align}
\text{row}_j(P_R) & = \mathbf{e}_j^{\mathsf T}P_R \nonumber\\
&= \mathbf{e}_j^{\mathsf T}M_R^{\mathsf T}\hat{\mathcal{L}}_2\nonumber\\
&= \mathbf{z}_j^{\mathsf T}\hat{\mathcal{L}}_2\nonumber\\
&= (\hat{\mathcal L}_2\mathbf z_j)^{\mathsf T}.
\end{align}
Since row $j$ of $P_R$ is
$(\hat{\mathcal L}_2\mathbf z_j)^{\mathsf T}$, the local equation gives a $1$ at the centre $j$ and zeros elsewhere inside the box i.e., $\hat{\mathcal L}_2[B,B]\,\mathbf z_j[B]=\mathbf e_j[B]$,  where $\hat{\mathcal L}_2[B,B] \in B \times B$ and $\mathbf e_j[B]$ has a $1$ at point $j$ and a $0$ at every other point in $B=\mathcal{B}_j$. We then set $\mathbf z_j=0$ outside $B$. Thus, 
\begin{equation}
(P_R)_{ji}
=\sum_{k\in B}(\hat{\mathcal L}_2)_{ik}(\mathbf z_j)_k
=\begin{cases}
1,&i=j,\\
0,&i\in B,\ i\ne j.
\end{cases}
\end{equation}
Now consider a grid point $i\notin B$. Since $k\in B$ implies $k\neq i$, only off-diagonal entries of $\hat{\mathcal L}_2$ enter the sum. Let $\mathcal N(i)$ denote the horizontal and vertical nearest neighbours of $i$ that lie on the grid. For the rescaled five-point Laplacian,
\begin{equation}
(\hat{\mathcal L}_2)_{ik}
=
\begin{cases}
1/8, & k\in\mathcal N(i),\\
0, & k\notin\mathcal N(i),
\end{cases}
\qquad k\neq i.    
\end{equation}
Hence the entry in row $j$ and column $i$ depends only on the neighbours of $i$ that lie inside the box:
\begin{equation}
(P_R)_{ji}
=\frac18\sum_{k\in B\cap\mathcal N(i)}(\mathbf z_j)_k,
\qquad i\notin B.    
\end{equation}
If $i$ lies one grid step directly outside a side of $B$, it has exactly one neighbour $k$ inside the box. For example, if $i$ lies immediately to the right of the box, $k$ is its left neighbour, and $(P_R)_{ji}=(\mathbf z_j)_k/8$. At a point diagonally beyond a corner, or more than one grid step from the box, $B\cap\mathcal N(i)=\varnothing$, so $(P_R)_{ji}=0$.

To count the possible nonzero entries, recall that the local equation gives a single nonzero entry inside $B$, namely $(P_R)_{jj}=1$. Along each side, a full box contains $R$ grid points on either side of the midpoint and the midpoint itself, for a total of $2R+1$. Each of these points has at most one exterior neighbour directly across that side. Counting the centre and the exterior neighbours along all four sides therefore gives at most
\begin{equation}
1+4(2R+1),    
\end{equation}
nonzero entries in row $j$ of $P_R$. Near the physical boundary, some exterior neighbours fall outside the grid of unknowns, so the row can contain fewer entries.
In $d$ dimensions, the same argument applied to the $2d$ faces of the
box gives at most
\begin{equation}
1+2d(2R+1)^{d-1}
\end{equation}
nonzero entries per row, that is, $151$ for $R=2$ and $295$ for $R=3$
when $d=3$. On the grids tested, these counts equal the number of distinct
displacements $|\mathcal D_R|$ used below ($21$ and $29$ in two dimensions). This symmetric-stencil count does not extend to operators
with drift, for which row $j$ of $P_R$ is
$(\mathcal L_{\alpha,\boldsymbol\beta}^{\mathsf T}\mathbf z_j)^{\mathsf T}$ and is generally dense inside the box.

\subsection{Linear-combination-of-unitaries block encoding of $P_R$}

For each displacement $\nu$, let 
\begin{equation}
a_\nu(x)=(P_R)_{x+\nu,x}    
\end{equation}
with $a_\nu(x)=0$ whenever $x+\nu\notin\Omega_m$. To apply the LCU method, we first express $P_R$ as a weighted sum of unitary operators. We have that the shift by $\nu$ is reversible when implemented modulo $m$ and position-dependent coefficient $a_\nu(x)$ can then be encoded as the average of two phases.

Let $S_\nu \ket{x} = \ket{x+\nu\bmod m}$ denote the modular shift, with addition performed in each coordinate register. For each active displacement $\nu \in \mathcal{D}_R$,
where $\mathcal D_R$ is the set of grid displacements that occur in
$P_R$, we define
\begin{equation}
\theta_\nu(x)=\arccos\!\left(\frac{a_\nu(x)}{\lambda_\nu}\right),
\end{equation}
where $\lambda_\nu=\max_{x\in\Omega_m}|a_\nu(x)|>0$. We, then, introduce two unitaries for this displacement, indexed by $s \in \{+1,-1\}$,
\begin{equation}
U_{\nu,s}\ket{x} = e^{is \theta_\nu(x)}S_\nu \ket{x}.
\end{equation}
Thus, each $U_{\nu,s}$ applies a diagonal phase followed by a shift. Averaging the two unitaries gives the required signed coefficient, since
\begin{equation}
\frac{U_{\nu,+1}+U_{\nu,-1}}{2}\ket{x}
=\cos\!\bigl(\theta_\nu(x)\bigr)S_\nu\ket{x}
=\frac{a_\nu(x)}{\lambda_\nu}S_\nu\ket{x}.
\end{equation}
This identity also enforces the boundary condition. If $x+\nu$ lies outside the grid, $\theta_\nu(x)=\pi/2$, then the two phases cancel at the wrapped destination. We therefore obtain the LCU decomposition
\begin{equation}
P_R = \sum_{\nu \in \mathcal{D}_R} \sum_{s = \pm 1} \frac{\lambda_\nu}{2} U_{\nu,s},\qquad \alpha_R = \sum_{\nu \in \mathcal{D}_R}\lambda_\nu,  
\end{equation}
where $\alpha_R$ is the sum of all LCU weights. Thus, to block-encoding $P_R$ via LCU we need the PREPARE and SELECT operators, which we introduce next.

\textbf{PREPARE.} Let $b_R=\lceil\log_2|\mathcal D_R|\rceil$. The preparation unitary acts on $b_R$ displacement qubits and one sign qubit and prepares
\begin{equation}
\mathrm{PREPARE}_R\lvert0^{b_R+1}\rangle
= \sum_{\nu\in\mathcal D_R}\sum_{s=\pm1}
\sqrt{\frac{\lambda_\nu}{2\alpha_R}}\,
\lvert\nu,s\rangle.
\end{equation}
Since the two signs have equal weight, the sign qubit is prepared with a Hadamard gate.

\textbf{SELECT.} Controlled on the displacement and sign register, we apply the corresponding unitary to the grid register 
\begin{equation}
\mathrm{SELECT}_R
=\sum_{\nu\in\mathcal D_R}\sum_{s=\pm1}
\lvert\nu,s\rangle\!\langle\nu,s\rvert\otimes U_{\nu,s},    
\end{equation}
with the identity acting on unused labels.

Thus, the complete block-encoding circuit is 
\begin{equation}
\mathcal U_R
=(\mathrm{PREPARE}_R^\dagger\otimes I)\,
  \mathrm{SELECT}_R\,
  (\mathrm{PREPARE}_R\otimes I).    
\end{equation}
Taking the matrix element between the all-zero auxiliary states gives
\begin{align}
(\langle0^{b_R+1}\rvert\otimes I)\,
\mathcal U_R\,
(\lvert0^{b_R+1}\rangle\otimes I)
&=
\sum_{\nu\in\mathcal D_R}\sum_{s=\pm1}
\frac{\lambda_\nu}{2\alpha_R}\,U_{\nu,s}\nonumber\\
&=\frac{P_R}{\alpha_R}.    
\end{align}
Thus, with exact phases, $\mathcal U_R$ is an $(\alpha_R,b_R+1,0)$-block encoding of $P_R$. The sign qubit serves as the coefficient flag in the rotation-based description.

Since $\alpha_R\geq\|P_R\|_2$, the spectral scale seen by a solver that
uses $\mathcal U_R$ is the inverse encoded gap $\alpha_R/\sigma_{\min}(P_R)$
rather than $\kappa_2(P_R)$. For the Poisson operator the off-centre
coefficients are exit probabilities of a random walk, so $\alpha_R=2$
exactly whenever $m\geq2R+2$, with no further dependence on $m$ or $R$ (\cref{app:box-cost}). For $m=8$ and
$R=3$ this gives $\alpha_R/\sigma_{\min}(P_R)=2.84$ in two dimensions and
$2.67$ in three, compared with $\kappa_2(P_3)=1.67$ and $1.46$. Because the coefficients of
the Poisson operator are constant, every box that does not touch the
boundary yields the same local solution. The coefficient $a_\nu(x)$
therefore depends on $x$ only through which faces of the box centred at
$x+\nu$ are clipped, and the phase oracle needs at most $(2R+1)^d|\mathcal D_R|$ distinct angles, independently of $m$.
\Cref{app:box-cost} turns this construction into a Toffoli count. One
query to $\mathcal U_R$ costs $551$ Toffolis for $d=2$, $m=16$, and $R=3$,
and $2543$ for $d=3$, $m=8$, and $R=3$, compared with $21$ for the Laplacian block encoding on the same grids.

\section{Toffoli cost of local box preconditioning}
\label{app:box-cost}

This appendix converts the query reductions of
\cref{sec:poisson-average-benchmark} into logical Toffoli counts. We cost
the block encoding $\mathcal U_R$ of $P_R/\alpha_R$, the preparation of the
transformed source $\mathbf g_R=M_R^{\mathsf T}\mathbf b$, and the
resulting walk step. We then compare the total cost per accepted state and
per average with that of the unpreconditioned walk. We use the conventions
of \cref{sec:spatial-toffoli}: we count arithmetic Toffolis, include both
computation and uncomputation, and take $m=2^q$. Rotations by computed
angles are applied by addition into a phase-gradient register, which is
prepared once and reused, so no rotation synthesis is needed per query. We
use $\mu=20$ bits for every rotation angle and $\mu_p=16$ bits for the
sampling weights. The resulting coefficient error,
$2\pi\cdot2^{-\mu}\approx6\times10^{-6}$ in the encoded matrix, is below the
state tolerances used in \cref{sec:poisson-average-benchmark}. All structural
claims below were checked numerically on the matrices of
\cref{tab:poisson-average-walk-localized}.

\subsection{Structure of the preconditioned matrix}

\paragraph{Displacements.}
For the Poisson operator, \cref{sec:box-block-encoding} shows that row $j$
of $P_R$ has a single nonzero entry inside the box, $(P_R)_{jj}=1$, and
nonzero entries only at grid points one step outside a face of the box.
The set of displacements is therefore
\begin{equation}
\mathcal D_R=\{\mathbf 0\}\cup
\bigl\{\pm(R+1)\mathbf e_\ell+\mathbf t:\ \ell\in[d],\
\mathbf t\perp\mathbf e_\ell,\ \|\mathbf t\|_\infty\leq R\bigr\},
\end{equation}
with $L\coloneqq |\mathcal D_R|=1+2d(2R+1)^{d-1}$. A label for
$\nu\in\mathcal D_R$ consists of a centre flag, the face axis $\ell$, the
face sign, and the $d-1$ transverse offsets, each stored in
$w=\lceil\log_2(2R+1)\rceil$ bits.

\paragraph{Normalization.}
Write $\hat{\mathcal L}_d=-\tfrac12(I-W)$, where
$W=(2d)^{-1}\sum_\ell(S_{\ell,+}+S_{\ell,-})$ is the transition matrix of the
simple random walk killed at the physical boundary. The local solve gives
$\mathbf z_j=-2(I-W_{\mathcal B_j})^{-1}\mathbf e_j$. For $i\notin\mathcal B_j$,
\cref{sec:box-block-encoding} then gives
\begin{equation}
(P_R)_{ji}=-\Pr\nolimits_j(\text{the walk first leaves }\mathcal B_j
\text{ at } i),
\end{equation}
where the walk starts at $j$. The off-centre coefficients are thus
exit probabilities. For a box that does not touch the boundary they sum to
one, and for a clipped box each of them is no larger than its unclipped
counterpart, by the path argument of
\cref{app:local-box-condition-proof}. Hence $\lambda_\nu$ equals the exit
distribution of the full box, $\sum_{\nu\neq0}\lambda_\nu=1$, and
\begin{equation}
\alpha_R=\lambda_{\mathbf 0}+\sum_{\nu\neq\mathbf 0}\lambda_\nu=2,
\end{equation}
whenever $m\geq2R+2$, so that for every face some full box has its exit points on that face inside the grid. The normalization of $\mathcal U_R$ does not grow
with $R$ or $m$, and the inverse encoded gap is $2/\sigma_{\min}(P_R)$.

\paragraph{Coefficient table.}
For a displacement $\nu$ from an input point $\mathbf x$ to a
valid output point $\mathbf j=\mathbf x+\nu$, the required
coefficient is $a_\nu(\mathbf x)=(P_R)_{\mathbf j,\mathbf x}$.
Since row $\mathbf j$ is constructed from the local solve centred
at $\mathbf j$, the coefficient is determined by the displacement
and by how the physical boundary clips that box.

We use zero-based coordinates, $0\leq j_k\leq m-1$. Reflection
about the midpoint of axis $k$ preserves the Dirichlet Poisson
stencil, so boxes near opposite boundaries can share a table entry.
If $j_k$ lies in the upper half of the grid, we reflect
$j_k\mapsto m-1-j_k$ and reverse the sign of $\nu_k$. The folded
coordinate and its clip code are
\begin{equation}
    j_k'=\min\{j_k,m-1-j_k\},
    \qquad c_k=\min\{j_k',R\}.
\end{equation}
On the tested grids, $m\geq 2R+1$, so a box can be clipped on at
most one side of each axis. If $c_k<R$, the box loses $R-c_k$
grid points along that axis. If $c_k=R$, it has its full width.

We index the table by the folded displacement and the $d$ clip
codes. With $L$ displacement labels and $R+1$ possible codes per
axis, the allocated table size is
\begin{equation}
    S=L(R+1)^d.
\end{equation}
At fixed $d$ and $R$, this size is independent of $m$. For $R=3$,
the table has $464$ entries in two dimensions and $18{,}880$ in
three. On the grids in \cref{tab:poisson-average-walk-localized},
we verified that the indexed coefficients agree with those of
the directly constructed $P_R$ before rounding the rotation angles.

For $m=2^q$, the most significant bit of $j_k$ indicates whether
to reflect the coordinate. CNOTs controlled by this bit complement
the remaining $q-1$ bits to give $j_k'$. This coordinate reflection
uses no Toffolis. The cost of transforming the displacement and
computing the table index is included in
\cref{tab:box-cost-breakdown}.

\subsection{Circuit for the preconditioned block encoding}

\paragraph{PREPARE.}
We use coherent alias sampling to select a displacement $\nu$ with
probability $\lambda_\nu/\alpha_R$, to the precision of the
$\mu_p$-bit sampling weights~\cite{babbush2018encoding}. Starting
from a uniform superposition over $L$ labels, the circuit reads an
alternative label and a threshold from QROM. A $\mu_p$-bit comparison
and a controlled swap select the displacement passed to SELECT.
A Hadamard gate prepares the two phase signs $s=\pm1$ with equal
weight. For PREPARE and its inverse together, our resource model
assigns
\begin{equation}
2\bigl(L+\mu_p+5\lceil\log_2 L\rceil\bigr),    
\end{equation}
arithmetic Toffolis. This estimate assumes that the selected label
provides the axis, direction, and transverse offsets used by SELECT.
Storing these fields in a wider unary-iteration QROM word adds
CNOTs. Any additional controlled swaps needed to select the fields
would also contribute to the Toffoli count.

\paragraph{SELECT.}
For a nonzero displacement $\nu$, SELECT routes the coordinate
normal to the chosen box face into the first coordinate register,
as in \cref{sec:spatial-toffoli}. Ripple-carry adders apply the
offset $\pm(R+1)$ along that axis and the transverse offsets
$\mathbf t$ along the remaining axes. The zero displacement leaves
the coordinates unchanged. The additions are performed modulo $m$,
with boundary flags recording whether any coordinate crosses the
lower or upper edge of the grid.

For a valid destination $\mathbf j=\mathbf x+\nu$, SELECT forms
the coefficient-table index from the folded displacement and the
clip codes of the box centred at $\mathbf j$. It reads the
$\mu$-bit angle $\theta_\nu(\mathbf x)$ using
QROAM~\cite{berry2019qubitization} and applies the phase
$e^{is\theta_\nu(\mathbf x)}$ by phase-gradient addition. For an
out-of-grid destination, the boundary flags select
$\theta_\nu(\mathbf x)=\pi/2$. Combining the two signs in
$\mathrm{PREPARE}^{\dagger}$ gives the coefficient
\begin{equation}
\frac{e^{i\theta_\nu(\mathbf x)}+e^{-i\theta_\nu(\mathbf x)}}{2}
    =\cos\theta_\nu(\mathbf x)
    =\frac{a_\nu(\mathbf x)}{\lambda_\nu},    
\end{equation}
which vanishes at a wrapped destination. After applying the phase,
SELECT uncomputes the lookup using measurement-based uncomputation,
clears the temporary registers, and restores the original axis
order while retaining the shifted coordinates.
\Cref{tab:box-cost-breakdown} gives the arithmetic Toffoli estimate
for each stage.

\begin{table}[t]
\centering
\small
\setlength{\tabcolsep}{2.5pt}
\caption{Modelled arithmetic Toffolis per application of the
box oracle $\mathcal U_3$ encoding $P_3/2$. The 2D grid has
$m=16$ ($q=4$), and the 3D grid has $m=8$ ($q=3$).
We use $\mu=20$ bits for rotation angles and $\mu_p=16$ bits
for sampling weights. The QROAM read and measurement-based
uncomputation use independently optimised power-of-two block
sizes~\cite{berry2019qubitization}. The selected pairs $(k,k')$
are $(4,16)$ in 2D and $(32,128)$ in 3D. Here $\ell_L=\lceil\log_2L\rceil$,
$\ell_S=\lceil\log_2S\rceil$, and $c_{\rm clip}=\lceil\log_2(R+1)\rceil$ is the
number of bits of a clip code.}
\label{tab:box-cost-breakdown}
\begin{tabular}{@{}l l r r@{}}
\hline
Stage & Arithmetic Toffolis & 2D & 3D \\
\hline
PREPARE and inverse
    & $2(L+\mu_p+5\ell_L)$         & 140 & 712 \\
Routing
    & $2(d-1)q$                    &   8 &  12 \\
Shift and boundary flags
    & $d(2q+1)+4$                  &  22 &  25 \\
Clip codes
    & $d[2(q-1)+2c_{\rm clip}]$    &  20 &  24 \\
Folding and indexing
    & $4w(d-1)+4(d+1)\ell_S$       & 120 & 264 \\
Coefficient lookup
    & $\lceil S/k\rceil+\mu(k-1)$  & 176 & 1210 \\
Lookup uncomputation
    & $\lceil S/k'\rceil+k'$       &  45 & 276 \\
Phase rotation
    & $\mu$                        &  20 &  20 \\
\hline
Box oracle $\mathcal U_3$
    & Total                        & 551 & 2543 \\
Laplacian oracle $U_{B_d}$
    & $2(d+1)q-3$                  &  21 &   21 \\
\hline
\end{tabular}
\end{table}

Apart from the $\mathcal O(q)$ arithmetic, the cost of $\mathcal U_R$ does
not depend on the grid size. In two dimensions it is dominated by PREPARE,
folding, and the lookup. In three dimensions the lookup dominates, because
$S$ grows as $R^{2d-1}$. Without folding, the table has $L(2R+1)^d$ entries
padded to $L\,2^{dw}$. Plain QROM reads of the unfolded table would raise
the cost of $\mathcal U_3$ to $3960$ Toffolis in two dimensions and to about
$3\times10^5$ in three dimensions.

\subsection{Transformed source}

The left-preconditioned walk uses the normalized source
$\ket{g_R}=\mathbf g_R/\|\mathbf g_R\|_2$, where
$\mathbf g_R=M_R^{\mathsf T}\mathbf b$ and $\mathbf b$ is the
normalized original source. For the localized forcing in
\cref{eq:benchmark-forcing}, each coordinate of a grid point
contributes three integers to the address of its source amplitude:
the lower and upper clipping of the local box and the signed
distance from the last source point along that axis, truncated to
$[-R-1,R+1]$. Grid points with the same codes in every coordinate
have the same amplitude. We verified this property on the tested
grids. The number $P$ of distinct codes per axis ranges from $7$
to $11$ on these grids and is bounded by $4R+5$ for fixed $R$.

We first apply Hadamard gates to prepare a uniform superposition
over the smallest dyadic box containing the support of
$\mathbf g_R$. Let $N_{\rm box}$ be the number of points in this
box. We compute the coordinate codes, look up a rotation angle
in a QROAM with $2^{d\lceil\log_2P\rceil}$ entries, rotate a
flag qubit, and uncompute the lookup and codes. Loading the signed
amplitude $(\mathbf g_R)_{\mathbf i}/\|\mathbf g_R\|_\infty$ at
point $\mathbf i$ gives the flag success probability
\begin{equation}
    p_g=\frac{\|\mathbf g_R\|_2^2}
              {N_{\rm box}\|\mathbf g_R\|_\infty^2}.
\end{equation}
On the tested grids, $p_g$ ranges from $0.0153$ to $0.2471$.

Since $p_g$ is known when the table is constructed, we use
\begin{equation}
  k_g=\left\lceil
        \frac{\pi}{4\arcsin\sqrt{p_g}}-\frac12
    \right\rceil,    
\end{equation}
rounds of amplitude amplification~\cite{qwamp}. We rescale all
loaded amplitudes by the same factor so that the initial success
amplitude is $\sin[\pi/(4k_g+2)]$. This preserves $\ket{g_R}$
and gives unit success after $k_g$ rounds in exact arithmetic.
With $q=\log_2m$, our arithmetic Toffoli estimate for one
preparation is
\begin{align}
    T_g &=(2k_g+1)T_{\rm load}+2k_gdq\nonumber\\
    T_{\rm load}
        &=d\bigl[8(q-1)+2\lceil\log_2P\rceil\bigr]
          +T_{\rm QROAM}+\mu ,
\end{align}
where $T_{\rm QROAM}$ includes lookup and uncomputation and
$\mu$ is the number of angle bits. A reflection about $\ket{g_R}$
uses one preparation and one inverse preparation.

\subsection{Walk step and total cost}

For the original left-preconditioned walk, one adiabatic step costs
\begin{equation}
    T_{\rm step}^{\rm left}
    =(T_{\mathcal U_R}+2)
     +2(2T_g+2dq+2)+2n_{\rm sig}.
\end{equation}
The three terms account for the enabled matrix oracle, the two
source reflections, and the signal-register reflection. In the
alias-sampling implementation used for this estimate,
$n_{\rm sig}=2\lceil\log_2L\rceil+2\mu_p+3+d$.
For the plain walk, an adiabatic step costs $14q+7$ Toffolis in
two dimensions and $20q+9$ in three
(\cref{tab:solver-toffolis-per-call}). The original filter costs
four additional Toffolis per step for the plain walk. We use
the same control allowance for the box circuits.

For a walk with $T$ adiabatic steps, filter degree $d_f$, and
amplitude-estimation parameter $M=2^c$, the modelled cost per
average is
\begin{equation}
    G_{\rm avg}=(2M-1)
    \bigl[T\,T_{\rm step}
          +d_f(T_{\rm step}+4)+T_{\rm prep}\bigr].
\end{equation}
For left preconditioning, $T_{\rm prep}=T_g$ accounts for the
initial transformed source in a forward call and its inverse
in a reversed call. For right preconditioning, $T_{\rm prep}$
is the cost of preparing the transformed averaging weight
$M_R^{\mathsf T}\mathbf w_m$. For the plain walk, the source and
whole-domain weight use only Hadamards, so $T_{\rm prep}=0$ in
this arithmetic Toffoli count.

\begin{table*}[tbp]
\centering
\small
\caption{Resources for the original quantum walk with its original
filter. $T_{\mathcal U}$ is the cost of one matrix-oracle call,
$T_g$ is the cost of preparing the left-preconditioned source,
and the two step columns give arithmetic Toffolis per adiabatic
step. The state column gives the expected matrix queries per
accepted state at tolerance $10^{-4}$ with spectral normalization
(\cref{tab:poisson-average-walk-localized}). The last two columns
give modelled arithmetic Toffolis per average at absolute tolerance
$10^{-5}$ with displacement normalization, using the left and
right configurations in
\cref{tab:qw-signed-average,tab:box-right-sim}, respectively.
The plain walk ($R=0$) is the reference for the left column. The right column
is compared with the plain row of \cref{tab:box-right-sim}, which comes from the
same simulation (\cref{tab:box-compress}).}
\label{tab:box-cost-totals}
\begin{tabular}{@{}rrr|rrrr|r|rr@{}}
\hline
$d$ & $m$ & $R$ & $T_{\mathcal U}$ & $T_g$
 & $T_{\rm step}^{\rm left}$ & $T_{\rm step}^{\rm right}$
 & State queries (left) & Average (left) & Average (right)\\
\hline
2 &  8 & 0 &   15 &   -- &    49 &   -- &  335.92 & $9.05\times10^7$ & --\\
2 &  8 & 2 &  428 &  684 &  3288 &  548 &   24.34 & $7.07\times10^8$ & $2.2\times10^8$\\
2 &  8 & 3 &  541 &  960 &  4505 &  661 &   15.96 & $5.99\times10^8$ & $3.1\times10^8$\\
\hline
2 & 16 & 0 &   21 &   -- &    63 &   -- & 1236.82 & $4.03\times10^8$ & --\\
2 & 16 & 2 &  438 & 1232 &  5498 &  566 &   84.67 & $3.44\times10^9$ & $3.5\times10^8$\\
2 & 16 & 3 &  551 & 1232 &  5611 &  679 &   46.57 & $2.03\times10^9$ & $2.4\times10^8$\\
\hline
3 &  8 & 0 &   21 &   -- &    69 &   -- &  294.56 & $2.10\times10^7$ & --\\
3 &  8 & 2 & 1394 & 1646 &  8128 & 1540 &   20.28 & $2.70\times10^8$ & $9.0\times10^7$\\
3 &  8 & 3 & 2543 & 4294 & 19873 & 2693 &   13.71 & $3.34\times10^8$ & $1.8\times10^8$\\
\hline
\end{tabular}
\end{table*}
\paragraph{Left preconditioning.}
Preparing and unpreparing the transformed source in the two
reflections about $\ket{g_R}$ accounts for most of the cost of a
left-preconditioned adiabatic step. At $R=3$, one such step costs
approximately $92$, $89$, and $288$ times as many arithmetic
Toffolis as a plain-walk step on the $8^2$, $16^2$, and $8^3$
grids, respectively. On the same grids, radius-three preconditioning
reduces the matrix queries per average by factors of $13.13$,
$16.77$, and $17.75$. Across both tested radii, the
left-preconditioned walk therefore uses approximately $5$ to $16$
times as many arithmetic Toffolis per average as the plain walk
(\cref{tab:box-cost-totals}).

\paragraph{Right preconditioning for an average.}
For symmetric $A$, the right-preconditioned matrix satisfies
$AM_R=P_R^{\mathsf T}$. The two forms therefore have the same
singular values and require coefficient tables of the same size.
Right preconditioning retains the original product source
$\ket b$, so the two source reflections together cost $4dq$
arithmetic Toffolis per adiabatic step, and
\begin{equation}
    T_{\rm step}^{\rm right}=(T_{\mathcal U_R}+2)+4dq+2n_{\rm sig}.
\end{equation} At $R=3$, this brings the
step cost down to $13.5$, $10.8$, and $39.0$ times the plain-walk
cost on the $8^2$, $16^2$, and $8^3$ grids, respectively.

The right-preconditioned solver prepares a state proportional to
$\mathbf y=M_R^{-1}\mathbf u_m$. The physical average is recovered
by transforming the averaging weight:
\begin{equation}
    J_m=\mathbf w_m^{\mathsf T}\mathbf u_m
       =(M_R^{\mathsf T}\mathbf w_m)^{\mathsf T}\mathbf y .
\end{equation}
For the uniform weight in \cref{eq:qw-domain-average}, the entries
of $M_R^{\mathsf T}\mathbf w_m$ depend only on the folded clip
codes, so a table of $(R+1)^d$ entries suffices. The loading
probability ranges from $0.257$ to $0.730$ on the tested grids.
With adjusted loading angles, one round of amplitude amplification
suffices. Preparing the transformed weight costs $192$--$354$
arithmetic Toffolis and is charged once per coherent readout call,
with the inverse preparation charged on an inverse call.

\Cref{tab:box-right-sim} compares the two forms at the same
schedule exponent $p=1.5$. At $R=3$, the selected adiabatic length
$T$ and filter degree $d_f$ agree between the two forms on all
three grids. The difference arises in readout. Transforming the
weight increases the factor that converts the normalized overlap
into the physical average. To meet the same absolute tolerance,
the right-preconditioned walk uses four times the
amplitude-estimation parameter $M$ on the $8^2$ and $8^3$ grids.
On the $16^2$ grid, $M=4096$ suffices for both forms.

With the original filter and the coefficient oracle costed in
\cref{tab:box-cost-totals}, the plain walk of \cref{tab:box-right-sim} uses approximately
$1.13$ and $1.66$ times as many Toffolis per average as the
right-preconditioned walk on the $16^2$ grid at $R=2$ and $R=3$,
respectively. On the smaller grids, right preconditioning increases
the cost. At the same two radii, the right-preconditioned walk uses
approximately $2.5$ and $3.5$ times the plain-walk cost on the
$8^2$ grid and $4.5$ and $9.1$ times its cost on the $8^3$ grid.

\begin{table*}[t]
\centering
\small
\caption{Signed-average readout for the plain walk and for left and right preconditioning
at schedule exponent $p=1.5$ and absolute tolerance $10^{-5}$. All rows come from one
full-space simulation with the interpolation $(1-f)I+fA$, run separately from
\cref{tab:qw-signed-average}; its plain and left rows therefore differ from that
table, and every comparison in this appendix uses rows of the same simulation. $K$ converts the normalized overlap into the physical average, $T$ is the number of adiabatic steps, and $d_f$ is the filter degree. The simulation gives the success probability
$p_{\rm succ}$ of one coherent solver call, including filtering
when $d_f>0$. With $c$ amplitude-estimation control qubits,
$M=2^c$ and $Q_{\rm avg}=(2M-1)(T+d_f)$ counts forward and
inverse matrix queries.}
\label{tab:box-right-sim}
\begin{tabular}{@{}rrrl|rrrrrr@{}}
\hline
$d$ & $m$ & $R$ & Form & $10^3K$ & $T$ & $d_f$
    & $p_{\rm succ}$ & $c$ & $Q_{\rm avg}$ \\
\hline
2 & 8 & 0 & Plain & 2.08 & 16 & 190 & 0.808 & 12 & $1\,687\,346$ \\
2 &  8 & 2 & Left  & 2.08 &  8 & 14 & 0.983 & 12 & $180\,202$ \\
2 &  8 & 2 & Right & 4.68 &  4 & 20 & 0.982 & 13 & $393\,192$ \\
2 &  8 & 3 & Left  & 2.08 &  8 &  6 & 0.997 & 12 & $114\,674$ \\
2 &  8 & 3 & Right & 6.63 &  8 &  6 & 0.999 & 14 & $458\,738$ \\
\hline
2 & 16 & 0 & Plain & 1.95 & 64 & 656 & 0.842 & 12 & $5\,897\,520$ \\
2 & 16 & 2 & Left  & 1.95 & 16 & 56 & 0.948 & 12 & $589\,752$ \\
2 & 16 & 2 & Right & 2.45 &  4 & 70 & 0.850 & 12 & $606\,134$ \\
2 & 16 & 3 & Left  & 1.95 & 12 & 30 & 0.969 & 12 & $344\,022$ \\
2 & 16 & 3 & Right & 3.08 & 12 & 30 & 0.986 & 12 & $344\,022$ \\
\hline
3 & 8 & 0 & Plain & 0.49 & 32 & 102 & 0.972 & 10 & $274\,298$ \\
3 &  8 & 2 & Left  & 0.49 &  8 &  4 & 0.997 & 10 & $24\,564$ \\
3 &  8 & 2 & Right & 1.39 &  4 & 10 & 0.997 & 11 & $57\,330$ \\
3 &  8 & 3 & Left  & 0.49 &  4 &  4 & 0.997 & 10 & $16\,376$ \\
3 &  8 & 3 & Right & 1.94 &  4 &  4 & 1.000 & 12 & $65\,528$ \\
\hline
\end{tabular}
\end{table*}

\paragraph{Symmetry-compressed oracle.}
The folded oracle reflects each coordinate into the lower half of
the grid. Two additional symmetries of the Poisson coefficients
reduce the cost of preparing the displacement and looking up its
coefficient.

First, all $2d$ faces have the same total LCU weight and the same
distribution of offsets along the face. On the tested grids, the
centre weight is one and the off-centre weights sum to one.
A Hadamard gate therefore gives equal probability to the centre
and to the set of off-centre displacements. For an off-centre
displacement, we prepare the face uniformly and use coherent alias
sampling for the $(2R+1)^{d-1}$ tangential offsets. The face and
offset registers can be prepared unconditionally: SELECT leaves
the grid point unchanged when the centre is selected, and inverse
PREPARE clears these registers. At $R=3$, the combined cost of
PREPARE and its inverse falls from $140$ to $76$ arithmetic
Toffolis in two dimensions and from $712$ to $206$ in three.

Second, for a valid displacement, reversing an offset along an
unclipped axis preserves its coefficient when the box centre is
held fixed. Permuting the axes together with their offsets and
clip codes also preserves the coefficient. We therefore put the
face axis first, take the absolute value of each offset along an
unclipped axis, and, in three dimensions, sort the two tangential
pairs of clip code and offset. The face axis then has $2R+1$
possible labels. Each tangential axis has
$P_{\rm tan}=R(2R+1)+(R+1)$ labels: each of the $R$ clipped codes
retains the signed offset, while the unclipped code retains only
its magnitude. The resulting table sizes are
\[
    S_{\rm 2D}=(2R+1)P_{\rm tan},
    \qquad
    S_{\rm 3D}=(2R+1)\frac{P_{\rm tan}(P_{\rm tan}+1)}{2}.
\]
At $R=3$, the table shrinks from $464$ to $175$ addresses in two
dimensions and from $18\,880$ to $2275$ in three. Computing the
symmetry-reduced labels costs $28$ and $116$ Toffolis,
respectively, while the lookup cost falls from $221$ to $131$
and from $1486$ to $525$. Only $76$ and $760$ of the respective
addresses occur for valid off-centre displacements. A more compact
table would require a circuit that assigns consecutive addresses
to these patterns.

\begin{table*}[t]
\centering
\small
\caption{Effect of oracle compression on the cost of estimating the
whole-domain average to absolute error $10^{-5}$. The folded oracle
uses coordinate reflections. The compressed oracle also exploits
symmetries of the faces and tangential offsets. For each oracle,
$S$ is the number of coefficient-table addresses and $T_{\mathcal U}$
is the arithmetic Toffoli count per matrix query. The plain-walk
cost $G_0$ and the right-preconditioned cost $G$ are reported in
millions of arithmetic Toffolis per average; both use the query counts of
\cref{tab:box-right-sim}. Bold ratios indicate
a saving over the plain walk. The estimates use the query counts
in \cref{tab:box-right-sim} and include transformed-weight
preparation and the four additional Toffolis per filter step.}
\label{tab:box-compress}
\begin{ruledtabular}
\begin{tabular}{crr@{\qquad}rrrr@{\qquad}rrrr}
 & & & \multicolumn{4}{c}{Folded oracle}
     & \multicolumn{4}{c}{Symmetry-compressed oracle} \\
\cline{4-7}\cline{8-11}
Grid & $G_0$ & $R$
  & $S$ & $T_{\mathcal U}$ & $G$ & $G_0/G$
  & $S$ & $T_{\mathcal U}$ & $G$ & $G_0/G$ \\
\hline
$8^2$  & 88.9 & 2
  & 189 & 428 & 220 & 0.40
  & 65  & 326 & 180 & 0.49 \\
       &      & 3
  & 464 & 541 & 310 & 0.29
  & 175 & 403 & 247 & 0.36 \\[3pt]
$16^2$ & 393  & 2
  & 189 & 438 & 347 & $\mathbf{1.13}$
  & 65  & 336 & 285 & $\mathbf{1.38}$ \\
       &      & 3
  & 464 & 551 & 236 & $\mathbf{1.66}$
  & 175 & 413 & 189 & $\mathbf{2.08}$ \\[3pt]
$8^3$  & 19.8 & 2
  & $4\,077$  & $1\,394$ & 89.9 & 0.22
  & 455       & 714      & 50.9 & 0.39 \\
       &      & 3
  & $18\,880$ & $2\,543$ & 179  & 0.11
  & $2\,275$  & $1\,144$ & 87.8 & 0.23 \\
\end{tabular}
\end{ruledtabular}
\end{table*}

At $R=3$, a compressed matrix-oracle call costs $413$ arithmetic
Toffolis on the $16^2$ grid and $1144$ on the $8^3$ grid. A plain
Laplacian call costs $21$ Toffolis on each of these grids. On the
$16^2$ grid, the reduction in queries outweighs this higher cost
per call: the radius-three walk uses approximately $189$ million
Toffolis per average, compared with $393$ million for the plain
walk, a saving of about $52\%$. At $R=2$, the saving is about
$27\%$. On the $8^2$ and $8^3$ grids, symmetry compression also
lowers the cost per call, but the larger amplitude-estimation
register required for right-preconditioned readout still makes
the plain walk cheaper. For $R=3$ in three dimensions, coefficient
lookup and index arithmetic remain the two largest costs per
matrix-oracle call, at $525$ and $216$ Toffolis, respectively.

\paragraph{Dependence on the radius.}
At fixed radius $R$, the displacement and coefficient tables have
sizes independent of $m$. At fixed precision, the grid dependence
of the matrix-oracle cost comes from arithmetic on the
$q=\log_2 m$ coordinate bits. The Toffoli gain per average can
nevertheless change under refinement. For example, at $R=3$ the
symmetry-compressed right-preconditioned walk costs about $2.8$
times as much as the plain walk on the $8^2$ grid, but uses about $52\%$ fewer Toffolis on the $16^2$ grid
(\cref{tab:box-compress}).

Choosing $R+1=\Theta(\sqrt m)$ gives
$\kappa_2(P_R)=\mathcal O(m)$, a condition-number reduction of at
least order $m$ relative to the plain Poisson system
(\cref{thm:local-box-condition-number}). The larger boxes also
increase the cost of each query. For both coefficient-table
layouts considered here, the table size grows as
$S=\Theta(R^{2d-1})$. At fixed angle precision $\mu$ and with
sufficient lookup workspace, the QROAM cost grows as
$\Theta(\sqrt{S\mu})$, while the displacement preparation costs
$\Theta(R^{d-1})$. The lookup therefore dominates for large $R$,
giving a cost per matrix query of $\Theta(m^{3/4})$ in two
dimensions and $\Theta(m^{5/4})$ in three. Symmetry compression
reduces the constants in these estimates.

If the number of matrix queries per average falls by a factor
$\Theta(m)$, these scalings favour a growing radius in two
dimensions. In three dimensions, the lookup cost eventually
outweighs that query reduction, even allowing for the
$\Theta(\log m)$ cost of a plain Laplacian query. This comparison
covers the matrix-oracle gates. Establishing the total saving
requires the query count at the target observable accuracy and the
cost of preparing the transformed source or averaging weight as
$R$ grows.

\section{Classical baselines, timing models, and simulation details}
\label{app:crossover-details}

\subsection{Symmetry-reduced simulation in three dimensions}

To simulate the $16^3$ problem, we exploit the symmetry under
permutations of the three coordinate axes. In the discrete sine
basis, each mode is labelled by a triple $(i,j,k)$. Permuting these
indices preserves both the Poisson eigenvalue and the amplitude
of the localized source in that mode. The walk, its endpoint filter,
and the Low--Su source transformation all preserve this symmetry.

We therefore represent each set of distinct permutations by one
basis vector, formed by taking the normalized sum of the corresponding
sine modes. There is one such vector for each triple satisfying
$1\leq i\leq j\leq k\leq m$. On the $16^3$ grid, the classical
simulation thus evolves $\binom{18}{3}=816$ spatial amplitudes
and retains the exact dynamics of the specified source. We checked
selected outputs of both solvers against separate calculations
retaining all $4096$ spatial amplitudes. The quantum query and Toffoli counts refer to circuits acting on the full grid.

\subsection{Conjugate-gradient baselines}

We restrict the classical timing comparison to conjugate-gradient (CG)
methods \cite[Sec.~2.3.1]{qwtemplates}. The Dirichlet Poisson matrix is symmetric positive
definite, so we apply CG directly to the discrete system and
compare it with preconditioned CG. For the local-box tests, we
use the symmetrized approximate inverse
$(M_R+M_R^{\mathsf T})/2$, which we verified to be positive
definite on the tested grids.

We also include conjugate gradients for least squares (CGLS)
because more general differential operators can produce
nonsymmetric matrices. For example, adding an advection term
$\boldsymbol{\beta}\cdot\nabla u$ generally breaks the symmetry
of the discretized operator. CGLS applies CG to the normal
equations $A^{\mathsf T}A\mathbf u=A^{\mathsf T}\mathbf g$
using products with $A$ and $A^{\mathsf T}$~\cite{qwtemplates}.
We benchmark CGLS on the same Poisson system so that all methods
compute the same observable at the same accuracy.

Starting from $\mathbf u^{(0)}=0$, let $\mathbf u^{(k)}$ denote the iterate after $k$ steps of CG or preconditioned CG. We evaluate its residual in the original Poisson system, $ \mathbf r_k=\mathbf g_m-\mathcal L_m\mathbf u^{(k)}$. Since the exact discrete solution satisfies $\mathcal L_m\mathbf u_m=\mathbf g_m$, the solution error is
$\mathbf u_m-\mathbf u^{(k)}=\mathcal L_m^{-1}\mathbf r_k$.
Thus, for the average $J_m=\mathbf w_m^{\mathsf T}\mathbf u_m$,
Cauchy--Schwarz gives
\begin{equation}
\begin{aligned}
    |J_m-\mathbf w_m^{\mathsf T}\mathbf u^{(k)}|
    &= |\mathbf w_m^{\mathsf T}\mathcal L_m^{-1}\mathbf r_k| \\
    &\leq \|\mathbf w_m\|_2\,\|\mathcal L_m^{-1}\|_2\,
           \|\mathbf r_k\|_2 \\
    &= \frac{\|\mathbf w_m\|_2\,\|\mathbf r_k\|_2}
            {4d h^{-2}\sin^2(\pi h/2)} .
\end{aligned}
\label{eq:qw-cg-certificate}
\end{equation}
The last equality uses
$\|\mathcal L_m^{-1}\|_2=1/\lambda_{\min}(\mathcal L_m)$. For the $d$-dimensional Dirichlet Laplacian, the lowest sine mode contributes $4h^{-2}\sin^2(\pi h/2)$ in each coordinate direction, \cref{eq:eig_val}.
We stop when the right-hand side is at most $10^{-5}$.
The first iterations at which this bound falls below $10^{-5}$
are $(16,5,4)$ on the $8^2$ grid, $(31,9,7)$ on the $16^2$
grid, and $(15,4,3)$ on the $8^3$ grid, in order of increasing
radius $R=0,2,3$.

For the three-dimensional Poisson problem, we compare CG with preconditioned conjugate gradient (PCG).
At each iteration, PCG uses a preconditioned residual to construct
the next search direction. We test two choices of preconditioner:
the symmetrized local box preconditioner (box-PCG) and symmetric
successive over-relaxation (SSOR-PCG).

Writing $\mathcal L_m=D+L+L^{\mathsf T}$, where $D$ is diagonal
and $L$ is strictly lower triangular, the SSOR preconditioner
is~\cite[Sec.~3.3]{qwtemplates}
\begin{equation}
    M_{\mathrm{SSOR}}
    =\frac{1}{\omega(2-\omega)}
     (D+\omega L)D^{-1}(D+\omega L^{\mathsf T}),
    \; 0<\omega<2 .
\end{equation}
SSOR-PCG applies $M_{\mathrm{SSOR}}^{-1}$ to the residual by
a forward triangular solve followed by diagonal scaling and a
backward triangular solve.

On the $8^3$ grid, plain CG requires $15$ iterations to certify
the whole-cube average to absolute error $10^{-5}$. Box-PCG with
radius three requires only $3$ iterations, and SSOR-PCG with $\omega=1.4$ requires $4$. Over 101 single-threaded runs, the
median solve times were $206.5\,\mu\mathrm{s}$ for plain CG,
$154.0\,\mu\mathrm{s}$ for radius-two box-PCG, $212.0\,\mu\mathrm{s}$ for radius-three box-PCG, and $152.2\,\mu\mathrm{s}$ for SSOR-PCG. These timings include the cost of applying the preconditioner at every iteration. For box-PCG, they exclude the one-time cost of solving the local
systems and assembling the preconditioner.

The radius-three box gave the fewest iterations, but the cost
per iteration made its solve slightly slower than plain CG. SSOR-PCG had the shortest median solve time in this 101-run comparison. We use this timing for the SSOR-PCG crossover and report the separate direct-CG and CGLS calibrations below.

\subsection{Timing models}
\paragraph{Classical timing model.}
We use the condition-number bounds to project how the measured
solve times change under grid refinement. With $m$ interior points
per axis, the Poisson matrix $A=\mathcal L_m$ has
$\kappa_2(A)=\Theta(m^2)$ by \cref{eq:cond_lap}. At fixed
relative energy-norm accuracy, the CG iteration bound is therefore
$O(\sqrt{\kappa_2(A)})=O(m)$. For CGLS, the corresponding bound
is $O(m^2)$ because the normal-equation matrix $A^{\mathsf T}A$
has condition number $\kappa_2(A)^2$~\cite{qwtemplates}.

Each iteration takes $O(m^d)$ work. CG applies the stencil once,
CGLS applies both $A$ and $A^{\mathsf T}$, and SSOR-PCG also
performs two triangular solves. To project the time needed to
certify the average to absolute error $10^{-5}$
(\cref{eq:qw-cg-certificate}), we assume that the iteration counts
grow as $m$ for CG and SSOR-PCG and as $m^2$ for CGLS, with the
SSOR relaxation parameter held fixed. This gives projected solve
times proportional to $m^{d+1}$ for CG and SSOR-PCG and to
$m^{d+2}$ for CGLS. Applying these exponents to the observable
stopping criterion is a modelling assumption.

For each classical solver, we calibrate the timing model at
$m_{\mathrm C}=32$ in two dimensions and $m_{\mathrm C}=8$ in
three dimensions. With the iteration scalings above, the projected
time per average is
\begin{equation}
\label{eq:qw-time-classical}
\begin{aligned}
    t_{\mathrm C}(m;s_{\mathrm C})
    &=\frac{t_{\mathrm C}(m_{\mathrm C})}{s_{\mathrm C}}
      \left(\frac{m}{m_{\mathrm C}}\right)^{p_{\mathrm C}},\\
    p_{\mathrm C}
    &=\begin{cases}
        d+1, & \text{direct CG or SSOR-PCG},\\
        d+2, & \text{CGLS}.
    \end{cases}
\end{aligned}
\end{equation}
Here $s_{\mathrm C}=1$ gives the measured throughput, and
$s_{\mathrm C}=10$ models a tenfold increase.

For direct CG and CGLS, the reference times are
$190.8\,\mu\mathrm{s}$ and $2.532\,\mathrm{ms}$ in two dimensions.
In three dimensions, a separate single-threaded calibration gives
$33.46\,\mu\mathrm{s}$ for direct CG and $172.9\,\mu\mathrm{s}$
for CGLS. % REVIEW: 3D direct CG is calibrated at 33.46 us here but measured at 206.5 us in the 101-run comparison
% that gives SSOR-PCG 152.2 us; mixing the two calibrations makes SSOR-PCG look weaker than CG.
For SSOR-PCG, we use the $152.2\,\mu\mathrm{s}$
measured in the preconditioner comparison above.

\paragraph{Quantum timing model.}
We calibrate the quantum projection at $m_0=32$ in two dimensions
and $m_0=16$ in three dimensions. Let $G_R(m_0)$ denote the
arithmetic Toffoli count for one estimate of the average, with
$R=0$ denoting the plain walk. It includes the walk and filter
steps in every forward and inverse solver call used by amplitude
estimation. For the right-preconditioned walk, it also includes
the circuits that encode the box matrix and prepare the transformed
averaging weight.

We assume one CCZ state per arithmetic Toffoli and use a reference factory output of one state every $150$ error-correction cycles at $1\,\mu\mathrm{s}$ per cycle~\cite{gidney2025factoring}. For $F$ identical factories operating in parallel, the mean supply interval is $\tau_F=150\,\mu\mathrm{s}/F$.

We use $s_{\mathrm Q}=1$ for this reference rate and
$s_{\mathrm Q}=10$ to test how a tenfold increase in throughput
would shift the crossover. With six factories, the corresponding
intervals $\tau_F/s_{\mathrm Q}$ are $25\,\mu\mathrm{s}$ and
$2.5\,\mu\mathrm{s}$. This projection assumes that the circuit can use CCZ states as quickly as the factories supply them. Some gates must wait for
earlier gates to finish, which can increase the runtime even
when CCZ states are already available.

These assumptions make the projected quantum times optimistic in three
respects. First, the reference architecture has a control-system reaction
time of $10\,\mu\mathrm{s}$~\cite{gidney2025factoring}. The ripple-carry
additions and lookups in our circuits contain long chains of dependent
Toffolis, and measurement-based uncomputation requires classically
controlled corrections. The interval of $2.5\,\mu\mathrm{s}$ per Toffoli
is therefore reachable only if about four independent Toffolis are
available in every reaction window. Otherwise the runtime is bounded
below by the Toffoli depth multiplied by the reaction time, and the
reference interval of $25\,\mu\mathrm{s}$ is the more realistic rate.
Second, we keep the factory output rate fixed under grid refinement. At
the projected crossovers, an average requires between about $10^{11}$
and $10^{16}$ Toffolis, so each CCZ state must have a logical error
rate below the reciprocal of that count. Meeting this target requires
larger code distances and additional distillation, which lower the
output rate per factory and increase the number of physical qubits.
Third, the counts exclude the rotations that implement signal phases,
schedule angles, and filter coefficients, as well as the
amplitude-estimation controls. With phase-gradient addition, each such
rotation costs about $\mu$ arithmetic Toffolis for $\mu$ bits of angle
precision. These rotations can add a nonnegligible fraction to the cost
per query, and the fraction differs between solvers. Each of these
corrections lengthens the quantum runtime and moves the projected
crossover to a larger grid. On the classical side, the timings are
measured on a single thread and on small grids, and extrapolating them
to the crossover grids assumes that memory capacity and bandwidth do
not limit the solve.

For each quantum solver we assume that the matrix-query count grows as $m^2$ at fixed observable tolerance, the arithmetic cost per query grows as $\log m$, and the calibration value of $M$ remains sufficient. Let $G_{\mathrm Q}(m_0)$ be the modelled arithmetic Toffoli count per average for the chosen solver. For the walk it equals $G_R(m_0)$. The timing model is
\begin{equation}
    t_{\mathrm Q}(m;F,s_{\mathrm Q})
    =G_{\mathrm Q}(m_0)\frac{\tau_F}{s_{\mathrm Q}}
      \left(\frac{m}{m_0}\right)^2\frac{\log m}{\log m_0}.
    \label{eq:qw-time-quantum}
\end{equation}
The walk model counts adiabatic and filter steps and, for right
preconditioning, preparation of the transformed averaging weight.
Low--Su is charged for product queries and signal tests. Both
projections exclude rotation synthesis and the remaining amplitude-estimation controls. The walk projection also excludes filter-coefficient preparation and selection gates outside the counted steps.

\paragraph{Savings in the adiabatic steps.}
The crossover curves use the original walk circuit. We also price
an alternative for the Poisson walk that exploits the known Hamiltonian
ancilla: its value alternates at each adiabatic step, so only one of
the two source reflections acts on the occupied sector. For the benchmark source, omitting the inactive reflection removes a phase
test costing $2d\log_2 m$ arithmetic Toffolis per adiabatic step.
This saving refers to the Poisson gate decomposition. An improved
general walk-query construction is given in Ref.~\cite[Appendix~C]{costa2026constant}.

For a fixed configuration with $T$ adiabatic steps, filter degree $d_f$, and $c$ amplitude-estimation control qubits, $M=2^c$. The $M$ forward and $M-1$ inverse solver calls give an arithmetic Toffoli
saving per average of
\begin{equation}
    G_R^{\mathrm{orig}}(m)-G_R^{\mathrm{one}}(m)
      =(2^{c+1}-1)\,T\,2d\log_2 m.
    \label{eq:qw-endpoint-saving}
\end{equation}
Both counts use the original filter and the same matrix-query
count. For the plain $8^3$ example in \cref{tab:qw-signed-average},
$T=24$, $d_f=118$, and $c=10$. The alternative changes the adiabatic step from $69$ to $51$ Toffolis, with $73$ per filter step in both cases. This saves $2047\times24\times18=884{,}304$ Toffolis per average ($4.2\%$). At $2.5\,\mu\mathrm{s}$ per Toffoli, the projected time falls from $52.6$ to $50.3$ seconds for this fixed configuration.

\subsection{Sensitivity and scope of the comparison}
\paragraph{Sensitivity to hardware throughput.}
For a given grid size $m$, let $t_{\mathrm C}(m;s_{\mathrm C})$
be the projected classical time to compute one average, and let
$G_R(m)$ be the projected number of arithmetic Toffolis required
by the quantum walk for the same average and accuracy. Dividing
the classical time by the quantum gate count gives the largest
mean time available per Toffoli if the two solvers are to finish
together. From \cref{eq:qw-time-classical,eq:qw-time-quantum},
this break-even time is
\begin{equation}
\tau_R^\star(m;s_{\mathrm C})
    = \frac{t_{\mathrm C}(m_{\mathrm C})}
             {s_{\mathrm C}G_R(m_0)}
       \left(\frac{m}{m_{\mathrm C}}\right)^{p_{\mathrm C}}
       \left(\frac{m_0}{m}\right)^2
       \frac{\log m_0}{\log m}.
\label{eq:qw-threshold}
\end{equation}
Here $m_{\mathrm C}$ is the grid size used to measure the classical
solve time, and $m_0$ is the grid size used to estimate the quantum
gate count.

We compare this threshold with the rate at which the quantum
computer can supply the CCZ states consumed by the walk. For
example, six factories at the reference rate supply one state
every $25\,\mu\mathrm{s}$ on average. If the walk can use states
at that rate, it is faster whenever
$\tau_R^\star(m;s_{\mathrm C})>25\,\mu\mathrm{s}$. In the
hypothetical tenfold-faster quantum scenario, the corresponding
interval is $2.5\,\mu\mathrm{s}$. In general, the condition is
$\tau_F/s_{\mathrm Q}<\tau_R^\star(m;s_{\mathrm C})$.

\begin{figure*}[tbp]
    \centering
    \includegraphics[width=.75\textwidth] {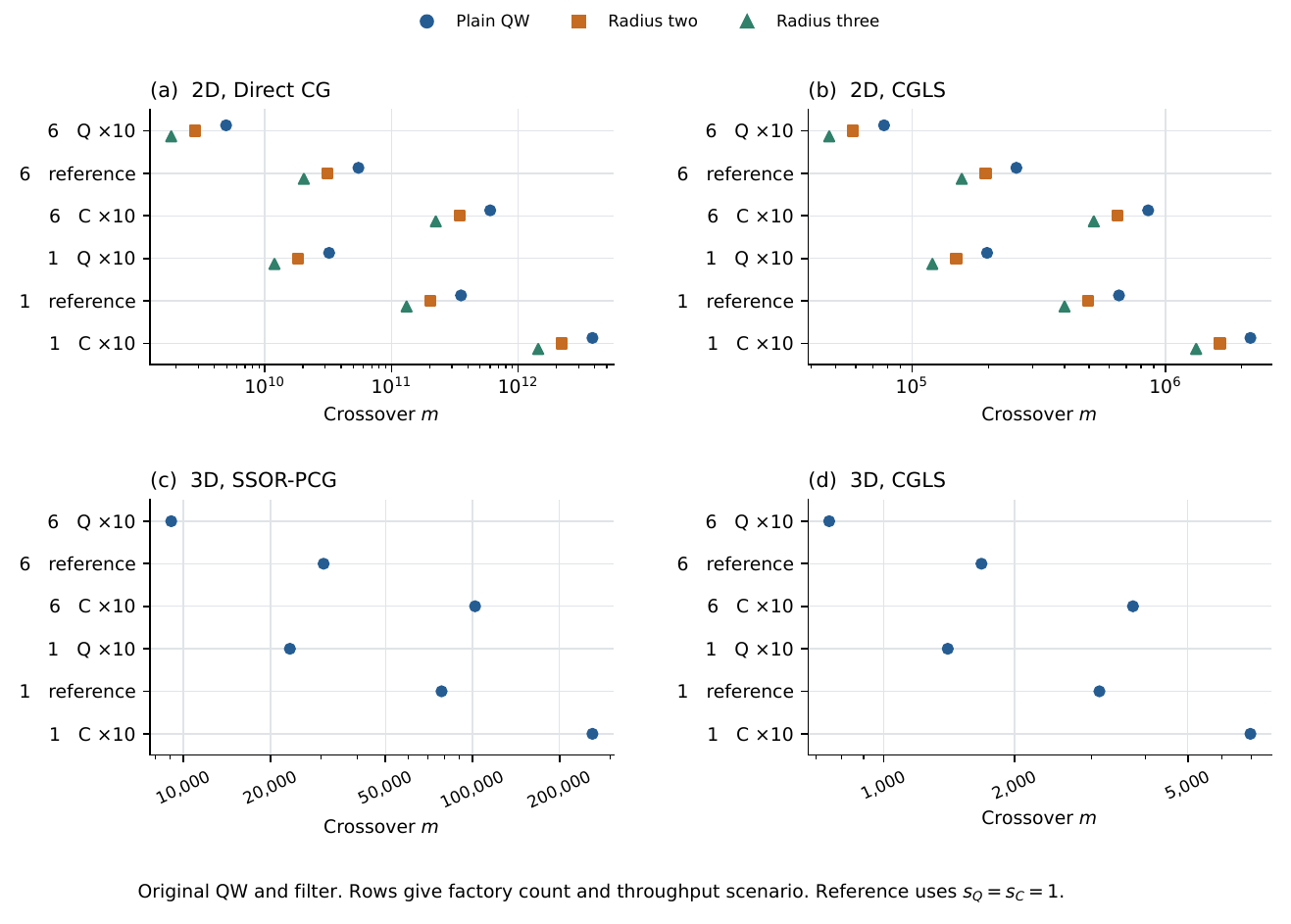}
    \caption{Projected crossover grid size $m_\star$, measured in interior points per axis. Each marker shows where the original quantum walk with its original filter and the indicated classical solver take the same projected time to estimate the whole-domain average to absolute error $10^{-5}$. Panels (a) and (b) show the plain and right-preconditioned walks ($R=2,3$) in two dimensions. Panels (c) and (d) show the plain walk in three dimensions. The first number in each row is the number of CCZ factories. For each factory count, the reference row uses $s_{\mathrm Q}=s_{\mathrm C}=1$. The Q~$10\times$ and C~$10\times$ rows increase only the quantum
or classical throughput, respectively, by a factor of ten.}
    \label{fig:qw-hardware-sensitivity}
\end{figure*}

Figure~\ref{fig:qw-hardware-sensitivity} shows how the crossover
moves when either solver becomes faster. Increasing quantum
throughput moves the crossover to a smaller grid. Increasing
classical throughput shortens the time available to the quantum
walk and moves the crossover to a larger grid. At fixed factory
count, the crossover therefore depends on the ratio
$s_{\mathrm Q}/s_{\mathrm C}$. If both solvers become ten times
faster, they still cross at the same grid size, but each takes
one tenth of the time to compute the average there.

\paragraph{Scope of the comparison.}
The projected crossovers give the grid size at which a quantum
solver matches the runtime of a specified conjugate-gradient method
for estimating the whole-cube average to absolute error $10^{-5}$.
We evaluate the quantum costs at $m=8$ and $m=16$ and calibrate
the projection using the quantum cost at $m=16$ and the classical
runtime at $m=8$. The crossover depends on how the classical
iteration count grows, how many coherent solver calls readout
requires, and how quickly the quantum circuit can consume CCZ states.

Using geometric multigrid would change the classical scaling in
this comparison. For the three-dimensional Poisson problem, each
V-cycle costs $O(m^3)$~\cite{briggs2000multigrid}. If a bounded
number of cycles suffices to estimate the average to absolute
error $10^{-5}$ under grid refinement, the total classical work
scales as $O(m^3)$, compared with the $O(m^4)$ projection for
direct CG. Under the same quantum timing assumptions, the
classical-to-quantum runtime ratio would then grow as $m/\log m$
for multigrid, compared with $m^2/\log m$ for direct CG. Locating
a multigrid crossover would require a timing benchmark at the same
observable accuracy.

For this benchmark, the choice of observable also permits a more
direct classical calculation. Since only the whole-cube average
is required, a classical algorithm can sum the contributions of
individual sine modes directly to $J_m$, without first computing
all $m^3$ solution values. The discrete sine basis diagonalizes
the Dirichlet Laplacian, and the box source and whole-cube weights
allow each mode's contribution to be evaluated from products of
one-dimensional sine sums~\cite{qwsine}.

Let $J_m^{(K)}$ denote the approximation
to $J_m$ obtained by retaining only those modes whose index is at most $K$ in every coordinate. Each omitted mode has at least one index greater than or equal to $K+1$, so its Laplacian eigenvalue
is at least $4(K+1)^2$. Since the inverse Laplacian weights each mode by the reciprocal of its eigenvalue, the truncation error
satisfies
\begin{equation}
    |J_m-J_m^{(K)}|
    \leq
    \frac{\|\mathbf w_m\|_2\|\mathbf g_m\|_2}{4(K+1)^2}
    \leq \frac{1}{32(K+1)^2},
\end{equation}
where the last inequality uses
$\|\mathbf w_m\|_2\|\mathbf g_m\|_2\leq 1/8$ for the
three-dimensional benchmark. Taking $K=55$ gives an absolute
error below $10^{-5}$. Thus at most $55^3$ mode contributions
suffice to evaluate the whole-cube average, independently of the
grid size.

The projected crossovers compare the quantum solvers with direct
CG, SSOR-PCG, and CGLS. The sine-series calculation provides a
separate classical route to the same observable. Its efficiency
here relies on the discrete sine modes diagonalizing the Laplacian
and on the source and averaging weights factorizing across
coordinates. A spatially varying diffusion coefficient generally
couples these modes, so the same calculation no longer applies
directly. For such problems, the appropriate classical comparison
depends on both the operator and the observable.


\begin{thebibliography}{10}

\bibitem{morales2026quantum}
Mauro~ES Morales, Lirand{\"e} Pira, Philipp Schleich, Kelvin Koor, Pedro~CS Costa, Dong An, Al{\'a}n Aspuru-Guzik, Lin Lin, Patrick Rebentrost, and Dominic~W Berry.
\newblock Quantum linear system solvers: A survey of algorithms and applications.
\newblock {\em Reviews of Modern Physics}, 98(2):025005, 2026.

\bibitem{harrow2009quantum}
Aram~W Harrow, Avinatan Hassidim, and Seth Lloyd.
\newblock Quantum algorithm for linear systems of equations.
\newblock {\em Physical review letters}, 103(15):150502, 2009.

\bibitem{ambainis2012variable}
Andris Ambainis.
\newblock Variable time amplitude amplification and quantum algorithms for linear algebra problems.
\newblock In {\em STACS'12 (29th Symposium on Theoretical Aspects of Computer Science)}, volume~14, pages 636--647. LIPIcs, 2012.

\bibitem{childs2017quantum}
Andrew~M Childs, Robin Kothari, and Rolando~D Somma.
\newblock Quantum algorithm for systems of linear equations with exponentially improved dependence on precision.
\newblock {\em SIAM Journal on Computing}, 46(6):1920--1950, 2017.

\bibitem{subacsi2019quantum}
Yi{\u{g}}it Suba{\c{s}}{\i}, Rolando~D Somma, and Davide Orsucci.
\newblock Quantum algorithms for systems of linear equations inspired by adiabatic quantum computing.
\newblock {\em Physical review letters}, 122(6):060504, 2019.

\bibitem{an2019quantum}
Dong An and Lin Lin.
\newblock Quantum linear system solver based on time-optimal adiabatic quantum computing and quantum approximate optimization algorithm.
\newblock {\em ACM Transactions on Quantum Computing}, 3(2):5:1--5:28, 2022.

\bibitem{lin2020optimal}
Lin Lin and Yu~Tong.
\newblock Optimal polynomial based quantum eigenstate filtering with application to solving quantum linear systems.
\newblock {\em Quantum}, 4:361, 2020.

\bibitem{costa22}
Pedro C.~S. Costa, Dong An, Yuval~R. Sanders, Yuan Su, Ryan Babbush, and Dominic~W. Berry.
\newblock Optimal scaling quantum linear-systems solver via discrete adiabatic theorem.
\newblock {\em PRX Quantum}, 3:040303, 2022.

\bibitem{jennings2023efficient}
David Jennings, Matteo Lostaglio, Sam Pallister, Andrew~T Sornborger, and Yigit Subas{\i}.
\newblock Efficient quantum linear solver algorithm with detailed running costs.
\newblock {\em arXiv preprint arXiv:2305.11352}, 2023.

\bibitem{costa25}
Pedro C.~S. Costa, Dong An, Ryan Babbush, and Dominic Berry.
\newblock The discrete adiabatic quantum linear system solver has lower constant factors than the randomized adiabatic solver.
\newblock {\em Quantum}, 9:1887, 2025.

\bibitem{dalzell2024shortcut}
Alexander~M Dalzell.
\newblock A shortcut to an optimal quantum linear system solver.
\newblock {\em arXiv preprint arXiv:2406.12086}, 2024.

\bibitem{costa2026constant}
Pedro Costa, Alexander~M Dalzell, Dong An, and Dominic~W Berry.
\newblock Constant factor analysis of optimal quantum linear solvers in practice.
\newblock {\em arXiv preprint arXiv:2604.22185}, 2026.

\bibitem{lowsu}
Guang~Hao Low and Yuan Su.
\newblock Quantum linear system algorithm with optimal queries to initial state preparation.
\newblock {\em Quantum}, 10:2041, 2026.

\bibitem{boyd2018linear}
Stephen Boyd and Lieven Vandenberghe.
\newblock {\em Introduction to Applied Linear Algebra: Vectors, Matrices, and Least Squares}.
\newblock Cambridge University Press, 2018.

\bibitem{leveque2007finite}
Randall~J. LeVeque.
\newblock {\em Finite Difference Methods for Ordinary and Partial Differential Equations: Steady-State and Time-Dependent Problems}.
\newblock Society for Industrial and Applied Mathematics, 2007.

\bibitem{cao2013poisson}
Yudong Cao, Anargyros Papageorgiou, Iasonas Petras, Joseph Traub, and Sabre Kais.
\newblock Quantum algorithm and circuit design solving the {Poisson} equation.
\newblock {\em New J. Phys.}, 15:013021, 2013.

\bibitem{saad2003iterative}
Yousef Saad.
\newblock {\em Iterative Methods for Sparse Linear Systems}.
\newblock Society for Industrial and Applied Mathematics, 2 edition, 2003.

\bibitem{clader13}
B.~D. Clader, B.~C. Jacobs, and C.~R. Sprouse.
\newblock Preconditioned quantum linear system algorithm.
\newblock {\em Phys. Rev. Lett.}, 110:250504, 2013.

\bibitem{deiml26}
Matthias Deiml and Daniel Peterseim.
\newblock Quantum realization of the finite element method.
\newblock {\em Math. Comp.}, 95(362):2637--2668, 2026.

\bibitem{lapworth25}
Leigh Lapworth and Christoph S{\"u}nderhauf.
\newblock Preconditioned block encodings for quantum linear systems.
\newblock {\em Quantum Sci. Technol.}, 10(4):045064, 2025.

\bibitem{GroteHuckle1997}
Marcus~J. Grote and Thomas Huckle.
\newblock Parallel preconditioning with sparse approximate inverses.
\newblock {\em SIAM J. Sci. Comput.}, 18(3):838--853, 1997.

\bibitem{Benzi2002}
Michele Benzi.
\newblock Preconditioning techniques for large linear systems: A survey.
\newblock {\em J. Comput. Phys.}, 182:418--477, 2002.

\bibitem{ToselliWidlund2005}
Andrea Toselli and Olof Widlund.
\newblock {\em Domain Decomposition Methods -- Algorithms and Theory}.
\newblock Springer, 2005.

\bibitem{ShaoXiang2018}
Changpeng Shao and Hua Xiang.
\newblock Quantum circulant preconditioner for a linear system of equations.
\newblock {\em Phys. Rev. A}, 98:062321, 2018.

\bibitem{Tong2021}
Yu~Tong, Dong An, Nathan Wiebe, and Lin Lin.
\newblock Fast inversion, preconditioned quantum linear system solvers, fast {Green's}-function computation, and fast evaluation of matrix functions.
\newblock {\em Phys. Rev. A}, 104:032422, 2021.

\bibitem{qwamp}
Gilles Brassard, Peter H{\o}yer, Michele Mosca, and Alain Tapp.
\newblock Quantum amplitude amplification and estimation.
\newblock In {\em Quantum Computation and Quantum Information}, volume 305 of {\em Contemporary Mathematics}, pages 53--74. American Mathematical Society, 2002.

\bibitem{gidney2025factoring}
Craig Gidney.
\newblock How to factor 2048 bit {RSA} integers with less than a million noisy qubits, 2025.

\bibitem{BravoPrieto2026optimal}
Carlos Bravo-Prieto, Aram~W. Harrow, and Robin Kothari.
\newblock An optimal quantum linear systems algorithm.
\newblock {\em arXiv preprint arXiv:2609.35660}, 2026.

\bibitem{Patel2026lower}
Dhrumil Patel.
\newblock Optimal joint lower bound for sparse quantum linear system solvers.
\newblock {\em arXiv preprint arXiv:2609.22445}, 2026.

\bibitem{Berry2026root}
Dominic~W. Berry, Abhishek Rawat, Sophia Simon, and Guang~Hao Low.
\newblock Root-sparsity scaling for {H}amiltonian simulation, differential equations and linear-system solvers.
\newblock {\em arXiv preprint arXiv:2610.02939}, 2026.

\bibitem{briggs2000multigrid}
William~L. Briggs, Van~Emden Henson, and Steve~F. McCormick.
\newblock {\em A Multigrid Tutorial}.
\newblock Society for Industrial and Applied Mathematics, Philadelphia, PA, 2nd edition, 2000.

\bibitem{gidney2019factories}
Craig Gidney and Austin~G. Fowler.
\newblock Efficient magic state factories with a catalyzed {$|\mathrm{CCZ}\rangle$} to {$2|T\rangle$} transformation.
\newblock {\em Quantum}, 3:135, 2019.

\bibitem{gharat2026slac}
Rakshit~M. Gharat, Gopikrishnan Muraleedharan, Dominic~W. Berry, and Gavin~K. Brennen.
\newblock Quantum algorithm for solving differential equations using {SLAC} derivatives, 2026.

\bibitem{qwtemplates}
Richard Barrett, Michael Berry, Tony~F. Chan, James Demmel, June Donato, Jack Dongarra, Victor Eijkhout, Roldan Pozo, Charles Romine, and Henk van~der Vorst.
\newblock {\em Templates for the Solution of Linear Systems: Building Blocks for Iterative Methods}.
\newblock SIAM, Philadelphia, 1994.

\bibitem{manteuffel2018air}
Thomas~A. Manteuffel, John Ruge, and Ben~S. Southworth.
\newblock Nonsymmetric algebraic multigrid based on local approximate ideal restriction ({$\ell$AIR}).
\newblock {\em SIAM Journal on Scientific Computing}, 40(6):A4105--A4130, 2018.

\bibitem{costa2019quantum}
Pedro~CS Costa, Stephen Jordan, and Aaron Ostrander.
\newblock Quantum algorithm for simulating the wave equation.
\newblock {\em Physical Review A}, 99(1):012323, 2019.

\bibitem{berry2024quantum}
Dominic~W Berry and Pedro~CS Costa.
\newblock Quantum algorithm for time-dependent differential equations using dyson series.
\newblock {\em Quantum}, 8:1369, 2024.

\bibitem{costa2025further}
Pedro C.~S. Costa, Philipp Schleich, Mauro E.~S. Morales, and Dominic~W. Berry.
\newblock Further improving quantum algorithms for nonlinear differential equations via higher-order methods and rescaling.
\newblock {\em npj Quantum Information}, 11, 2025.
\newblock REVIEW: add article number and DOI.

\bibitem{li2025fluid}
Xiangyu Li, Xiaolong Yin, Nathan Wiebe, Jaehun Chun, Gregory~K. Schenter, Margaret~S. Cheung, and Johannes M{\"u}lmenst{\"a}dt.
\newblock Potential quantum advantage for simulation of fluid dynamics.
\newblock {\em Physical Review Research}, 7:013036, 2025.

\bibitem{berntsoninverse}
Bjorn~K. Berntson and Christoph S{\"u}nderhauf.
\newblock Two exact quantum signal processing results.
\newblock In {\em 2024 {IEEE} Computer Society Annual Symposium on {VLSI} ({ISVLSI})}, pages 625--626. IEEE, 2024.

\bibitem{qsvt}
Andr{\'a}s Gily{\'e}n, Yuan Su, Guang~Hao Low, and Nathan Wiebe.
\newblock Quantum singular value transformation and beyond: exponential improvements for quantum matrix arithmetics.
\newblock In {\em Proceedings of the 51st Annual {ACM SIGACT} Symposium on Theory of Computing}, pages 193--204, New York, NY, 2019. Association for Computing Machinery.

\bibitem{babbush2018encoding}
Ryan Babbush, Craig Gidney, Dominic~W. Berry, Nathan Wiebe, Jarrod McClean, Alexandru Paler, Austin Fowler, and Hartmut Neven.
\newblock Encoding electronic spectra in quantum circuits with linear {T} complexity.
\newblock {\em Phys. Rev. X}, 8:041015, 2018.

\bibitem{berry2019qubitization}
Dominic~W. Berry, Craig Gidney, Mario Motta, Jarrod~R. McClean, and Ryan Babbush.
\newblock Qubitization of arbitrary basis quantum chemistry leveraging sparsity and low rank factorization.
\newblock {\em Quantum}, 3:208, 2019.

\bibitem{qwsine}
James Demmel.
\newblock {CS267}: Notes for lectures 15 and 16, March 1996.

\end{thebibliography}
\end{document}